\documentclass[twocolumn]{aastex701}

\usepackage{amsmath}

\usepackage{CJK}
\begin{document}

\title{Orbital Alignment of Cold Jupiters from Hipparcos–Gaia DR4 Astrometry }

\correspondingauthor{Jingwen Zhang}
\email{jwzhang@ucsb.edu}

\author[0000-0002-2696-2406]{Jingwen Zhang(\begin{CJK*}{UTF8}{gbsn}张婧雯\end{CJK*})}
\affiliation{Department of Physics, University of California, Santa Barbara, Santa Barbara, CA 93106, USA}
\email{jwzhang@ucsb.edu}

\author[0000-0001-5684-4593]{William Thompson}
\affiliation{NRC Herzberg Astronomy and Astrophysics, 5071 West Saanich Road, Victoria, BC, V9E 2E7, Canada}
\email{wthompson@uvic.ca}

\author[0000-0003-4022-6234]{Marvin Morgan}
\affiliation{Department of Physics, University of California, Santa Barbara, Santa Barbara, CA 93106, USA}
\email{marvinmorgan@ucsb.edu}

\author[0000-0003-2649-2288]{Brendan P. Bowler}
\affiliation{Department of Physics, University of California, Santa Barbara, Santa Barbara, CA 93106, USA}
\email{bpbowler@ucsb.edu}

\author[0000-0001-9582-4261]{Dori Blakely}
\affiliation{Max-Planck-Institut f\"ur Astronomie, K\"onigstuhl 17, 69117 Heidelberg, Germany}
\email{doblakely@mpia.de}

\author[0000-0001-6205-9233]{Maxwell A. Millar-Blanchaer}
\affiliation{Department of Physics, University of California, Santa Barbara, Santa Barbara, CA 93106, USA}
\email{maxmb@ucsb.edu}

\begin{abstract}

The mutual inclinations between giant planets encode the dynamical histories of planetary systems. We present a uniform analysis of 70 systems within 100~pc that host confirmed giant planets ($M_p>0.3\,\mathrm{M_J}$, $a>0.5$ au) by combining radial velocities, \textit{Hipparcos} astrometry, and  \textit{Gaia} DR4 epoch astrometry. The host stars are mostly mature FGK stars, with a median age of 4~Gyr. Of the 70 systems, 46 contain a giant planet pair for which both orbital inclinations meet our criterion for being data-constrained rather than prior-dominated, allowing us to constrain their true mutual inclinations,~$\psi$. We find that 38 of the 46 pairs ($83^{+5}_{-6}\%$) are consistent with alignment within $10^{\circ}$, while the remaining 8 ($17^{+6}_{-5}\%$) have mutual inclinations greater than $10^\circ$ at the $2\sigma$ level. Using a hierarchical Bayesian analysis, we find that the underlying distribution of mutual inclinations is well described by a Gaussian distribution with  $\mu=4\pm{3}\,^{\circ}$ and $\sigma=9^{+3}_{-2}{}^\circ$. Interestingly, 12 of the 38 aligned pairs host at least one planet with $e>0.4$. The coexistence of large eccentricities and low mutual inclinations suggests that the eccentricities of giant planets in these multi-planet systems may have been excited by processes that largely preserve orbital alignment, such as planet--disk interactions, resonant migration, or planet--planet scattering. Our results also suggest that giant planets around mature FGK stars commonly form in a shared orbital plane and retain it over billions of years, similar to the Solar System.

\end{abstract}




\section{Introduction} \label{sec:intro}

One key question in exoplanet studies is how the orbital architectures of planetary systems evolve after their formation. In the Solar System, the two giant planets, Jupiter and Saturn, orbit on nearly circular orbits ($e\approx0.05$) that are aligned with each other to within $\sim 1\fdg3$. Although Jupiter and Saturn likely migrated within the gas disk \citep{Walsh2011} and underwent a dynamical instability after the disk dissipated \citep{Tsiganis2005, Nesvorny2012, Nesvorny2018}, their dynamical evolution was mild enough to preserve the coplanarity and circular orbits inherited from the protoplanetary disk. In contrast, 
giant exoplanets exhibit a much greater diversity of orbital architectures. 
%Many close-in hot Jupiters have eccentric orbits \citep{Dawson2018} 
Many hot Jupiters have orbits misaligned with the stellar equator \citep{Albrecht2022}, including polar and retrograde orbits \citep{Bayliss2010,Addison2013}, while warm Jupiters often have eccentric orbits \citep{Morgan2025}. These architectures suggest that 
at least some close-in giants reached their current orbits through 
dynamically driven processes, such as high-eccentricity migration triggered 
by planet--planet scattering, secular chaos, or von Zeipel--Kozai--Lidov 
cycles \citep[e.g.,][]{Rasio1996, Fabrycky2007,Chatterjee2008, Juric2008, Wu2011, Naoz2016}. Farther out, giant planets at separations comparable to Jupiter's ($a\gtrsim1$~AU) also show signs of dynamical excitation. They show a broad  eccentricity distribution, with a median eccentricity of $\sim$0.2--0.3  and a tail extending beyond 0.8 \citep[e.g.,][]{Butler2006, Winn2015}. Their stellar obliquities tell a similar story: \citet{Orcas_I} found that $28^{+6}_{-5}\%$ of cold Jupiters ($\rm M_p>0.3\ M_J$, $a>1$~au) 
are misaligned with their host stars. None of those on circular 
orbits ($e\leq0.15$) are misaligned, compared with $37^{+7}_{-6}\%$ of 
those on eccentric orbits. This suggests that eccentricities and 
spin--orbit misalignments may have been excited together after formation, 
for example through planet--planet scattering \citep{Chatterjee2008, Juric2008} or secular chaos \citep{Wu2011}.

The mutual inclination between the orbits of giant planets directly measures the degree of coplanarity of a planetary system and provides an important probe of its dynamical history. Planets that formed and migrated quietly 
within a disk would likely retain the nearly coplanar configuration 
inherited from the disk, as in the Solar System. In contrast, dynamical 
interactions would  excite not only the eccentricities but also the mutual inclinations of  giant planets.

Measurements of mutual inclinations, however, were limited prior to the release of Gaia DR4. Most known giant planets beyond 1 au are detected through radial velocities (RVs), which suffer from a degeneracy between planets' true masses and the orbital inclinations. Combining RVs with the Hipparcos--Gaia proper-motion anomaly \citep{Brandt2018, Brandt2021, Kervella2019, Kervella2022, Thompson2026} has enabled 
measurements of the three-dimensional orbits of long-period giant planets. However, because the proper-motion anomaly reflects the combined astrometric  perturbations induced by all companions in a system, disentangling the contributions of individual planets in multi-planet systems remains  challenging. As a result, the three-dimensional orbits of multiple giant planets, and hence their mutual inclinations, have been constrained in only a handful of systems. Most consist of an inner transiting planet with an outer companion constrained by astrometry, such as
$\pi$~Men, HAT-P-11, HD~118203 and HD~73344 \citep{DeRosa2020, Xuan2020, zhang2024, zhang2025}. A few others come from \textit{HST} astrometry, such as $\upsilon$~And and HD~128311 \citep{McArthur2010,McArthur2014}, from transit-timing variations \citep{Dawson2014, Mills2017}, or from
direct imaging \citep{Lacour2021}. This sample is too small and too heterogeneous to reveal the distribution of mutual inclinations among giant planet pairs.

Gaia Data Release~4 (DR4; \citealt{GaiaCollaboration2026}) has changed this situation. For the first time it provides 66 months of epoch astrometry for every
source, allowing the stellar reflex motion induced by each planet in a multi-planet system to be fitted individually rather than through a single averaged acceleration. Combined with decades of archival RVs, which pin down the periods, eccentricities and orbital phases, and with \textit{Hipparcos} \citep{ESA1997} astrometry, which extends the baseline to $\sim$25\,yr for the outer planets, DR4 enables measurements of mutual inclinations for tens of nearby multi-giant systems.

Here, we present a survey of 70 systems within 100~pc that host at 
least two known RV-detected giant planets ($M>0.3\,\mathrm{M_J}$) beyond 0.5~AU. We perform joint three-dimensional orbit fits by combining \textit{Gaia} DR4 epoch astrometry, \textit{Hipparcos} astrometry, and archival radial velocities. Of the 70 systems, 46 contain a giant-planet pair for which both orbital inclinations satisfy our criterion for being data-constrained rather than prior-dominated (Section~\ref{sec:priro}), allowing us to constrain their true mutual inclinations. Section~\ref{sec:sampe} describes our sample, Section~\ref{sec:fitting} describes the data and the orbit fitting methods, Section~\ref{sec:results} presents the mutual inclination results. Section~\ref{sec:d} discusses our results and Section~\ref{sec:conclusin} summarizes our main findings. 

\begin{figure*}[!b]
    \centering
    \includegraphics[width=\linewidth]{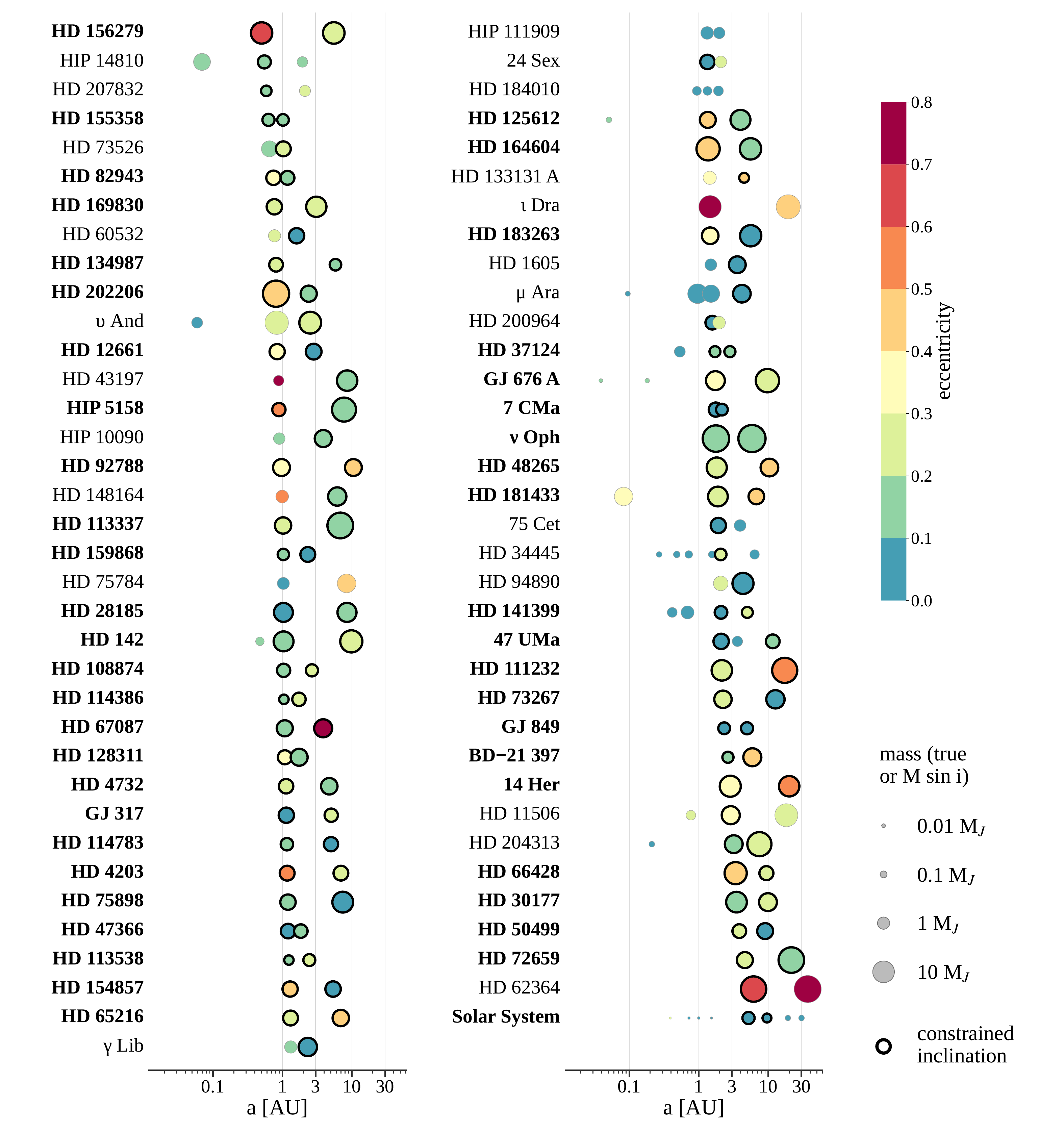}
    \caption{Orbital architectures of the 70 planetary systems hosting at least two giant planets ($M_p>0.3~M_{J}$) beyond 0.5 AU in our sample. The planetary systems are shown in two columns, with one system per row in each column and the planets plotted at their semi-major axes $a$. Systems are ordered by increasing semi-major axis of the inner giant planet of the pair, from top left to bottom right. The Solar System is shown in the bottom row for comparison. Circle size  scales as $\sqrt{M}$, where $M$ is the planet mass when available and $M\sin i$ otherwise.   Circle color indicates orbital eccentricity. Circles with black edges indicate planets whose orbital inclination ($i$) and longitude of the ascending node ($\Omega$) are constrained by data in the orbital fitting, while those without black edges are planets whose $i$ and $\Omega$ posteriors are dominated by the adopted priors. Systems with bold names host at least two giant planets with constrained inclinations and $\Omega$, for which we measure the mutual inclination.  }
    \label{fig:sample}
\end{figure*}

\begin{figure*}
    \centering
    \includegraphics[width=\linewidth]{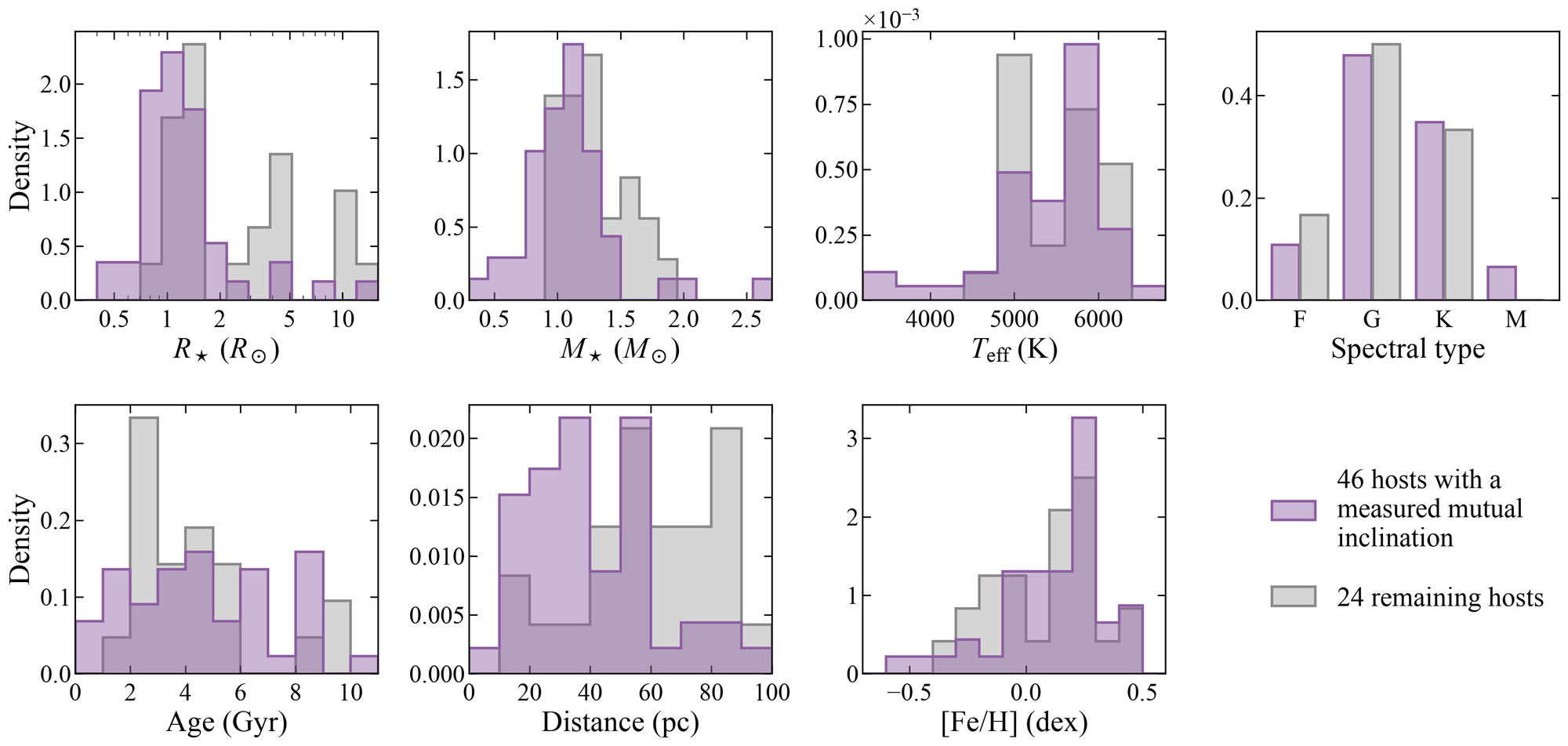}
    \caption{Distributions of host star parameters for the 70 systems in our sample. The panels show the stellar radius ($R_\star$), mass ($M_\star$), effective temperature ($T_{\rm eff}$), spectral type, age, distance, and metallicity ([Fe/H]). The purple histograms correspond to the 46 host stars with a measured mutual inclination, and the gray histograms to the remaining 24 host stars. Five host stars without an age estimate are excluded from the age panel. The stellar parameters and references are listed in Table~\ref{tab:star_parameters}.}
\label{fig:host_params}
    \label{fig:host_stars}
\end{figure*}
\section{Sample} \label{sec:sampe}

Figure~\ref{fig:sample} shows the radial architectures of the multiple giant planet systems in our sample, with each planet plotted at its semi-major axis and color-coded by the orbital eccentricity. We selected these systems from the NASA Exoplanet Archive \citep{Christiansen2025} as of November 2026. We first identified all systems hosting at least two confirmed giant planets ($m\sin{i}$ or $M_p>0.3\ \mathrm{M_{J}}$) with semi-major axes greater than 0.5~AU. We adopted the 0.5~AU threshold to focus on cold Jupiters, whose orbits are largely unaffected by stellar tides \citep{Jackson2008}. In addition, because the 
astrometric signal scales linearly with orbital separation, planets 
beyond 0.5~AU generally produce larger astrometric signals, and thus 
higher signal-to-noise ratios in \textit{Gaia} DR4. %which are less likely to have undergone significant inward migration than hot Jupiters \citep{Dawson2018}. 
The present-day mutual inclinations of cold Jupiter pairs therefore more directly trace their formation and subsequent dynamical evolution. We excluded microlensing systems, whose host stars are too faint and distant for \textit{Gaia} astrometry. We then restricted the sample to systems within 100~pc, where the astrometric signals decrease with distance. Finally, we limited the sample to planets detected by radial velocities (RVs), because directly imaged planets are mostly on wide orbits whose orbital periods far exceed the \textit{Gaia} DR4 baseline. This yielded a final sample of 70 exoplanetary systems. Of these, 64 systems host two giant planets beyond 0.5~AU and 6 host three. In addition, 6 systems also host smaller planets interior to their cold giants, but the astrometric signals induced by these inner planets are negligible compared to those of the cold giants.

Figure~\ref{fig:host_params} presents the host star parameters of our sample. Most of the host stars are FGK stars (67 out of 70), and only three (GJ~317, GJ~676~A, and GJ~849) are M dwarfs. Most host stars are older than 1\,Gyr, with a median age of 4.0\,Gyr. In addition, they are metal-rich on average, with a median [Fe/H] of $+0.14$\,dex and 49 out of 70 stars with [Fe/H]~$>0$, consistent with the planet--metallicity correlation of giant planet hosts \citep{Santos2004,Fischer2005}. Therefore, our sample  probes giant planets around mature, metal-rich Sun-like stars, reflecting the stellar population historically targeted by RV surveys.

%Compared with the remaining 24 host stars, the 46 host stars with measured mutual inclinations are closer (median distance of 37.7 vs.\ 59.9\,pc), smaller (median $R_\star$ of 1.13 vs.\ 1.54\,$R_\odot$), and less massive (median $M_\star$ of 1.06 vs.\ 1.24\,$M_\odot$). Two-sample Kolmogorov--Smirnov tests, with $p$-values computed from 20,000 random permutations of the group labels, give $p=0.003$, 0.009, and 0.04 for distance, radius, and mass, respectively. This difference is likely a selection effect. The astrometric signature of a planet scales as $\alpha \propto m_p a_p/(M_\star d)$, so nearby, low-mass stars produce larger signals, which makes it easier to constrain the orbital inclinations of both planets. In addition, 11 of the 16 evolved stars are among the remaining 24 host stars, which shifts their $R_\star$ distribution to larger values. In contrast, the two groups show no significant difference in $T_{\rm eff}$, age, or [Fe/H] ($p=0.96$, 0.38, and 0.84, respectively). Therefore, the 46 systems used in our mutual-inclination analysis do not appear to be biased in stellar age or metallicity relative to the full sample.

\section{Three-dimensional Orbital Fitting}\label{sec:fitting}

For each system, we jointly fit the \textit{Gaia} DR4 epoch astrometry \citep{GaiaCollaboration2026, Hernandez2026}, the archival RVs, and when available, the  \textit{Hipparcos} astrometry \citep{ESA1997} using \texttt{Octofitter} \citep{Thompson2023}. For \textit{Hipparcos}, we use the position at epoch 1991.25 from the 2007 reduction, as calibrated against \textit{Gaia} DR4 in the HipTyc catalogue \citep{ThompsonBlakely2026}. This calibration places the \textit{Hipparcos} astrometry on the DR4 reference frame. The total log-likelihood is the sum of the log-likelihoods of the RVs, the \textit{Gaia} DR4 epoch astrometry, and the \textit{Hipparcos} astrometry:

%-----  EQUATION  -----%
\begin{equation}
\ln\mathcal{L}
=
\ln\mathcal{L}_{\mathrm{DR4}}
+ \ln\mathcal{L}_{\mathrm{Hip}}
+\ln\mathcal{L}_{\mathrm{RV}}.
\end{equation}

Below, we describe each dataset used in our orbital fits.

%, using the \texttt{feat/fgs-dr4} development branch built on the v9.1 release [commit XX]
\subsection{Gaia DR4 Epoch Astrometry}\label{sec:dr4}

We retrieved the \textit{Gaia} DR4 epoch astrometry 
(\texttt{EPOCH\_ASTROMETRY}) for each host through the Gaia archive DataLink service \citep{GaiaCollaboration2026}. The data provide one-dimensional along-scan (AL) centroid positions for each CCD crossing over the 66-month DR4 baseline (2014 July to 2020 January). We retained only CCD observations used by the astrometric global iterative solution (\texttt{used\_by\_agis\_al}) and combined the CCDs of each field-of-view transit into a single measurement. We adopted the median of the CCD centroids as the transit position and estimated its uncertainty as $\max(\sigma_{\rm boot},\,\mathrm{median}(\sigma_{\rm IPD})/\sqrt{n})$, where $\sigma_{\rm boot}$ is the standard deviation of 256 bootstrap medians (Tim Brandt, private communication), $\sigma_{\rm IPD}$ is the image-parameter-determination error of each CCD, and $n$ is the number of CCDs in the transit. The transit epoch is the mean of the CCD epochs, and the scan angle $\theta_k$ and AL parallax factor $f_{\rm AL}$ were taken from the first CCD. This yields 40--140 transits per star (median 74), spanning 4.6--5.3~yr. The model AL position of transit $k$ is

\begin{equation}
x_k = \Delta\alpha^*_k \sin\theta_k + \Delta\delta_k \cos\theta_k 
      + \varpi f_{{\rm AL},k},
\end{equation}
where $(\Delta\alpha^*_k, \Delta\delta_k)$ is the sky-plane offset of the 
photocenter from the tangent point $(\alpha_0, \delta_0)$ of the DR4 
local-plane abscissae at the transit epoch, and $\varpi$ is the parallax. $\theta_k$ is the position angle of the scan direction and $f_{\rm AL}$ is the along-scan parallax factor. We assumed that the flux from the planets is negligible compared with that of the host star, so that the photocenter follows the motion of the host star. The DR4 likelihood is
\begin{equation}
\ln\mathcal{L}_{\rm DR4} = -\frac{1}{2}\sum_k \left[ 
  \frac{(x_{{\rm obs},k}-x_k)^2}{\sigma_k^2+\sigma_{\rm jit}^2} 
  + \ln 2\pi\left(\sigma_k^2+\sigma_{\rm jit}^2\right) \right],
\end{equation}
where $\sigma_k$ is the transit uncertainty and $\sigma_{\rm jit}$ is a 
free astrometric jitter term that absorbs unmodeled noise. Before each 
fit, we verified that a weighted five-parameter single-star solution to 
the transits reproduces the DR4 catalogue parallax and proper motion.
\begin{figure*}[tp]
    \centering
    \includegraphics[width=0.9\linewidth]{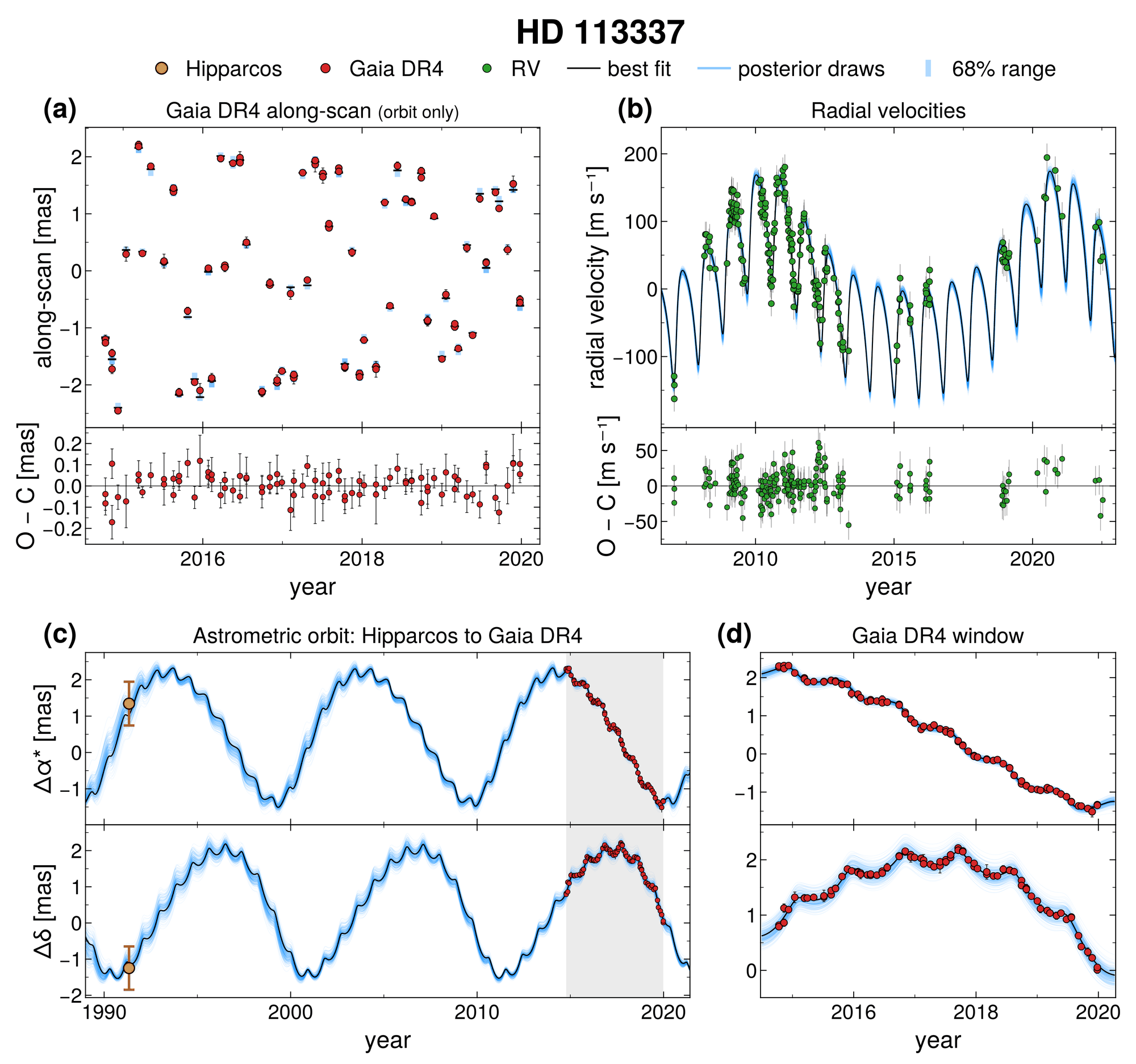}
    \caption{3-D Keplerian orbital models and data of HD~113337 b$\&$c using \textit{Gaia} DR4 epoch astrometry, RVs and \textit{Hipparcos} astrometry. (a)~\textit{Gaia} DR4 along-scan measurements (88 transits) with the jointly fitted parallax and proper motion subtracted, leaving only the orbital signal. Blue bars show the 16th--84th percentile range of the posterior model at each transit.(b) Observed and fitted RVs used in the fitting. (c)~The star's orbital motion in right ascension ($\Delta\alpha^{*}$) and declination ($\Delta\delta$) relative to the system barycentre. The orange circle is the offset at J1991.25 from the \textit{Hipparcos} catalogue position,  re-calibrated to the \textit{Gaia} DR4 frame. The red circles are the \textit{Gaia} DR4 transits and the gray band marks the \textit{Gaia} DR4 observing window. (d)~A zoom on the \textit{Gaia} DR4 window. In (c) and (d), each \textit{Gaia} point is the best-fit orbit plus that transit's along-scan residual, projected onto $\Delta\alpha^{*}$ and $\Delta\delta$. \textit{Gaia} measures nothing across the scan, so that part comes from the model. Error bars include the fitted jitter terms. Figures for the remaining systems are presented in the Appendix.}
    \label{fig:model}
\end{figure*}  
\subsection{Hipparcos Astrometry Calibrated to the Gaia DR4 Frame}
\label{sec:hip}

The $\sim$25-yr baseline between \textit{Hipparcos} and \textit{Gaia} is crucial for outer giants whose orbital periods exceed the 5.5-yr DR4 baseline. However, combining the two missions requires placing them on a common reference frame. The \textit{Hipparcos} catalogue was aligned to the ICRS with residual frame errors that are significant compared with planetary signals, and its formal uncertainties are not directly comparable to those of \textit{Gaia} \citep{Brandt2018, Brandt2021, Kervella2019}. Earlier studies addressed this through the \textit{Hipparcos}-\textit{Gaia} astrometric acceleration (also known as proper motion anomaly), in which the \textit{Hipparcos} and \textit{Gaia} proper motions and the long-baseline positional proper motion are cross-calibrated against a \textit{Gaia} release \citep{Brandt2018, Brandt2021}. That approach is not appropriate here, because the \textit{Gaia} catalogue proper motion is derived from the same DR4 epochs that we fit directly. Including it would count the \textit{Gaia} data twice.

We therefore used the HipTyc catalogue \citep{ThompsonBlakely2026}, which calibrates the \textit{Hipparcos} 2007 astrometric solutions \citep{vanLeeuwen2007} against \textit{Gaia} DR4 for orbit fitting with DR4 epoch astrometry. HipTyc matches each \textit{Hipparcos} star to the DR4 source closest to its position after rigorously propagating the DR4 astrometry back to J1991.25, and compares the \textit{Hipparcos} position at $t_\star$, the epoch of minimum \textit{Hipparcos} positional variance near J1991.25, with the DR4 position propagated back to $t_\star$. The calibration, fitted to 96,337 stars with plain five-parameter \textit{Hipparcos} solutions and an unambiguous DR4 counterpart, consists of a frame term that depends on magnitude and color, a scale factor and per-abscissa floor for the \textit{Hipparcos} errors, and a magnitude-dependent scale factor $k_G$ for the formal DR4 errors. %Stars with unseen companions are handled by a mixture model rather than removed by a threshold, so that they do not bias the calibration.  

The datum is the \textit{Hipparcos} position in the DR4 frame at $t_\star$,
\begin{equation}
\mathbf{y}_{\rm H} = \left(\mu_{\alpha^*,{\rm H}} - \delta\mu_{\alpha^*},\ \mu_{\delta,{\rm H}} - \delta\mu_{\delta}\right)\Delta t_\star ,
\end{equation}
expressed as local-plane offsets about the frame-corrected J1991.25 position, where $\mu_{\rm H}$ is the \textit{Hipparcos} proper motion and $\delta\mu$ is the HipTyc proper-motion frame term. The \textit{Hipparcos} log-likelihood is
\begin{equation}
\ln\mathcal{L}_{\rm Hip}
= -\frac{1}{2}\,\mathbf{r}_{\rm H}^{\rm T}\mathbf{\Sigma}_{\rm H}^{-1}\mathbf{r}_{\rm H}
- \frac{1}{2}\ln\left[(2\pi)^2\det\mathbf{\Sigma}_{\rm H}\right],
\end{equation}
where $\mathbf{r}_{\rm H} = \mathbf{y}_{\rm H} - \mathbf{m}_{\rm H}$ is the residual between the calibrated \textit{Hipparcos} position and the model position at $t_\star$.  The model position $\mathbf{m}_{\rm H}$ is the barycenter propagated to $t_\star$, including perspective acceleration from the systemic RV, plus the response of the \textit{Hipparcos} five-parameter solution to the companion-induced photocenter motion at the individual \textit{Hipparcos} transits, as implemented in \texttt{Octofitter} \citep{Thompson2023}. $\mathbf{\Sigma}_{\rm H}$ is the $2\times2$ HipTyc covariance, which includes the \textit{Hipparcos} position covariance, the uncertainty of the frame correction, and the calibration term of the \textit{Gaia} reference position.

%Its covariance is
%\begin{equation}
%\mathbf{\Sigma}_{\rm H} = \mathbf{C}_{\rm H} + \mathbf{C}_{\rm frame} + \left(k_G^2 - %1\right)\mathbf{C}_{\rm G},
%\end{equation}
%where $\mathbf{C}_{\rm H}$ is the calibrated \textit{Hipparcos} covariance, $\mathbf{C}_{\rm frame}$ is the frame-term covariance, and $\mathbf{C}_{\rm G}$ is the formal covariance of the back-propagated DR4 position. The last term adds the excess DR4 variance found by the calibration, which our fit to the DR4 epoch data with formal uncertainties would otherwise neglect. 

\begin{figure*}
\centering
\includegraphics[width=0.9\textwidth]{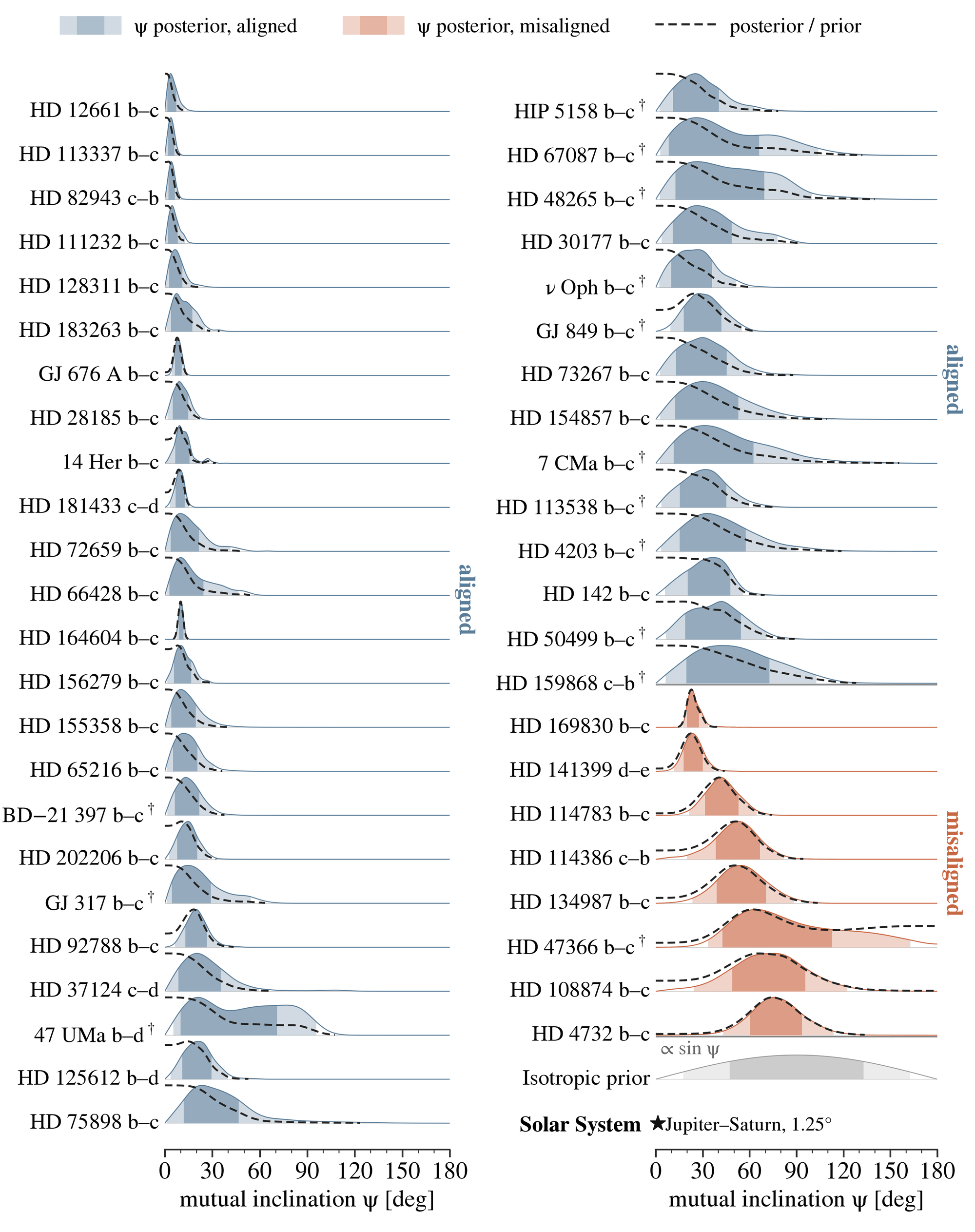}
    \caption{Posterior distributions of the mutual inclination $\psi$ for the 46 planet pairs in Table~\ref{tab:mutual_inclination}. The dark and light shades region present the 68\% (1$\sigma$) and 95.4\% (2$\sigma$) highest-density regions.  The adopted isotropic prior ($p(\psi)\propto\sin\psi$) suppress the probability density near $\psi=0^\circ$, shifting the posterior peak away from zero. The dashed black curve shows the ratio of the posterior to the isotropic prior, which removes this effect and provides a more direct assessment of how strongly the data favor different mutual inclinations relative to isotropic expectations. Daggers mark systems in which at least one planet has a bimodal orbital inclination posterior, resulting in a broader $\psi$ distribution due to the degeneracy.
\label{fig:psi_ridgeline}}
\end{figure*}

\subsection{Radial Velocities}\label{sec:rv_fit}

We used the archival RVs described in Table~\ref{tab:rv_data}.  We assigned data from each 
instrument  its own zero 
point $\gamma_j$ and jitter $\sigma_{{\rm RV},j}$. We adopted uniform priors on $\gamma_j$ 
within $\pm1$~km\,s$^{-1}$ of the mean of each data set and log-uniform 
priors on $\sigma_{{\rm RV},j}$ between 1 and 100~m\,s$^{-1}$.   The RV likelihood is 

\begin{equation}
\begin{split}
\ln\mathcal{L}_{\rm RV}
= &-\frac{1}{2}\sum_{k}\sum_{j}\Bigg[ \\
&\frac{\left(v_{jk} - v_{\rm model}(t_{jk}) - \gamma_k\right)^2}{\sigma_{jk}^2 + \sigma_{{\rm jit},k}^2} \\
&+ \ln\left(2\pi\left(\sigma_{jk}^2 + \sigma_{{\rm jit},k}^2\right)\right)\Bigg],
\end{split}
\end{equation}

where $v_{jk}$ and $\sigma_{jk}$ are the $j$th RV measurement and its uncertainty from instrument $k$, taken at time $t_{jk}$; $v_{\rm model}$ is the stellar reflex velocity summed over the Keplerian orbits of all companions; $\gamma_k$ is the RV zero point of instrument $k$; and $\sigma_{{\rm jit},k}$ is the jitter of instrument $k$, added in quadrature to the measurement uncertainties to account for stellar activity and instrumental noise not captured by $\sigma_{jk}$.

\subsection{ Priors and Sampling}\label{sec:priors}

We modeled all known planets in each system. For each planet, our model includes seven parameters to describe the orbit and mass: the planet mass $ m_p$, the orbital period $P$, eccentricity $e$, argument of periastron $\omega$, inclination $i$, longitude of the ascending node $\Omega$, and position angle $\theta_{\rm ref}$ at a reference epoch, which we set to the mean epoch of the \textit{Gaia} DR4 transits. We also fit the host-star mass $M_*$, the parallax $\varpi$ of the system, the barycentric position offsets ($\Delta\alpha^*$, $\Delta\delta$) relative to the DR4 reference position, and the barycentric proper motion ($\mu_{\alpha^*}$, $\mu_{\delta}$) at the DR4 reference epoch (J2017.5). In the fits that include \textit{Hipparcos}, we also fit for the systemic RV, which sets the perspective acceleration over the 25~yr baseline. Additional nuisance parameters included an astrometric jitter term for the DR4 data, and an RV jitter term and an RV zero point for each instrument. For planets whose literature periods are known to better than $5\%$, we adopted a uniform prior within $\pm50\%$ of the literature period; otherwise, we used a log-uniform prior between 100 and $10^5$ days. We adopted a uniform prior on the eccentricity between 0 and 0.99 and an isotropic prior on the inclination, i.e., uniform in $\cos i$. For the host-star mass, we adopted a Gaussian prior centered on the literature value, with a width equal to the reported uncertainty, or 10\% of the mass when no uncertainty was available. We imposed an ordering prior on the semimajor axes to prevent the companions from exchanging labels. For the nuisance parameters, we adopted log-uniform priors on the DR4 astrometric jitter ($10^{-5}$--10~mas) and on the RV jitter of each instrument (1--100~m\,s$^{-1}$), and uniform priors on each RV zero point within $\pm1$~km\,s$^{-1}$ of the mean of that data set.

We sampled the posterior with non-reversible parallel tempering as  implemented in \texttt{pigeons} \citep{pigeons}, using 32 chains  and 14 rounds, which handles the multi-modal posteriors typical of 
astrometric orbits. We initialized the companions from the literature 
orbital elements and the astrometric parameters from the single-star 
DR4 solution. Figure \ref{fig:model} shows a representative joint orbit fit for HD 113337 combining absolute astrometry from \textit{Hipparcos}, \textit{Gaia} DR4, and radial velocities. Figure~\ref{fig: figcorner} shows the joint posterior distributions of the orbital parameters and companion masses for HD 113337 b$\&$c.  Table~\ref{tab:orbit_parameters} presents the orbital fitting results for all the systems.

\subsection{Assessing the Constraints on Orbital Orientation}\label{sec:priro}
For each planet in our sample, we assess whether the orbital inclination is constrained by the data or dominated by the isotropic prior based on two complementary metrics. First, we computed $\theta_{68}$, the angular radius around the mean orbit normal that encloses 68\% of the posterior draws \citep{Fisher1953, Mardia2000}. For isotropic orientations, $\cos\theta_{68} = 0.32$, or $\theta_{68} = 71^{\circ}.3$. We therefore defined the ratio $R_{68}=\theta_{68}/71\fdg3$ and classified a planet as prior-dominated if $R_{68}>0.5$.

%We therefore define the ratio $R_{68} = \theta_{68}/71^{\circ}.3$, which equals unity for a posterior that reproduces the prior, and we classify a planet as prior-dominated if $R_{68} > 0.5$. 

Second, we used the Kullback--Leibler (KL) divergence \citep{Kullback1951} to quantify  how much information the data provide about the orbital orientation relative to the isotropic prior, which is commonly used to measure the information gain in Bayesian parameter estimation \citep[e.g.,][]{Lindley1956, Seehars2014, Handley2019}. The KL divergence measures the  difference between the posterior distribution of the orbital angular momentum vector $\hat{\mathbf{n}}$ and its prior distribution,

\begin{equation}
    D_{\rm KL} = \int p(\hat{\mathbf{n}})\,
    \log_2\left[\frac{p(\hat{\mathbf{n}})}
    {p_{\rm iso}(\hat{\mathbf{n}})}\right]d\hat{\mathbf{n}},
\end{equation}
where $p(\hat{\mathbf{n}})$ is the posterior probability density and $p_{\rm iso}(\hat{\mathbf{n}})=1/(4\pi)$ is the probability density for isotropic orbital orientations. We estimated $p(\hat{\mathbf{n}})$ from  posterior draws from our orbital fitting. The KL divergence is measured in bits and increases as the posterior becomes more constrained relative to the prior. A value of $D_{\rm KL}=0$ indicates that the posterior is identical to the isotropic prior and that the data provide no information  about the orbital orientation. Constraining the orbital angular momentum vector to one hemisphere therefore corresponds to an information gain of 1~bit, while constraining it to one-quarter of the sphere corresponds to 2~bits. The two metrics agree closely. All planets with $R_{68} < 0.5$ carry more than 1.4~bits, whereas most prior-dominated planets carry less than 1~bit. In total, 46 of the 70 systems in our sample host a pair of giant planets whose orbital orientations are both constrained by the data, allowing us to constrain their mutual inclination. In Table~\ref{tab:orbit_parameters}, we report the orbital inclination and longitude of the ascending node only for planets that satisfy our criteria for having orbital orientations constrained by the data rather than dominated by the adopted priors.

The orbital inclination posteriors of some planets are prior-dominated for two main reasons. First, these planets induce astrometric signals that are too small for Gaia DR4 to detect, because of their low masses or small orbital separations. One example is the $\upsilon$~And system. $\upsilon$~And~b ($P_b=4.6$\,days, $m_b\sin i_b=0.7\,\mathrm{M_J}$) and $\upsilon$~And~c ($P_c=241$\,days, $m_c\sin i_c=2\,\mathrm{M_J}$) induce astrometric signatures of only $\approx3$ and $\approx95\,\mu$as, respectively. Both are smaller than the typical DR4 per-transit uncertainty of $\approx0.2$\,mas for this bright star, even before adding the fitted astrometric jitter of $0.13^{+0.04}_{-0.05}$\,mas. Second, for planets on wide orbits with $P>30$\,yr, the RVs cover only a small fraction of the orbit, so the period and eccentricity remain poorly constrained. In addition, the 5.5-yr DR4 baseline samples only a short arc of such an orbit, which is nearly degenerate with the stellar proper motion. For example, HD~62364~c is seen only as a long-term trend in the 18.9-yr RV baseline.

\section{Results}\label{sec:results}
\subsection{Mutual Inclinations}\label{sec:psi}

For the 46 systems in which we constrained the orbital orientations of two giant planets, we computed the true mutual inclination between their orbits as follows

\begin{equation}
\cos\psi = \cos i_{in} \cos i_{out} + \sin i_{in} \sin i_{out} \cos(\Omega_{in} - \Omega_{out}),
\end{equation}
where $i_{in}$, $i_{out}$, $\Omega_{in}$ and $\Omega_{out}$ are the orbital inclination and longitude of the ascending node of the inner and outer planets, respectively. The joint fits of RVs and Gaia DR4 epoch astrometry break the $180^\circ$ ambiguity in $\Omega$ that affects astrometry-only fits. We report the maximum a posteriori (MAP) estimate of $\psi$ and its 68\% and 95.4\% credible interval in Table~\ref{tab:mutual_inclination}. For some planets, the orbital inclination posterior is bimodal, with two peaks approximately symmetric about $90^\circ$ ($i$ and $180^\circ-i$) at similar longitudes of the ascending node $\Omega$. The two solutions share approximately the same line of nodes but are tilted in opposite directions relative to the sky plane. They produce identical RV signals but trace mirror-image sky-projected orbits in opposite directions. We report both solutions in Table~\ref{tab:orbit_parameters} and compute $\psi$ using all posterior draws to account for both orbital configurations.

%and adopt the solution for the calculation of the mutual inclination in which the two planets are prograde relative to each other, as our analysis focuses on the geometric angle between their orbital planes rather than their relative directions of orbital motion. 

Figure~\ref{fig:psi_ridgeline} shows the mutual inclination posteriors of the 46 giant planet pairs, ordered by increasing $\psi$ from the upper left to the lower right. We note that all posterior distributions approach zero probability density at $\psi=0^\circ$. This arises from the Jacobian of the transformation from $\cos\psi$ to $\psi$ and the adopted isotropic prior ($p(\psi)\propto\sin\psi$, which returns zero probability density at $\psi=0^\circ$. Therefore, even when the posterior distribution of $\cos\psi$ peaks at unity (corresponding to coplanarity), the transformation to $\psi$ can shift the posterior peak to a nonzero value. To distinguish the constraints from the data from the influence of the prior, we also show the posterior-to-prior ratio for each planet pair. This ratio allows us to assess whether the data favor coplanarity or a nonzero mutual inclination, even when the posterior distribution peaks away from $\psi=0^\circ$.

\subsection{Misalignment rate}
We assessed the degree of orbital alignment using two complementary approaches. First, we used the 95.4\% highest-density regions (HDR) of $\psi$ for each giant planet pair. We classified a pair as misaligned if the lower limit of this region exceeds $10^{\circ}$, i.e., if $\psi > 10^{\circ}$ at the $2\sigma$ credible level. 

Second, we computed Bayes factors to assess the evidence for orbital alignment relative to the expectation for isotropically oriented orbits. To test whether the data favor exact coplanarity 
($\cos{\psi}=1$), we computed the Bayes factor using the Savage--Dickey 
density ratio \citep{Dickey1971, Verdinelli1995, Trotta2007},
\begin{equation}
    \mathcal{B}_{\rm coplanar} =
    \frac{p(\cos\psi=1\,|\,\mathrm{data})}
    {p(\cos\psi=1)}
    =
    \frac{p(\cos\psi=1\,|\,\mathrm{data})}{1/2},
\end{equation}
where data is the measured mutual inclination posteriors for each giant planet pair. Values of $\mathcal{B}_{\rm coplanar}$ greater 
(less) than unity indicate evidence for (against) exact coplanarity.

Because two planetary orbits can be nearly aligned without being  exactly coplanar, we also computed Bayes factors comparing configurations  with $\psi$ below and above a given threshold $X$,
\begin{equation}
    \mathcal{B}_{\psi<X} =
    \frac{P(\psi<X\,|\,\mathrm{data})}
    {P(\psi>X\,|\,\mathrm{data})}
    \bigg/
    \frac{P(\psi<X)}
    {P(\psi>X)},
\end{equation}
where we adopt $X=5^\circ$, $10^\circ$, and $20^\circ$. 
The posterior probabilities are computed directly from the posterior 
draws of $\psi$ for each giant planet pair, while the prior probabilities are given by the isotropic  distribution, $P(\psi<X)=(1-\cos X)/2$.  Values of $\mathcal{B}_{\psi<X}$ greater 
(less) than unity indicate that the data favor (disfavor) orbital 
alignment within the adopted threshold. 
A Bayes factor of $\mathcal>5$ is generally considered to provide a strong evidence in favor of the tested hypothesis.

We report both 95.4\% HDR, $\mathcal{B}_{\rm coplanar}$, $\mathcal{B}_{\psi<5^{\circ}}$, $\mathcal{B}_{\psi<10^{\circ}}$, $\mathcal{B}_{\psi<20^{\circ}}$ of each giant planet pair in Table~\ref{tab:mutual_inclination}. We find that 38 of the 46 giant planet pairs are consistent with orbital alignment within $10^{\circ}$, while the remaining eight are misaligned. The two approaches yield consistent results. All eight planet pairs classified as misaligned have a lower bound of the 95.4\% HDR above $10^\circ$ and $\mathcal{B}_{\psi<10^{\circ}}\leq1.2$, whereas the remaining 38 pairs have a lower bound below $10^\circ$ and $\mathcal{B}_{\psi<10^{\circ}}>5$.

Applying binomial statistics ($k=8$ out of $n=46$ planet pairs), 
we estimated the fraction of misaligned giant planet pairs, $f$. 
Adopting a uniform prior on $f$, the posterior distribution is 
given by
\begin{equation}
    p(f\,|\,k,n) = 
    \frac{f^{k}(1-f)^{n-k}}{B(k+1,n-k+1)},
\end{equation}
where $B$ is the Beta function. We find that 
$17^{+6}_{-5}\%$ of giant planet pairs are misaligned, whereas  $83^{+5}_{-6}\%$ of giant planet pairs are consistent with  orbital alignment within $10^\circ$. %We caution that the fraction of significantly misaligned pairs depends on the precision of our mutual inclination measurements. Some of the pairs consistent with alignment could therefore have mutual inclinations greater than $10^\circ$.

\subsection{HBA modeling of mutual inclination among cold Jupiters}
To characterize the underlying distribution of mutual inclinations, we performed a hierarchical Bayesian analysis (HBA) of the 46 planet pairs.  We modeled the distribution of $\psi$ as a Gaussian distribution with mean $\mu$ and width $\sigma$. Following \cite{Hogg2010} and \cite{ForemanMackey2014}, we computed the population likelihood by importance sampling the posterior draws of each system,
\begin{equation}
\mathcal{L}(\boldsymbol{\theta}) = \prod_{k=1}^{46} \frac{1}{N_k}\sum_{n=1}^{N_k} \frac{p(\psi_{kn}\,|\,\boldsymbol{\theta})}{\pi_k(\psi_{kn})},
\end{equation}
where $\boldsymbol{\theta}$ denotes the population parameters, $\psi_{kn}$ is the $n$th of the $N_k$ posterior draws of system $k$, and $\pi_k$ is the prior on $\psi$ implied by the orbit fit. Because all fits adopted isotropic priors on the orbit normals (uniform in $\cos i$ and $\Omega$ for each planet), $\pi_k(\psi)=\sin\psi/2$.  We adopted log-uniform hyperpriors on $\sigma_{\rm R}$ and $\sigma_{\rm G}$ between $0.5^{\circ}$ and $180^{\circ}$ and a uniform hyperprior on $\mu$ between $0^{\circ}$ and $180^{\circ}$, and evaluated the posteriors and Bayesian evidences on grids. 

Figure~\ref{fighba} summarizes the results for the full sample ($N=46$), the aligned sample ($N=38$), and the misaligned sample ($N=8$). The HBA modeling of full and aligned samples give similar results: both are described by narrow, nearly coplanar populations, because the aligned pairs make up over 80\% (38/46) of the full sample and dominate its likelihood. We find $\mu=4^{+3}_{-3}\,^{\circ}$ and $\sigma=9^{+3}_{-2}\,^{\circ}$ for the full sample, and $\mu=4\pm2\,^{\circ}$ and $\sigma=4\pm{2}\,^{\circ}$ for the aligned sample. In both cases, the Gaussian mean peaks near zero (below $10^{\circ}$ and $8^{\circ}$ at 95\% confidence, respectively), so the Gaussian model reduces to a half-normal distribution. Therefore, most systems with two cold giant planets ($m_p>0.3\ M_{J}$, $a>0.5$ AU) are nearly coplanar, although their typical mutual inclination is larger than the $\sim1^{\circ}$--$2^{\circ}$ found for compact \textit{Kepler} multi-planet systems \citep{Fang2012, Fabrycky2014}. In contrast, the misaligned sample gives $\mu=39^{+10}_{-13}\,^{\circ}$ and $\sigma=19^{+18}_{-9}\,^{\circ}$ for the Gaussian model. Although the misaligned pairs have larger mutual inclinations, their distribution still differs significantly from an isotropic distribution.

\section{Discussion }\label{sec:d}

\subsection{Giant Planet Pairs Near Mean-motion Resonances}
Seven of the 46 giant planet pairs have orbital period ratios within 1\% of a first-order or $N$:1 mean-motion resonance (MMR). None of these seven pairs shows significant evidence for a mutual inclination greater than $10^\circ$. These include HD~82943~c--b \citep{Lee2006,Tan2013}, HD~128311~b--c \citep{Vogt2005,Rein2009}, HD~155358~b--c \citep{Robertson2012,Silburt2017}, and HD~37124~c--d \citep{Wright2011} near the 2:1 resonance; 7~CMa~b--c \citep{Luque2019} near the 4:3; HD~202206~b--c  near the 5:1 \citep{Correia2005,Couetdic2010}; and $\nu$~Oph~b--c  near the 6:1 \citep{Quirrenbach2019}. In contrast, none of the eight misaligned planet pairs lie within 1\% of a first-order or $N$:1 resonance.

The orbital alignment of these near-resonant pairs is consistent with resonance capture through convergent migration in a protoplanetary disk, during which the planetary orbits can remain nearly coplanar \citep{Lee2002,Kley2004}. However, when eccentricity damping is weak (e.g., due to the depletion of gas in planet-opened gaps), resonant interactions can excite orbital eccentricities beyond $\approx0.4$, allowing the planets to enter an inclination-type resonance and develop mutual inclinations as large as $60^\circ$--$70^\circ$ \citep{Thommes2003,Libert2009}. Five of the seven near-resonant pairs have eccentricities well below this threshold, while HD~82943 and HD~202206 ($e_{\rm in}\approx0.42$--$0.43$) lie close to it. The observed orbital alignment of these pairs is therefore consistent with efficient eccentricity damping during resonant migration, which may have prevented the eccentricities from reaching the values required for inclination excitation.

\begin{figure*}[tp]
    \centering
    \includegraphics[width=0.95\linewidth]{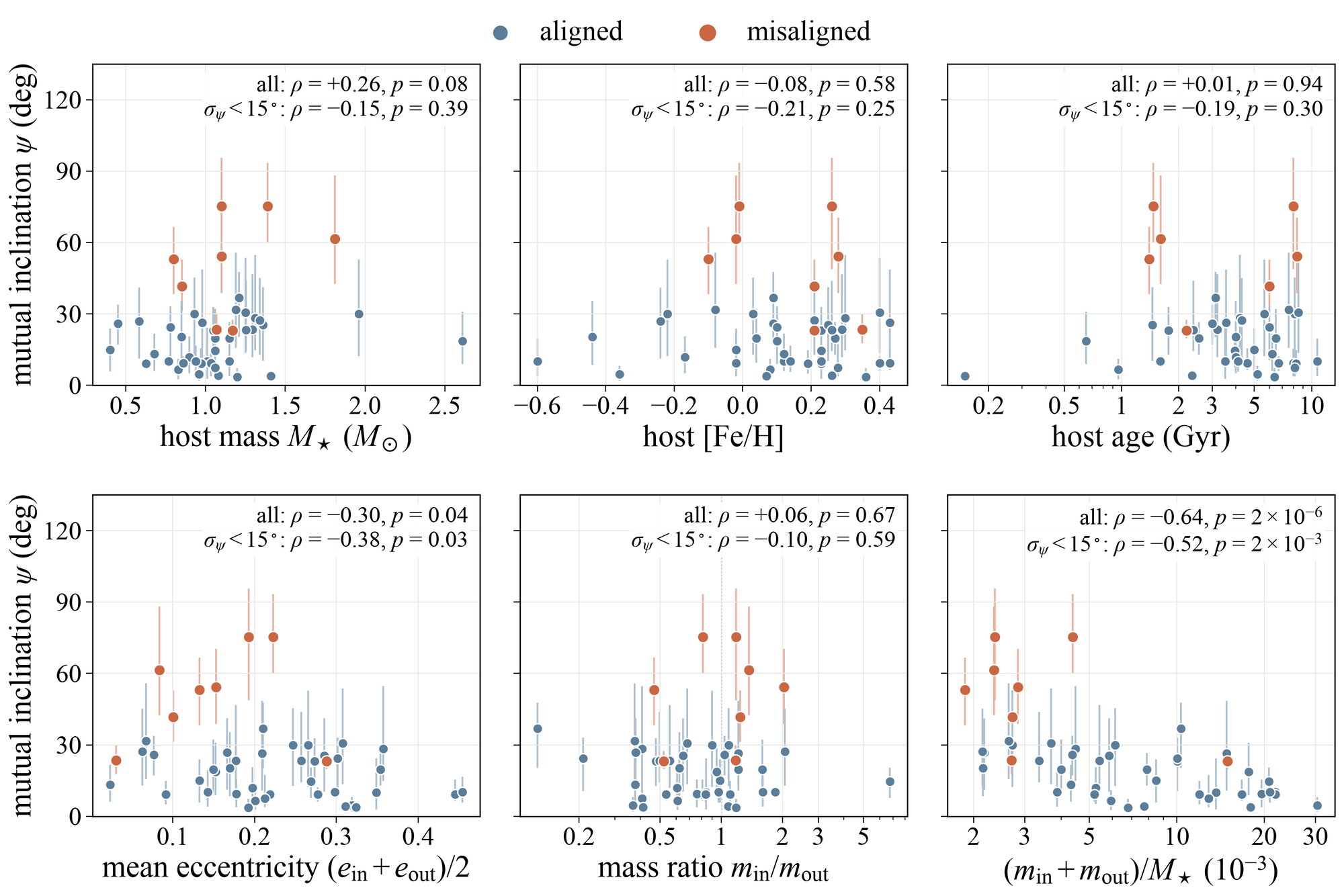}
    \caption{Mutual inclination $\psi$ of the 46 giant-planet pairs as a function of host star mass $M_\star$, metallicity [Fe/H], stellar age, mean eccentricity of the planet pair $(e_{\rm in}+e_{\rm out})/2$, planet mass ratio $m_{\rm in}/m_{\rm out}$, and mass ratio between planet pair and host star $(m_{\rm in}+m_{\rm out})/M_\star$. Each point shows the MAP value of $\psi$, and the error bars show the 68\% highest-density interval. Blue and red points correspond to the aligned and misaligned pairs, respectively.  The text in each panel gives the Spearman rank correlation coefficient $\rho$ and its $p$-value for all pairs and for the 33 pairs with $\sigma_\psi<15^{\circ}$.}
    \label{fig:figcor}
\end{figure*}

\subsection{$\psi$ vs. other parameters }

Figure~\ref{fig:figcor} presents $\psi$ as a function of three host-star properties (mass, metallicity, and age) and three planet pair properties: the mean eccentricity $(e_{\rm in}+e_{\rm out})/2$, the mass ratio $m_{\rm in}/m_{\rm out}$, and the mass ratio between the planet pair and host star $\mu=(m_{\rm in}+m_{\rm out})/M_{\star}$. For each parameter, we computed the Spearman rank correlation coefficient $\rho$ for all pairs and for the subset with $\sigma_{\psi}<15^{\circ}$. We find no significant correlation between $\psi$ and the stellar mass, metallicity, age, or the planet mass ratio. The mean eccentricity shows a weak anticorrelation ($\rho=-0.30$, $p=0.04$) for the full sample, but it is not significant once we restrict to giant pairs with $\sigma_{\psi}<15 ^{\circ}$. 

The strongest trend is with combined planet-to-star mass ratio  $\mu=(m_{\rm in}+m_{\rm out})/M_{\star}$: large mutual inclinations are found preferentially in pairs with low $\mu=(M_{in}+M_{out})/M_*$, and seven of the eight misaligned pairs lie below the sample median ($\rho=-0.64$). However, the uncertainty on $\psi$ also increases toward low $\mu$ as astrometric signals scale with planet mass. Because $\psi$ is the angle between two orbit normals, measurement noise always pushes the measured $\psi$ of a nearly coplanar pair away from zero, by an amount that scales with $\sigma_{\psi}$. Measurement noise alone can therefore produce an anticorrelation between $\psi$ and $\mu$. Indeed, $\psi$ and $\sigma_{\psi}$ decrease with $\mu$ at the same rate ($\psi\propto\mu^{-0.58\pm0.11}$ and $\sigma_{\psi}\propto\mu^{-0.57\pm0.11}$), and $\psi/\sigma_{\psi}$ shows no trend with $\mu$ ($\rho=-0.01$). The nominal significance of the $\psi$--$\mu$ correlation ($\rho=-0.64$, $p=2\times10^{-6}$) therefore  overstates the evidence for a physical trend.

\subsection{Potential Biases and Systematic Effects}
As shown in Figure~\ref{fig:host_params}, the 46 host stars with measured planetary mutual inclinations are generally closer (median distance of 37 vs.\ 60 pc), smaller (median $R_\star$ of 1.1 vs.\ 1.5 $R_\odot$), and less massive (median $M_\star$ of 1.0 vs.\ 1.3 $M_\odot$) than the 24 host stars without mutual inclination constraints. Two-sample Kolmogorov--Smirnov tests, with $p$-values computed from 20,000 random permutations of the group labels, give $p=0.003$, 0.009, and 0.04 for distance, radius, and mass, respectively. This difference is likely a selection effect. The astrometric signature of a planet scales as $\alpha \propto m_p a_p/(M_\star d)$, so nearby, low-mass stars produce larger signals, which makes it easier to constrain the orbital inclinations of both planets. In addition, 11 of the 16 evolved stars are among the remaining 24 host stars, which shifts their $R_\star$ distribution to larger values. In contrast, the two groups show no significant difference in $T_{\rm eff}$, age, or [Fe/H] ($p=0.96$, 0.38, and 0.84, respectively). Therefore, the 46 systems used in our mutual inclination analysis do not appear to be biased in stellar age or metallicity relative to the full sample.

Because each DR4 transit measures the position of the star most precisely along the scan direction, a star observed in few transits, with a narrow range of scan angles, or with many rejected transits could have a poorly constrained orbital orientation, which may bias $\psi$. To test for such systematics, we compared $\psi$ and the eccentricities of the 46 pairs with three measures of the DR4 data of each host star (Figure~\ref{fig:psi_dr4}): the number of transits used in our fits ($N_{\rm tr}$), the scan-angle anisotropy, and the fraction of transits rejected by the DR4 astrometric solution \citep{Hernandez2026}. We quantified the scan-angle anisotropy as $|\langle e^{2i\theta}\rangle|$, where $\theta$ is the scan position angle of each transit and the average is taken over all transits. This quantity is 0 when the scan directions are evenly distributed and 1 when all scans are along the same direction. Our sample spans $N_{\rm tr}=40$--135, anisotropies of 0.05--0.57, and rejected fractions of 0--39\%. Even the largest anisotropy corresponds to a ratio of only $\sqrt{(1+0.57)/(1-0.57)}\approx1.9$ between the major and minor axes of the positional error ellipse, indicating good two-dimensional coverage for all host stars.

We find no significant correlation between $\psi$ and any of the three quantities. The Spearman coefficients are $|\rho|\leq0.20$ ($p\geq0.18$) for all 46 pairs and $|\rho|\leq0.16$ ($p\geq0.37$) for the 33 pairs with $\sigma_\psi<15^\circ$. The eight misaligned pairs do not cluster at few transits, strongly anisotropic scans, or high rejection fractions, and their distributions are consistent with those of the aligned pairs (Mann--Whitney $p\geq0.39$). Similarly, the eccentricities show no significant trend ($p\geq0.56$ for all 92 planets). Therefore, our mutual inclinations and eccentricities are unlikely to be biased by the DR4 scanning pattern or data rejection.

\subsection{Implication for planet formation and giant evolution}
We find that 38 of the 46 giant planet pairs ($83^{+5}_{-6}\%$) are consistent with orbital alignment within $10^\circ$, in qualitative agreement with independent \textit{Gaia} DR4 studies \citep[e.g.][]{Handley2026,KalinowskiAlbrecht2026}. %This indicates that most systems with two cold giant planets formed in, and have remained close to, a common plane. 
As Figure~\ref{fig:host_params} shows, the host stars of these multi-giant systems from RV surveys are generally bright, nearby FGK stars (43 of the 46 hosts are FGK stars). The host stars also tend to be metal-rich, with a median [Fe/H] of $+0.17$ and 34 of the 46 hosts having [Fe/H]~$>0$, consistent with the well-established giant planet--metallicity correlation \citep{Fischer2005}. Our results therefore suggest that most pairs of cold giant planets around nearby, FGK dwarfs formed in, and have remained close to, a common orbital plane. The Gaussian population model for the aligned population yields a mean mutual inclination of $\mu=4\pm2^{\circ}$, with a scatter of $\sigma = 4^{\circ}\pm{2}$. The Jupiter--Saturn pair ($\psi\approx1.3^{\circ}$) lies well within this population, although the cold giant pairs are less flat than compact \textit{Kepler} multi-planet systems ($\sim1^{\circ}$--$2^{\circ}$; \citealt{Fang2012, Fabrycky2014}). This result is consistent with the previous finding that most giant planets are aligned with their debris disks \citep{Zhang2026}. 

However, the aligned pairs are not dynamically cold. Their eccentricities are comparable to, or even higher than, those of the misaligned pairs,  with a median of the larger eccentricity of each pair of 0.31 versus  0.24, and 12 of the 38 aligned pairs host at least one planet with $e>0.4$. Several  of the best-measured aligned pairs are highly eccentric, such as HD~82943 ($e=0.43$, $\psi=4^{\circ}.2^{+2.2}_{-2.0}$) and HD~12661 ($e=0.36$, $\psi\approx4^{\circ}$). Therefore, the coexistence of large eccentricities and low mutual inclinations in these pairs suggests that their eccentricities were excited by processes that act within the orbital plane. The first possibility is planet--planet scattering among only a few giant planets, which can excite eccentricities without significantly exciting mutual inclinations \citep[e.g.,][]{Ford2001, Chatterjee2008}. Another possibility is planet--disk interactions, which can excite the eccentricities of massive, gap-opening planets \citep{Goldreich2003, Kley2006}. Finally, the eccentricities could have been excited by convergent migration into mean-motion resonance \citep{Lee2002}, which raises eccentricities but does not excite mutual inclinations unless the eccentricities become much larger \citep{Thommes2003}. This scenario is consistent with the seven pairs near first-order or $N$:1 period commensurabilities, which are all aligned despite eccentricities as high as 0.43.

Only a small fraction of the giant planet pairs in our sample 
show evidence for significant orbital misalignment (8 out of 46, 
or $17^{+6}_{-5}\%$ ). These misalignments may result from past planet--planet scattering \citep{Chatterjee2008,Juric2008} or secular perturbations 
from stellar companions, although we cannot rule out the influence 
of unmodeled signals from additional planets or stellar activity. 
The fraction of misaligned giant planet pairs is somewhat lower than, but statistically consistent with, the spin--orbit misalignment fraction of cold Jupiters, 
of which 15 out of 53 (28$\pm$6\%) exhibit significant stellar 
obliquities \citep{Orcas_I}. Although these two measurements 
probe different aspects of planetary system architectures 
(the mutual inclinations between planetary orbits and the 
misalignments between planetary orbits and stellar spins), 
this difference may suggest that dynamical interactions capable 
of exciting orbital inclinations are less common in systems 
that retain multiple giant planets. A comparison of the stellar 
obliquity distributions of single- and multi-giant planet 
systems would help establish whether apparently single giant 
planets have experienced more violent dynamical histories than 
those in multi-giant planet systems.

\section{Conclusion}\label{sec:conclusin}
In this paper, we have measured the three-dimensional mutual inclinations of giant planet pairs beyond 0.5 au using \textit{Gaia} DR4 epoch astrometry, \textit{Hipparcos} astrometry and RVs. Our main conclusions are as follows:

\begin{enumerate}

\item We assembled a sample of 70 systems within 100~pc that host at 
least two confirmed giant planets ($M > 0.3\,\mathrm{M_J}$) beyond 0.5~AU from previous RV surveys. The host stars are mostly nearby bright FGK stars (67 of 70 hosts), mostly on the main sequence, and metal-rich. For each 
system, we performed a joint three-dimensional orbit fit combining 
radial velocities, \textit{Hipparcos} intermediate astrometric data, 
and \textit{Gaia} DR4 epoch astrometry with \texttt{Octofitter} 
\citep{Thompson2023}. Of these, we constrained the true mutual inclination, $\psi$, for 46 giant planet pairs in which the orbital inclinations of both planets satisfy our criterion for being data-constrained rather than  by the prior.

\item Most giant planet pairs appear to be aligned. 38 of the 46 pairs
($83^{+5}_{-6}\%$) are consistent with orbital alignment among the giant planets. The misaligned fraction of $17^{+6}_{-5}\%$ is lower than, but statistically consistent with, the spin--orbit misalignment rate of cold Jupiters \citep[28$\pm$6\%;][]{Orcas_I}.

\item The aligned pairs are not dynamically cold. Many of them have 
non-zero eccentricities, with 12 of the 38 aligned pairs hosting a 
planet with $e>0.4$. In addition, all seven pairs near first-order or 
$N$:1 ($N\le6$) mean-motion commensurabilities are aligned, consistent 
with resonance capture through convergent disk migration. The 
coexistence of large eccentricities and low mutual inclinations 
suggests that the eccentricities of these planets may have been excited 
by processes that preserve coplanarity.

\item Using a hierarchical Bayesian framework, we inferred the population-level distribution of mutual inclinations. The distribution of the full sample is best described by a Gaussian distribution with $\mu=4^{+3}_{-3}\,^{\circ}$ and $\sigma=9^{+3}_{-2}\,^{\circ}$. When fitted separately, the aligned pairs give  $\mu=4\pm2\,^{\circ}$ and $\sigma=4\pm{2}\,^{\circ}$ for the aligned sample and the misaligned pairs give $\mu=39^{+10}_{-13}\,^{\circ}$ and $\sigma=19^{+18}_{-9}\,^{\circ}$.

\item We found no significant correlation between $\psi$ and the orbital or stellar properties of the systems, including eccentricity, mass ratio, stellar mass, metallicity, and age. The apparent anticorrelation between $\psi$ and $(m_{\rm in}+m_{\rm out})/M_\star$ likely arises from the measurement precision, because $\sigma_\psi$ decreases with $(m_{\rm in}+m_{\rm out})/M_\star$ at the same rate as $\psi$.
\end{enumerate}
%% Please use the acknowledgment and contribution environments. This will 
%% be anonomyized when the "anonymous" style option is used. 
\begin{acknowledgments}
We would like to thank Jerry Xuan for the helpful scientific discussions. This research has made use of the NASA Exoplanet Archive, which is operated by the California Institute of Technology, under contract with the National Aeronautics and Space Administration under the Exoplanet Exploration Program. This work benefited from the 2025 and 2026 Exoplanet Summer Program in the Other Worlds Laboratory (OWL) at the University of California, Santa Cruz, a program funded by the Heising-Simons Foundation.

\end{acknowledgments}

% \begin{contribution}
% %%This section gives authors the space to recognize author contributions. The text inside this environment is NOT counted towards the total word quanta. At a minimum, manuscripts are expected to include this text:

% All authors contributed equally to the Terra Mater collaboration.

%% But authors are expected to provide more specific details, e.g. 
%%
%%SC was responsible for writing and submitting the manuscript.
%%WWM came up with the initial research concept and edited the manuscript.
%%OTS obtained the funding and edited the manuscript.
%%EBF provided the formal analysis and validation. He also edited the manuscript.
%%GEH Supervised the undergraduates, wrote the software and administers the project github and Zenodo repositories.
%%
%% Authors can use the Contributor Role Taxonomy (CRediT) at
%% for ideas on how write a good statement tailored to their needs.

% \end{contribution}

\facilities{\textit{Gaia}, \textit{Hipparcos} }

\software{\texttt{Octofitter} \citep{Thompson2023}}


\clearpage
\appendix
\counterwithin{figure}{section}
\counterwithin{table}{section}

\section{Appendix information}

\begin{figure*}[!b]
    \centering
    \includegraphics[width=0.95\linewidth]{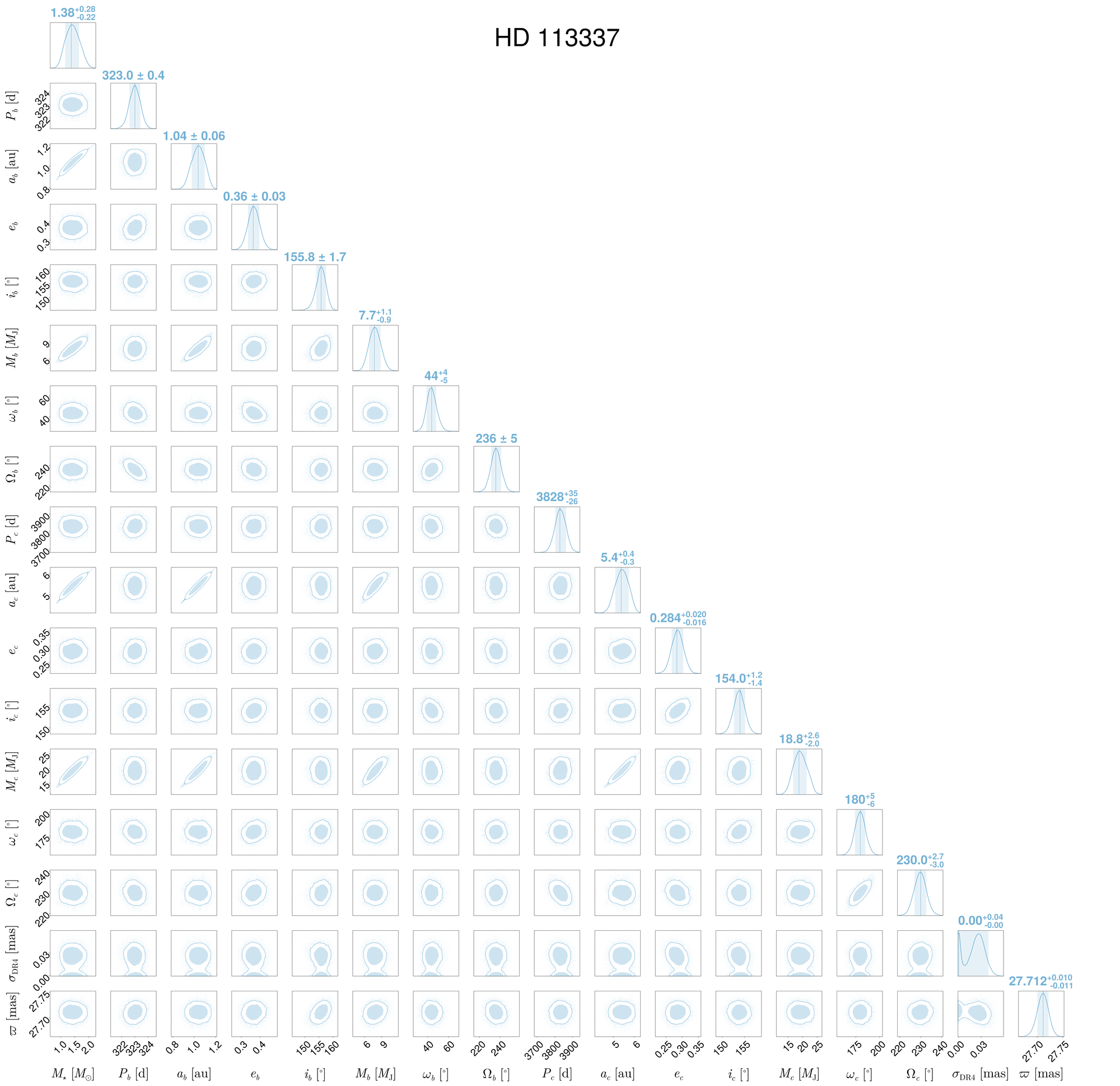}
    \caption{Corner plots showing the orbit fit posteriors of HD 113337 b$\&$c. The complete figure set for all systems we have done orbital fitting (46 images) is included in the submission materials and will be made publicly available upon publication of the paper.}
    \label{fig: figcorner}
\end{figure*}
\clearpage
\begin{figure*}[tp]
    \centering
    \includegraphics[width=\linewidth]{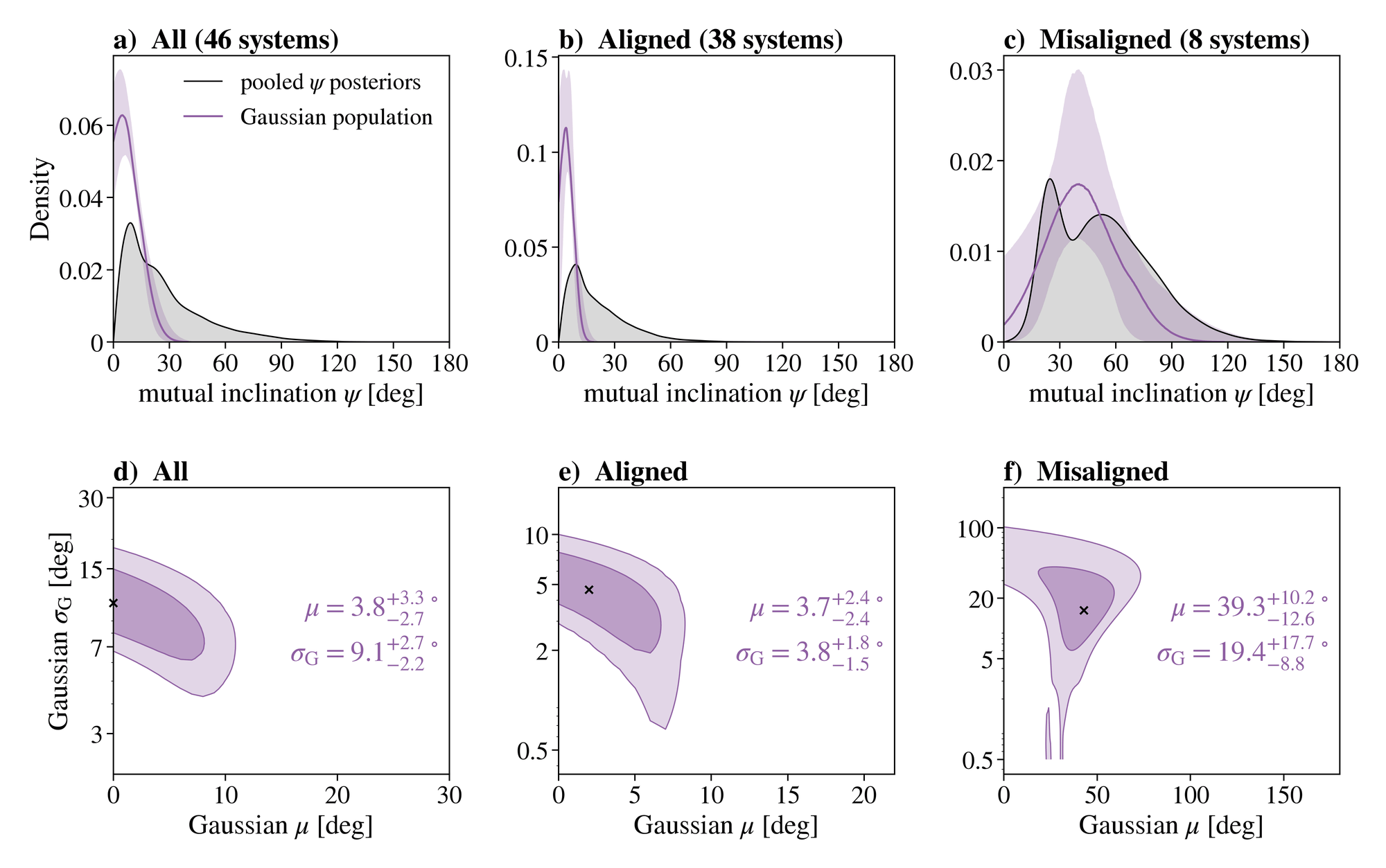}
    \caption{Hierarchical Bayesian modeling of the mutual inclination distribution for the full sample (46 pairs), the aligned pairs (38 pairs), and the misaligned pairs (8 pairs). Top panels: the black curve and grey shading show the pooled $\psi$ posteriors, in which the posterior of each pair is weighted equally and smoothed with a kernel density estimate. The  purple curves show the median Gaussian population distributions, and the shaded bands show their 68\% credible intervals. Bottom panels: joint posterior of the Gaussian mean $\mu$ and width $\sigma$, where the dark and light contours enclose 68\% and 95\% of the posterior probability and the cross marks the MAP value. The pooled posteriors are broader than the inferred population distributions because each individual posterior includes its measurement uncertainty, whereas the population models describe the intrinsic distribution of $\psi$.}
    \label{fighba}
\end{figure*}

\begin{figure*}[tp]
    \centering
    \includegraphics[width=\linewidth]{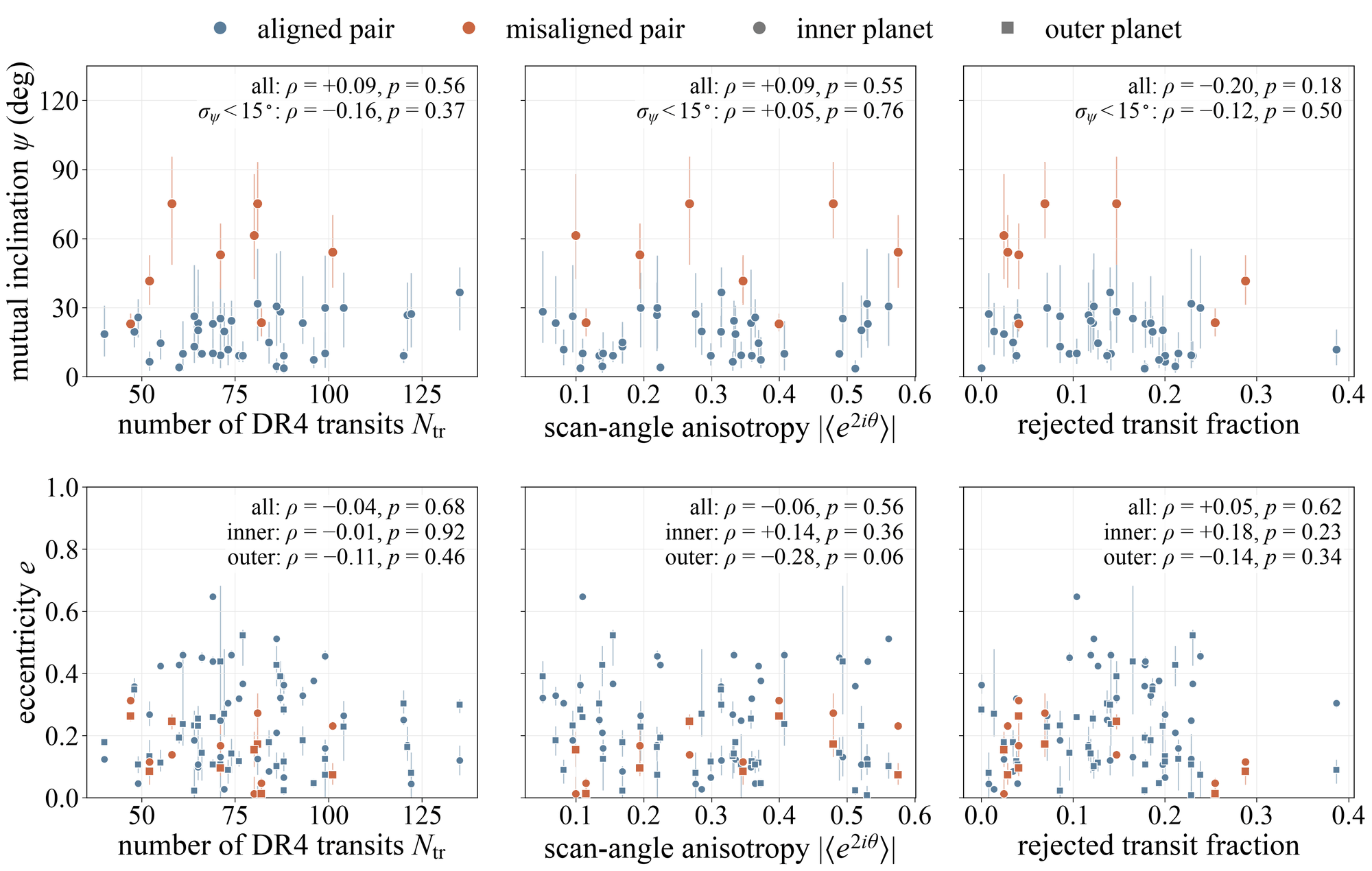}
    \caption{Mutual inclinations (top row) and eccentricities (bottom row) of the 46 planet pairs as a function of the \textit{Gaia} DR4 data of their host stars. From left to right: the number of DR4 transits used in our fits ($N_{\rm tr}$), the scan-angle anisotropy $|\langle e^{2i\theta}\rangle|$ (0 for scan directions evenly distributed and 1 for all scans along the same direction), the fraction of transits rejected by the DR4 astrometric solution.}
    \label{fig:psi_dr4}
\end{figure*}

% Generated by mutual_inclination_sample/host_properties/make_stellar_table.py; new BibTeX entries in stellar_references.bib.
\begingroup
\fontsize{6}{7}\selectfont
\begin{center}
\begin{longtable*}{lcccccccc}
\caption{Stellar parameters for our sample.}\label{tab:star_parameters}\\
\hline
\shortstack{Host\\star\\name} & \shortstack{Sp\\Type} & \shortstack{$T_{\rm eff}$\\(K)} & \shortstack{$R_\star$\\($R_\odot$)} & \shortstack{$M_\star$\\($M_\odot$)} & \shortstack{[Fe/H]\\(dex)} & \shortstack{Age\\(Gyr)} & \shortstack{$d$\\(pc)} & \shortstack{Ref.} \\
\hline
\endfirsthead
\caption[]{Stellar parameters for our sample (continued).}\\
\hline
\shortstack{Host\\star\\name} & \shortstack{Sp\\Type} & \shortstack{$T_{\rm eff}$\\(K)} & \shortstack{$R_\star$\\($R_\odot$)} & \shortstack{$M_\star$\\($M_\odot$)} & \shortstack{[Fe/H]\\(dex)} & \shortstack{Age\\(Gyr)} & \shortstack{$d$\\(pc)} & \shortstack{Ref.} \\
\hline
\endhead
\hline
\multicolumn{9}{r}{Continued on next page}\\
\endfoot
\hline
\multicolumn{9}{l}{\parbox[t]{0.95\textwidth}{%
    \raggedright
\textit{1.} Distances (inverse parallaxes) are from \textit{Gaia} DR4 \citep{GaiaCollaboration2026}.}%
}\\
\multicolumn{9}{l}{\parbox[t]{0.95\textwidth}{%
    \raggedright
\textit{2.} $^{\dagger}$ [M/H] rather than [Fe/H]. $^{\ddagger}$ We adopted a 10\% uncertainty on $M_\star$.}%
}\\
\multicolumn{9}{l}{\parbox[t]{0.95\textwidth}{%
    \raggedright
\textit{3.} The Ref. column lists the references for the spectral type, $T_{\rm eff}$, $R_\star$, $M_\star$, [Fe/H], and age, in that order; a single number means that all six come from the same reference. References:
1. \cite{Turnbull2015};
2. \cite{Luque2019};
3. \cite{BardalezGagliuffi2025};
4. \cite{Stassun2017};
5. \cite{Houk1999};
6. \cite{Johnson2011};
7. \cite{Stassun2019};
8. \cite{Takeda2007};
9. \cite{Teng2023};
10. \cite{Curiel2011};
11. \cite{Rosenthal2021};
12. \cite{Wright2009};
13. \cite{Hill2021};
14. \cite{Takarada2018};
15. \cite{Quirrenbach2019};
16. \cite{Philipot2023};
17. \cite{Frensch2023};
18. \cite{Morales2025};
19. \cite{AngladaEscude2012a};
20. \cite{Feng2022};
21. \cite{AngladaEscude2012b};
22. \cite{Pinamonti2023};
23. \cite{Butler2006b};
24. \cite{Wittenmyer2012};
25. \cite{Ment2018};
26. \cite{Cannon1918};
27. \cite{Jofre2015};
28. \cite{Ruggieri2024};
29. \cite{Liu2014};
30. \cite{Wittenmyer2009};
31. \cite{Venner2024};
32. \cite{Pena2026};
33. \cite{Barbato2018};
34. \cite{Vogt2017};
35. \cite{Wright2011};
36. \cite{Vogt2005};
37. \cite{Naef2010};
38. \cite{Sato2016};
39. \cite{Wu2026};
40. \cite{Jenkins2017};
41. \cite{Rickman2019};
42. \cite{Desort2008};
43. \cite{Borgniet2017};
44. \cite{Wallace2026};
45. \cite{Wittenmyer2013};
46. \cite{Ghezzi2010};
47. \cite{Harakawa2015};
48. \cite{Ruggieri2025};
49. \cite{Xiao2023};
50. \cite{Houk1978};
51. \cite{Tinney2003};
52. \cite{Luhn2019};
53. \cite{Giguere2015};
54. \cite{Fontanet2025};
55. \cite{Mayor2004};
56. \cite{Borgniet2014};
57. \cite{Borgniet2019};
58. \cite{Moutou2015};
59. \cite{LoCurto2010};
60. \cite{McArthur2014};
61. \cite{Teske2016};
62. \cite{Jones2010};
63. \cite{Hebrard2016};
64. \cite{Wittenmyer2014b};
65. \cite{Robertson2012};
66. \cite{Diaz2012};
67. \cite{Benedict2022};
68. \cite{Xiao2026};
69. \cite{Naef2001};
70. \cite{Bouchy2009};
71. \cite{Standing2026};
72. \cite{Campanella2011};
73. \cite{Horner2019};
74. \cite{Marcy2005};
75. \cite{Teng2022};
76. \cite{Cao2026};
77. \cite{Diaz2016};
78. \cite{Segransan2010};
79. \cite{Jenkins2025}.}%
}\\
\endlastfoot
7 CMa & K1III & $4826^{+45}_{-55}$ & $4.87^{+0.17}_{-0.14}$ & $1.34\pm 0.13$\,$^{\ddagger}$ & $0.21\pm 0.10$ & $4.3^{+0.9}_{-1.3}$ & 20.5 & 1,2,2,2,2,2 \\
14 Her & K0 & $5338\pm 25$ & $0.93\pm 0.01$ & $0.97\pm 0.04$ & $0.43\pm 0.07$ & $4.6^{+3.8}_{-1.3}$ & 17.9 & 3,4,4,3,3,3 \\
24 Sex & K0 IV & $5098\pm 44$ & $4.90\pm 0.08$ & $1.54\pm 0.08$ & $-0.03\pm 0.04$ & $2.7\pm 0.4$ & 73.5 & 5,6,6,6,6,6 \\
47 UMa & G0V & $5872^{+93}_{-114}$ & $1.21^{+0.04}_{-0.06}$ & $1.06\pm 0.11$\,$^{\ddagger}$ & $0.04\pm 0.10$\,$^{\dagger}$ & $6.48^{+1.44}_{-1.04}$ & 13.9 & 1,7,7,7,7,8 \\
75 Cet & G3 III & $4809$ & $10.38^{+0.15}_{-0.26}$ & $1.92\pm 0.19$\,$^{\ddagger}$ & $0.10^{+0.08}_{-0.05}$ & \nodata & 81.8 & 9,9,9,9,9,-- \\
$\upsilon$ And & F8 V & $6157\pm 112$ & $1.56$ & $1.30\pm 0.13$\,$^{\ddagger}$ & $0.10\pm 0.01$\,$^{\dagger}$ & $5$ & 13.5 & 10,11,10,10,12,10 \\
$\iota$ Dra & K2 III & $4504\pm 62$ & $11.79\pm 0.24$ & $1.54\pm 0.09$ & $0.03\pm 0.08$ & $2.65\pm 0.74$ & 31.1 & 13 \\
$\gamma$ Lib & K0 III & $4879$ & $12.38^{+0.30}_{-0.24}$ & $1.78\pm 0.24$ & $-0.27^{+0.08}_{-0.10}$ & $2.82^{+1.97}_{-0.82}$ & 49.5 & 9,9,9,9,9,14 \\
\end{longtable*}
\end{center}
\endgroup
% AASTeX version (deluxetable* with \startlongtable: breaks across pages, works in twocolumn mode).
% Generated by mutual_inclination_sample/rv_reference_table/make_table.py; BibTeX entries in rv_references.bib.
\startlongtable
\begin{deluxetable*}{llll}
\tablecaption{Summary of radial-velocity data used in orbital fitting \label{tab:rv_data}}
\tablehead{\colhead{Name} & \colhead{Number of RVs} & \colhead{Observation Baseline} & \colhead{Reference}}
\startdata
7 CMa & 191 & 2000-09-20 to 2019-04-25 & 1,2,3 \\
14 Her & 525 & 1994-04-22 to 2020-02-26 & 3,4,5,6,7,8,9 \\
24 Sex & 91 & 2005-02-04 to 2013-12-12 & 8,9,10 \\
47 UMa & 613 & 1987-06-13 to 2020-03-08 & 3,4,5,6,7,8,9,11,12,13 \\
75 Cet & 145 & 2002-02-06 to 2020-12-07 & 14 \\
$\upsilon$ And & 813 & 1987-09-08 to 2020-01-31 & 3,4,5,6,7,11,15,16,17 \\
$\iota$ Dra & 244 & 2000-05-21 to 2021-02-08 & 16,18 \\
$\gamma$ Lib & 184 & 2002-02-07 to 2021-02-21 & 1,14 \\
\enddata
\tablerefs{1. \cite{Perdelwitz2024}; 2. \cite{Luque2019}; 3. \cite{Buchschacher2015}; 4. \cite{Naef2004}; 5. \cite{Rosenthal2021}; 6. \cite{Wittenmyer2007}; 7. \cite{Moultaka2004}; 8. \cite{Butler2017}; 9. \cite{TalOr2019}; 10. \cite{Johnson2011}; 11. \cite{Fischer2014}; 12. \cite{Wittenmyer2009}; 13. \cite{Fischer2002}; 14. \cite{Teng2023}; 15. \cite{Butler1999}; 16. \cite{Butler2006}; 17. \cite{Harada2025}; 18. \cite{Hill2021}; 19. \cite{Quirrenbach2019}; 20. \cite{Trifonov2015}; 21. \cite{Frensch2023}; 22. \cite{Ribas2023}; 23. \cite{Pinamonti2023}; 24. \cite{Baranne1979}; 25. \cite{Wittenmyer2012}; 26. \cite{Harakawa2015}; 27. \cite{Ment2018}; 28. \cite{Ruggieri2024}; 29. \cite{Fischer2003}; 30. \cite{Fischer2001}; 31. \cite{Minniti2009}; 32. \cite{Santos2001}; 33. \cite{Wittenmyer2017}; 34. \cite{Pena2026}; 35. \cite{Vogt2017}; 36. \cite{Sato2016}; 37. \cite{Jenkins2017}; 38. \cite{Wu2026}; 39. \cite{Rickman2019}; 40. \cite{Mayor2004}; 41. \cite{Wittenmyer2019}; 42. \cite{Wallace2026}; 43. \cite{Wittenmyer2014a}; 44. \cite{Fontanet2025}; 45. \cite{Benatti2017}; 46. \cite{Borgniet2014}; 47. \cite{LoCurto2010}; 48. \cite{Teske2016}; 49. \cite{Jones2010}; 50. \cite{Butler2001}; 51. \cite{Hebrard2016}; 52. \cite{Wittenmyer2014b}; 53. \cite{OToole2007}; 54. \cite{Robertson2012}; 55. \cite{Diaz2012}; 56. \cite{McCarthy2004}; 57. \cite{Pepe2007}; 58. \cite{Jones2002}; 59. \cite{Xiao2026}; 60. \cite{Arriagada2010}; 61. \cite{Naef2001}; 62. \cite{Bouchy2009}; 63. \cite{Teng2022}; 64. \cite{Rosenthal2019}; 65. \cite{Udry2002}; 66. \cite{Couetdic2010}; 67. \cite{Segransan2010}; 68. \cite{Diaz2016}; 69. \cite{Robertson2012b}; 70. \cite{Haghighipour2012}; 71. \cite{Jenkins2025}.}
\end{deluxetable*}

%% Orbital parameters of the 70-system sample. Generated by make_orbit_table_sheet70.py from
%% "mutual_inclination_cold_jupiters - 70_RV_full_sample.csv" (+ orbit rows of the same runs for planets the sheet leaves blank).
\startlongtable
\begin{deluxetable*}{llccccccc}
\tabletypesize{\scriptsize}
\tablecaption{Orbital parameters from the joint RV + Gaia DR4 (+ Hipparcos) fits\label{tab:orbit_parameters}}
\tablehead{
\colhead{Host star} & \colhead{Planet} & \colhead{$i$} & \colhead{$\Omega$} & \colhead{$P$} & \colhead{$e$} &
\colhead{$\omega$} & \colhead{$a$} & \colhead{$M_{\rm p}$} \\
\colhead{} & \colhead{} & \colhead{(deg)} & \colhead{(deg)} & \colhead{(day)} & \colhead{} & \colhead{(deg)} & \colhead{(au)} & \colhead{($M_{\rm Jup}$)}
}
\startdata
HD~12661 & b & $32^{+4}_{-4}$ & $126^{+6}_{-7}$ & $262.36^{+0.01}_{-0.02}$ & $0.360^{+0.005}_{-0.004}$ & $119^{+1}_{-1}$ & $0.86^{+0.02}_{-0.03}$ & $4.6^{+0.6}_{-0.6}$ \\
 & c & $30^{+1}_{-2}$ & $126^{+3}_{-4}$ & $1697^{+2}_{-2}$ & $0.03^{+0.01}_{-0.01}$ & $298^{+26}_{-26}$ & $3.0^{+0.1}_{-0.1}$ & $3.9^{+0.3}_{-0.2}$ \\
HD~113337 & b & $156^{+2}_{-2}$ & $236^{+5}_{-5}$ & $323.0^{+0.4}_{-0.4}$ & $0.36^{+0.03}_{-0.03}$ & $44^{+4}_{-5}$ & $1.0^{+0.1}_{-0.1}$ & $7.7^{+1.1}_{-0.9}$ \\
 & c & $154^{+1}_{-1}$ & $230^{+3}_{-3}$ & $3828^{+35}_{-26}$ & $0.28^{+0.02}_{-0.02}$ & $180^{+5}_{-6}$ & $5.4^{+0.4}_{-0.3}$ & $18.8^{+2.6}_{-2.0}$ \\
HD~82943 & c & $19^{+2}_{-2}$ & $329^{+6}_{-5}$ & $219.84^{+0.03}_{-0.03}$ & $0.43^{+0.01}_{-0.01}$ & $297^{+2}_{-2}$ & $0.73^{+0.03}_{-0.02}$ & $4.5^{+0.5}_{-0.6}$ \\
 & b & $20^{+2}_{-1}$ & $338^{+4}_{-4}$ & $441.9^{+0.2}_{-0.1}$ & $0.19^{+0.02}_{-0.02}$ & $306^{+5}_{-5}$ & $1.16^{+0.04}_{-0.03}$ & $4.2^{+0.4}_{-0.4}$ \\
HD~111232 & b & $107^{+1}_{-1}$ & $39^{+1}_{-1}$ & $1168.7^{+0.2}_{-0.3}$ & $0.210^{+0.002}_{-0.002}$ & $274.9^{+0.8}_{-0.4}$ & $2.1^{+0.1}_{-0.1}$ & $8.2^{+0.8}_{-0.5}$ \\
 & c & $109^{+1}_{-2}$ & $43^{+4}_{-4}$ & $30940^{+9008}_{-9638}$ & $0.43^{+0.06}_{-0.07}$ & $170^{+9}_{-10}$ & $20.0^{+2.8}_{-4.7}$ & $22.4^{+2.2}_{-2.1}$ \\
\enddata
\tablecomments{Values are the maximum a posteriori (MAP) estimates of the marginal posteriors, and uncertainties span the 68\% (1$\sigma$) highest-density interval.}
\end{deluxetable*}

\startlongtable
\begin{deluxetable*}{llccccccc}
\tabletypesize{\scriptsize}
\tablecaption{Mutual inclinations of the planet pairs\label{tab:mutual_inclination}}
\tablehead{
\colhead{Host star} & \colhead{Planet pair} & \colhead{$\psi^{*}$} & \colhead{$\psi$ 95.4\% HDR} &
\colhead{$\mathcal{B}_{\rm coplanar}$} & \colhead{$\mathcal{B}_{\psi<5^\circ}$} &
\colhead{$\mathcal{B}_{\psi<10^\circ}$} & \colhead{$\mathcal{B}_{\psi<20^\circ}$} & \colhead{Misaligned?} \\
\colhead{} & \colhead{} & \colhead{(deg)} & \colhead{(deg)} & \colhead{} & \colhead{} & \colhead{} & \colhead{} & \colhead{}
}
\startdata
HD~12661 & b--c & $3.60^{+3.65}_{-2.10}$ & [0.30, 12.30] & 339 & 579 & 1260 & $1.7\times10^{4}$ & No \\
HD~113337 & b--c & $3.85^{+2.10}_{-1.90}$ & [0.50, 8.05] & 430 & 1070 & $3\times10^{4}$ & $>5.27\times10^{5}$ & No \\
HD~82943 & c--b & $4.15^{+2.20}_{-2.00}$ & [0.60, 8.75] & 344 & 806 & $1.1\times10^{4}$ & $>5.27\times10^{5}$ & No \\
HD~111232 & b--c & $4.65^{+3.45}_{-2.75}$ & [0.65, 12.75] & 242 & 401 & 852 & $6.58\times10^{4}$ & No \\
HD~128311 & b--c & $6.55^{+4.50}_{-3.95}$ & [0.35, 19.05] & 137 & 190 & 305 & 835 & No \\
HD~183263 & b--c & $7.45^{+9.90}_{-3.70}$ & [0.95, 25.50] & 62.2 & 79.7 & 98.6 & 185 & No \\
GJ~676~A & b--c & $8.30^{+2.35}_{-2.05}$ & [4.20, 12.95] & 12.2 & 25.2 & 392 & $>5.27\times10^{5}$ & No \\
HD~28185 & b--c & $9.20^{+5.55}_{-4.30}$ & [1.55, 19.60] & 69.3 & 80 & 130 & 1200 & No \\
\enddata
\tablecomments{*Values are the maximum a posteriori (MAP) estimates of the marginal posteriors, and uncertainties span the 68\% (1$\sigma$) highest-density interval. $\mathcal{B}_{\rm coplanar}$ is the Savage--Dickey Bayes factor for exact coplanarity against isotropic orientations. $\mathcal{B}_{\psi<X}$ is the Bayes factor for $\psi<X$ against $\psi>X$. $^{\dagger}$At least one planet has a bimodal (prograde/retrograde) inclination posterior (Table~\ref{tab:orbit_parameters}). For these systems, all values are computed from all posterior draws, so both inclination modes enter with their posterior weights. $^{\ddagger}$The all-draws $\psi$ posterior extends to large $\psi$, and its global MAP is $\psi=122.35^{+30.70}_{-44.45}$ deg for HD~72659 and $\psi=66.25^{+21.75}_{-30.80}$ deg for HD~48265. The listed $\psi$ and 95.4\% HDR are for the low-$\psi$ solution: the low-$\psi$ peak of the posterior for HD~72659, and the 35\% of draws with $i_b>90^\circ$, which form a low-$\psi$ shoulder, for HD~48265.}
\end{deluxetable*}

% Fitting figures of the 46 planet pairs, in the row order of the psi ridgeline figure
% (aligned pairs by psi MAP, then misaligned pairs by psi MAP). Generated by make_fitting_appendix_tex.py.
% Use: \input{fitting_figures_appendix} (needs graphicx). Each figure is followed by \clearpage
% (one figure per page; also avoids "Too many unprocessed floats").
%
% Folder holding the PNGs -- change this one line (no trailing slash):
\def\fitfigdir{figures}

% ---------------- aligned pairs (ridge plot order: psi MAP ascending) ----------------

% HD 12661 b-c, run 16965, psi MAP 3.60 deg
\begin{figure*}[tp]
    \centering
    \includegraphics[width=0.9\linewidth]{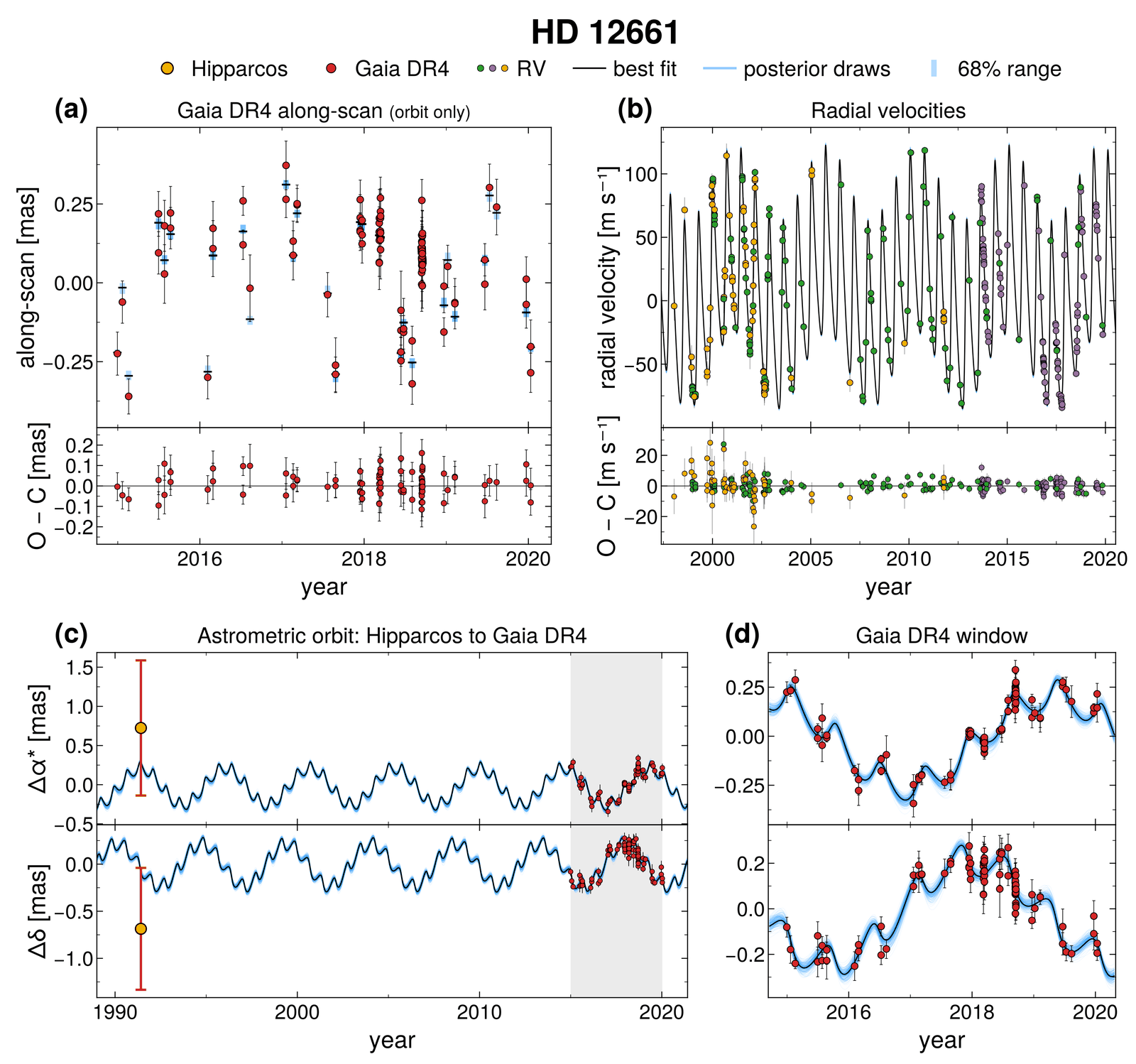}
    \caption{3-D Keplerian orbital models and data of HD~12661~b$\&$c using \textit{Gaia} DR4 epoch astrometry, RVs and \textit{Hipparcos} astrometry. Similar to Figure~\ref{fig:model}.}
    \label{fig:fit_hd12661}
\end{figure*}
\clearpage

% HD 82943 c-b, run 16952, psi MAP 4.15 deg
\begin{figure*}[tp]
    \centering
    \includegraphics[width=0.9\linewidth]{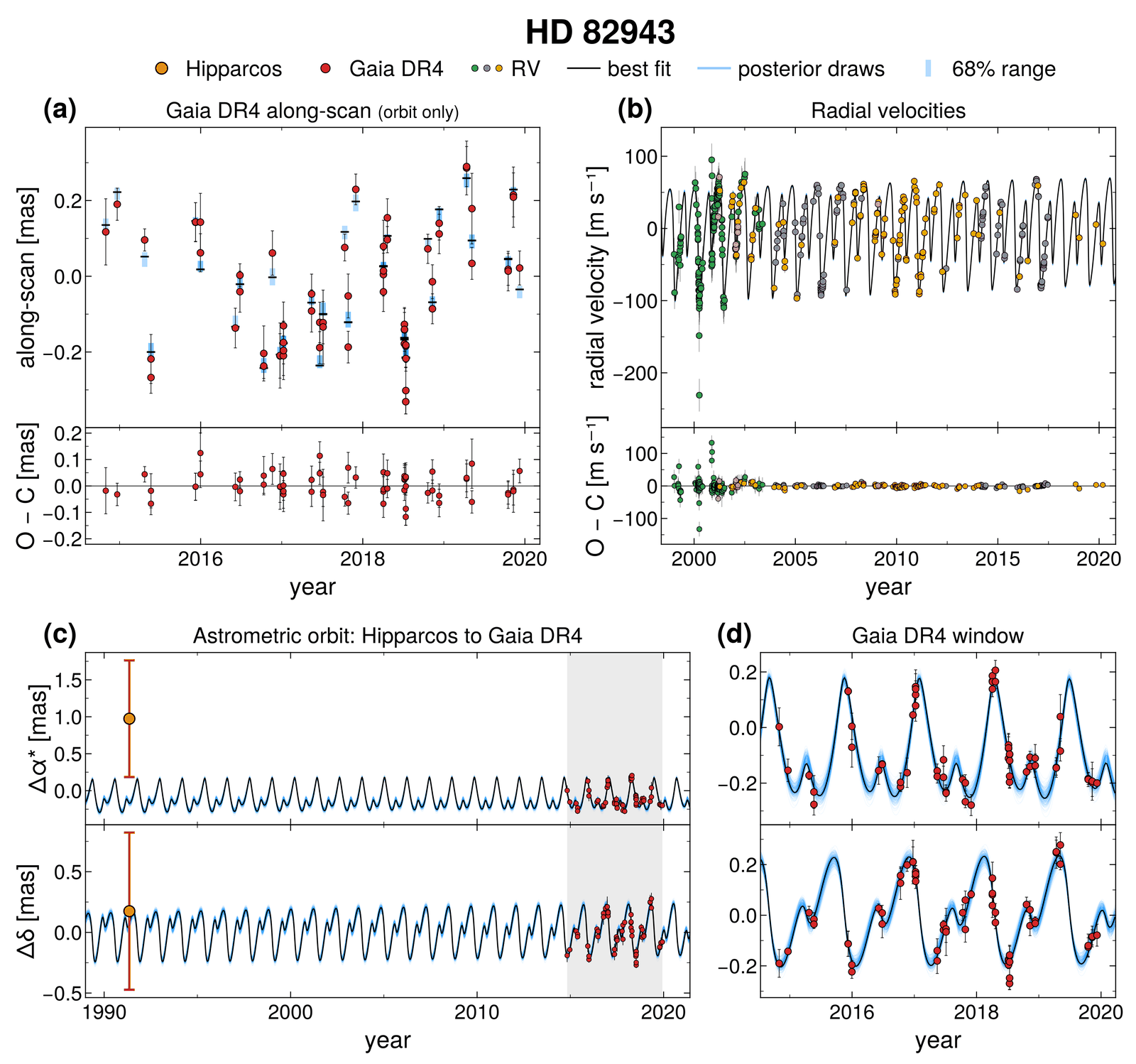}
    \caption{3-D Keplerian orbital models and data of HD~82943~b$\&$c using \textit{Gaia} DR4 epoch astrometry, RVs and \textit{Hipparcos} astrometry. Similar to Figure~\ref{fig:model}.}
    \label{fig:fit_hd82943}
\end{figure*}
\clearpage

% HD 111232 b-c, run 17138, psi MAP 4.65 deg
\begin{figure*}[tp]
    \centering
    \includegraphics[width=0.9\linewidth]{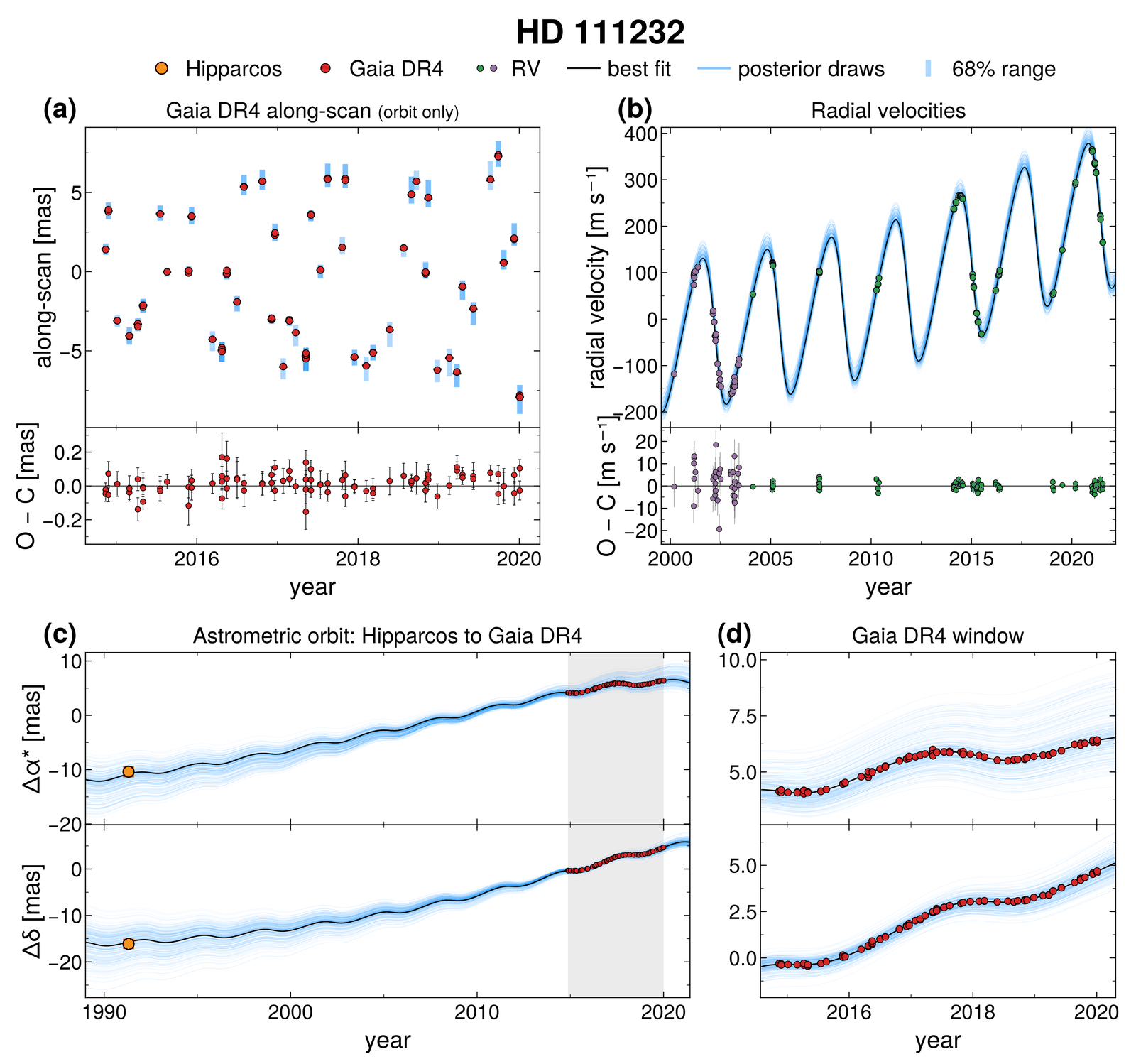}
    \caption{3-D Keplerian orbital models and data of HD~111232~b$\&$c using \textit{Gaia} DR4 epoch astrometry, RVs and \textit{Hipparcos} astrometry. Similar to Figure~\ref{fig:model}.}
    \label{fig:fit_hd111232}
\end{figure*}
\clearpage

% HD 128311 b-c, run 16957, psi MAP 6.55 deg
\begin{figure*}[tp]
    \centering
    \includegraphics[width=0.9\linewidth]{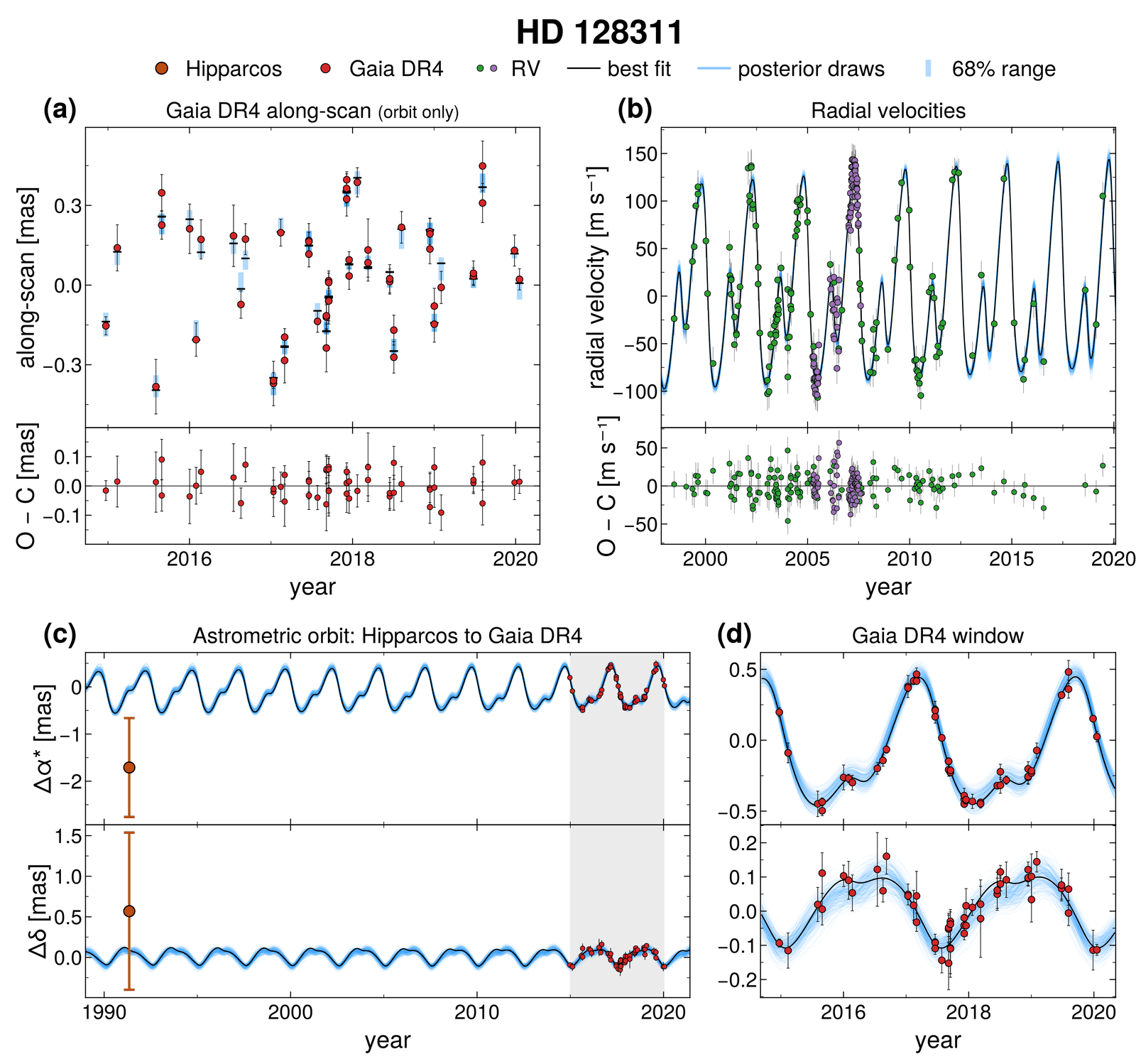}
    \caption{3-D Keplerian orbital models and data of HD~128311~b$\&$c using \textit{Gaia} DR4 epoch astrometry, RVs and \textit{Hipparcos} astrometry. Similar to Figure~\ref{fig:model}.}
    \label{fig:fit_hd128311}
\end{figure*}
\clearpage

% HD 183263 b-c, run 16966, psi MAP 7.45 deg
\begin{figure*}[tp]
    \centering
    \includegraphics[width=0.9\linewidth]{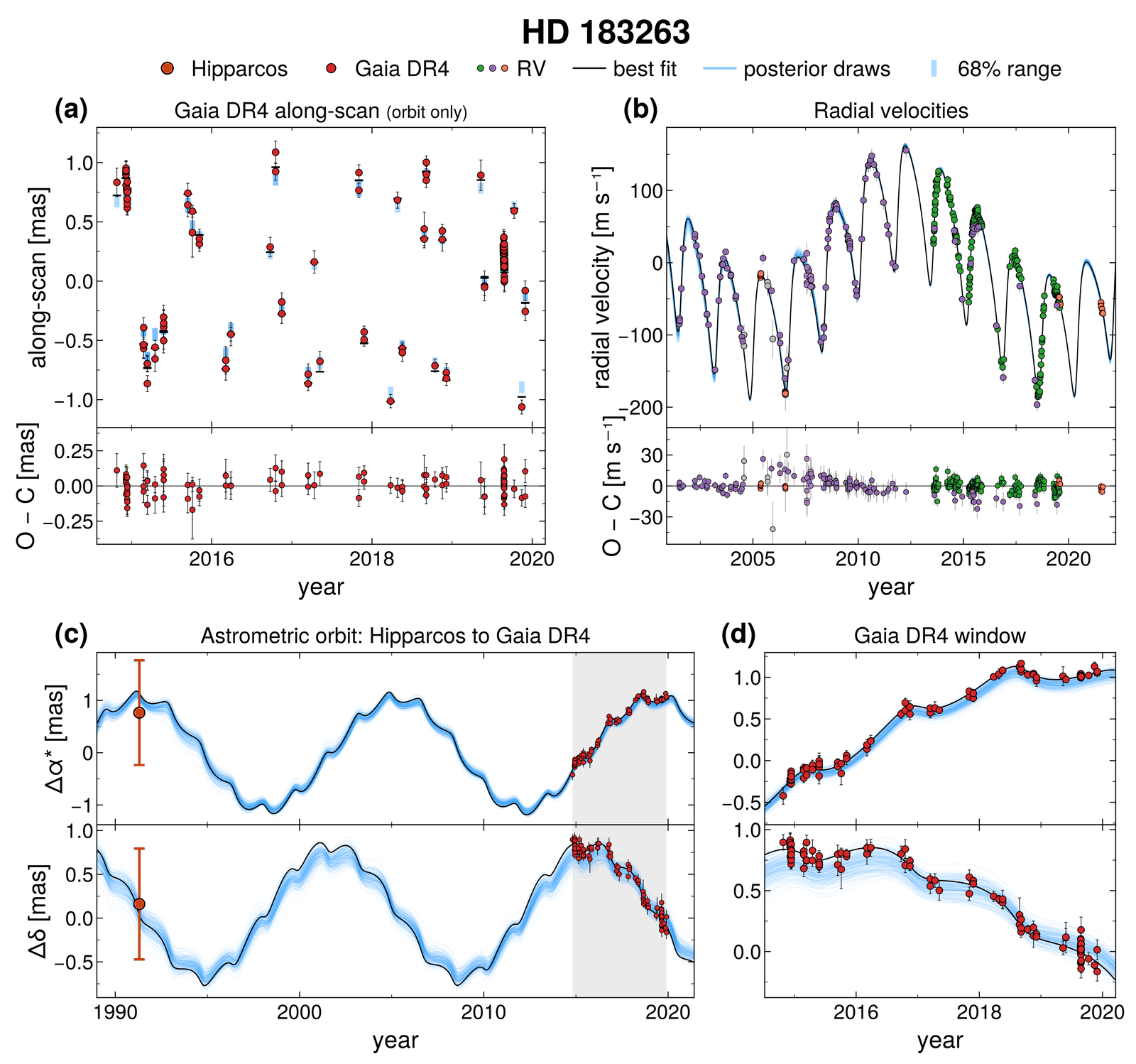}
    \caption{3-D Keplerian orbital models and data of HD~183263~b$\&$c using \textit{Gaia} DR4 epoch astrometry, RVs and \textit{Hipparcos} astrometry. Similar to Figure~\ref{fig:model}.}
    \label{fig:fit_hd183263}
\end{figure*}
\clearpage

% GJ 676 A b-c, run 29334, psi MAP 8.30 deg
\begin{figure*}[tp]
    \centering
    \includegraphics[width=0.9\linewidth]{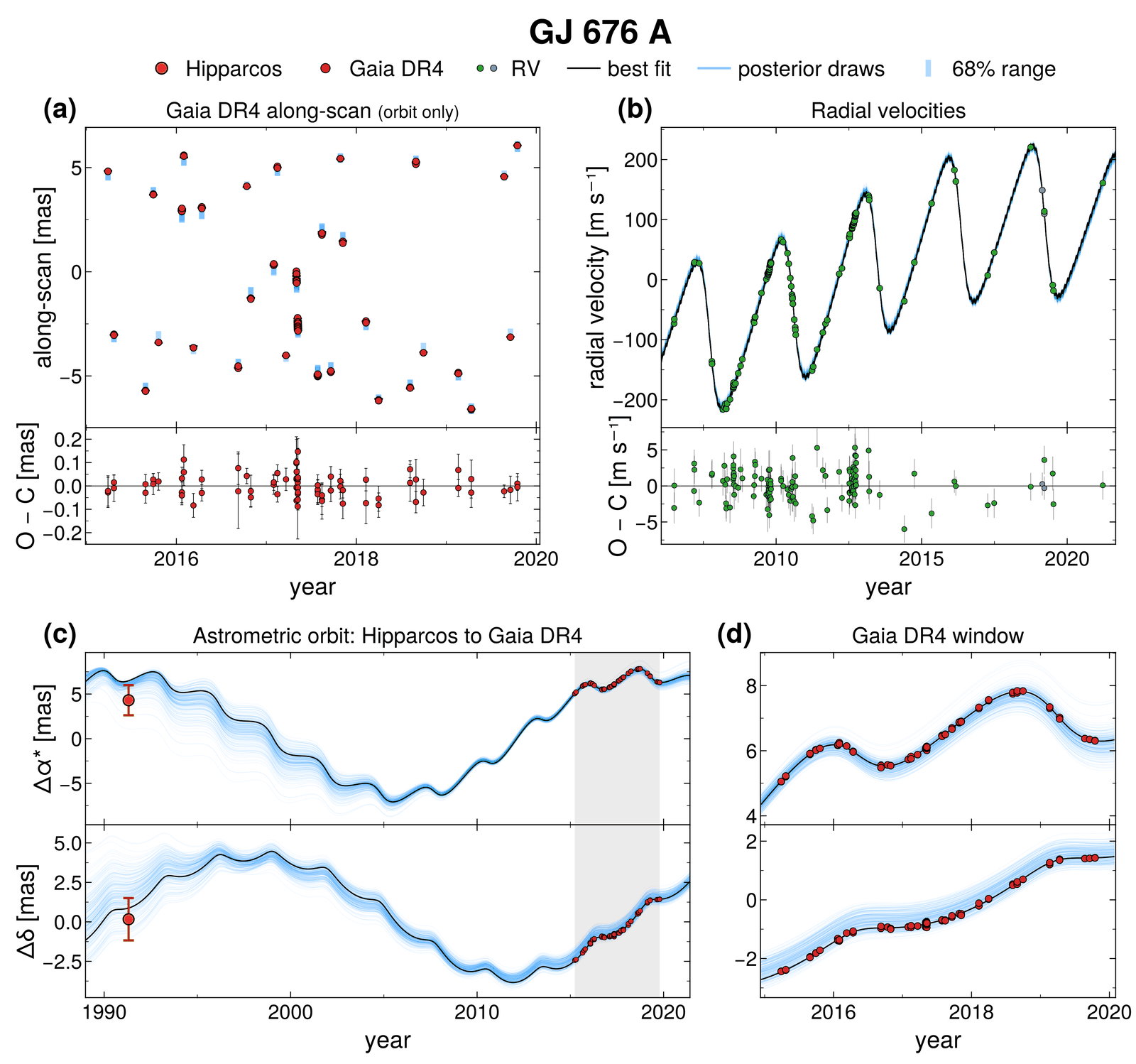}
    \caption{3-D Keplerian orbital models and data of GJ~676~A~b, c, d$\&$e using \textit{Gaia} DR4 epoch astrometry, RVs and \textit{Hipparcos} astrometry. Similar to Figure~\ref{fig:model}.}
    \label{fig:fit_gj676a}
\end{figure*}
\clearpage

% HD 28185 b-c, run 17560, psi MAP 9.20 deg
\begin{figure*}[tp]
    \centering
    \includegraphics[width=0.9\linewidth]{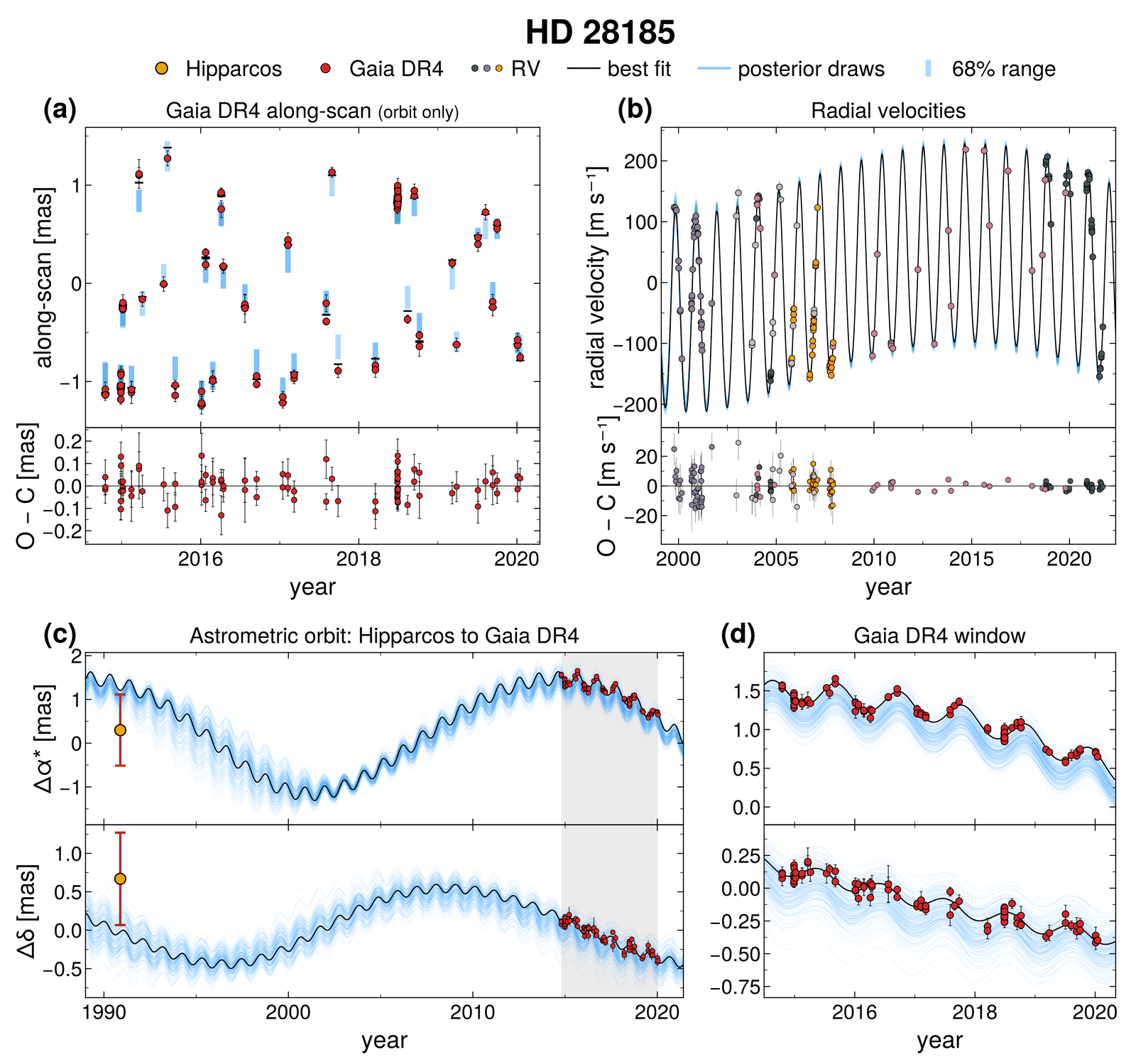}
    \caption{3-D Keplerian orbital models and data of HD~28185~b$\&$c using \textit{Gaia} DR4 epoch astrometry, RVs and \textit{Hipparcos} astrometry. Similar to Figure~\ref{fig:model}.}
    \label{fig:fit_hd28185}
\end{figure*}
\clearpage

% 14 Her b-c, run 16872, psi MAP 9.30 deg
\begin{figure*}[tp]
    \centering
    \includegraphics[width=0.9\linewidth]{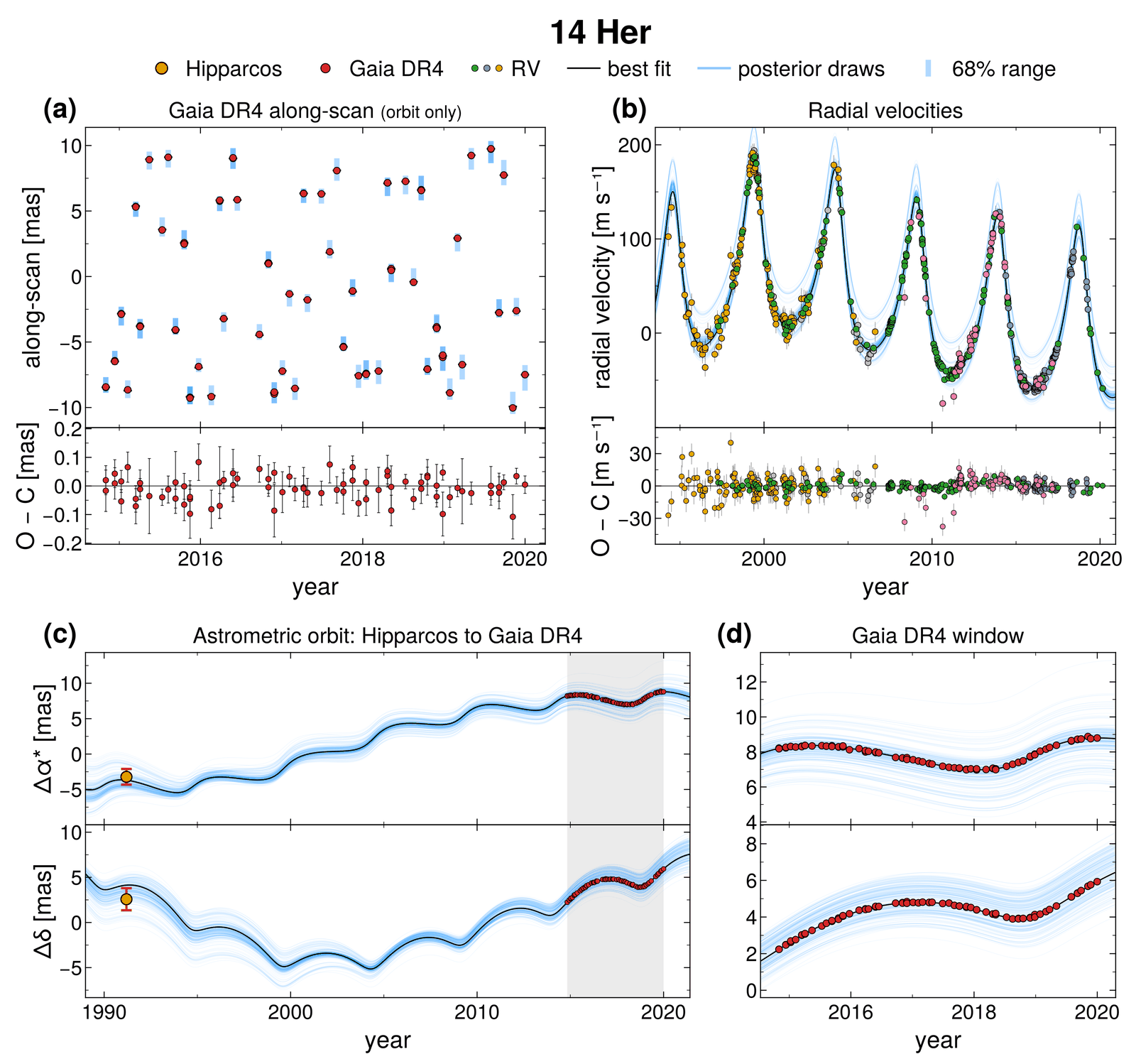}
    \caption{3-D Keplerian orbital models and data of 14~Her~b$\&$c using \textit{Gaia} DR4 epoch astrometry, RVs and \textit{Hipparcos} astrometry. Similar to Figure~\ref{fig:model}.}
    \label{fig:fit_14her}
\end{figure*}
\clearpage

% HD 181433 c-d, run 29335, psi MAP 9.70 deg
\begin{figure*}[tp]
    \centering
    \includegraphics[width=0.9\linewidth]{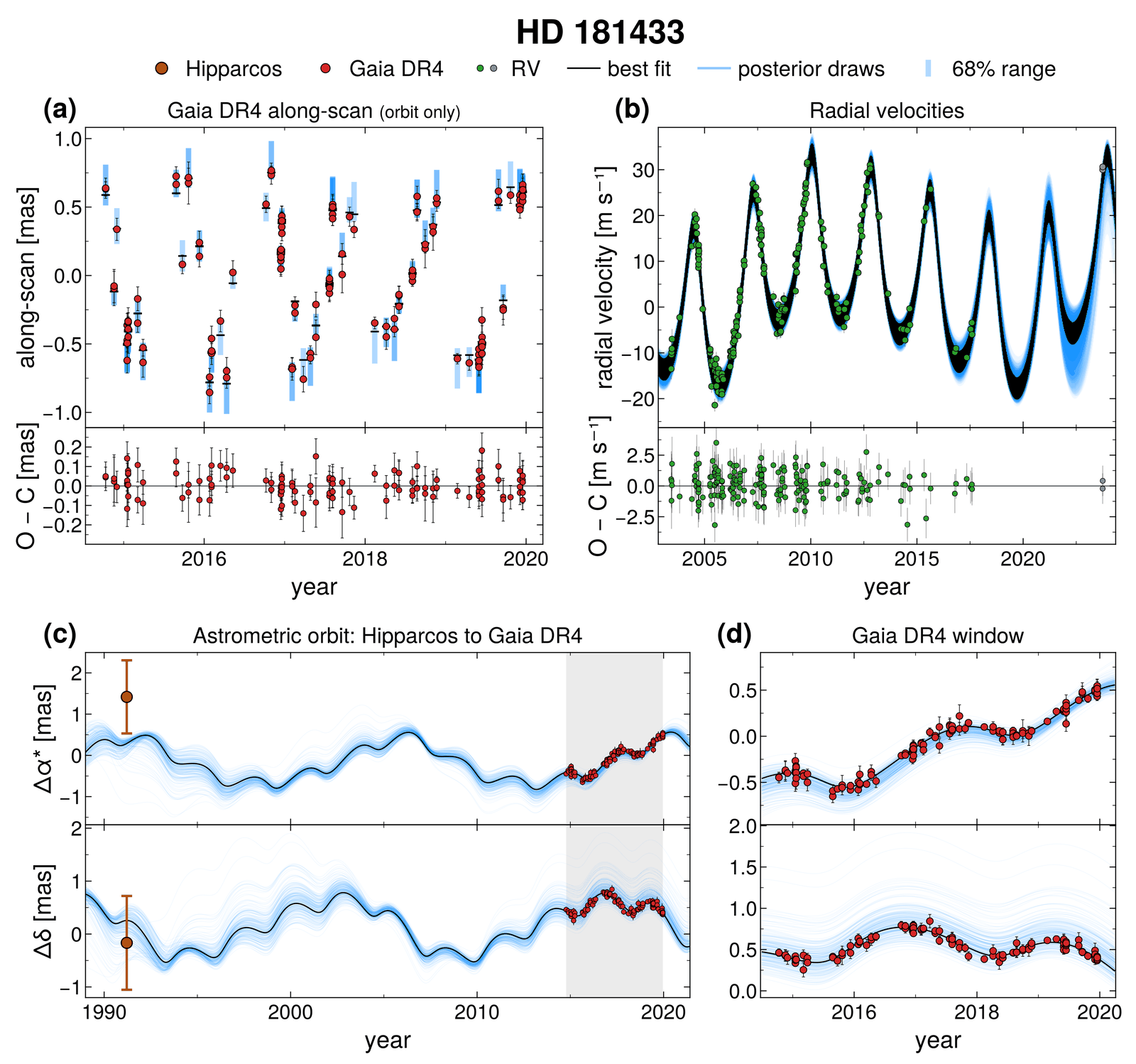}
    \caption{3-D Keplerian orbital models and data of HD~181433~b, c$\&$d using \textit{Gaia} DR4 epoch astrometry, RVs and \textit{Hipparcos} astrometry. Similar to Figure~\ref{fig:model}.}
    \label{fig:fit_hd181433}
\end{figure*}
\clearpage

% HD 72659 b-c, run 29816_iclt90, psi MAP 9.80 deg
\begin{figure*}[tp]
    \centering
    \includegraphics[width=0.9\linewidth]{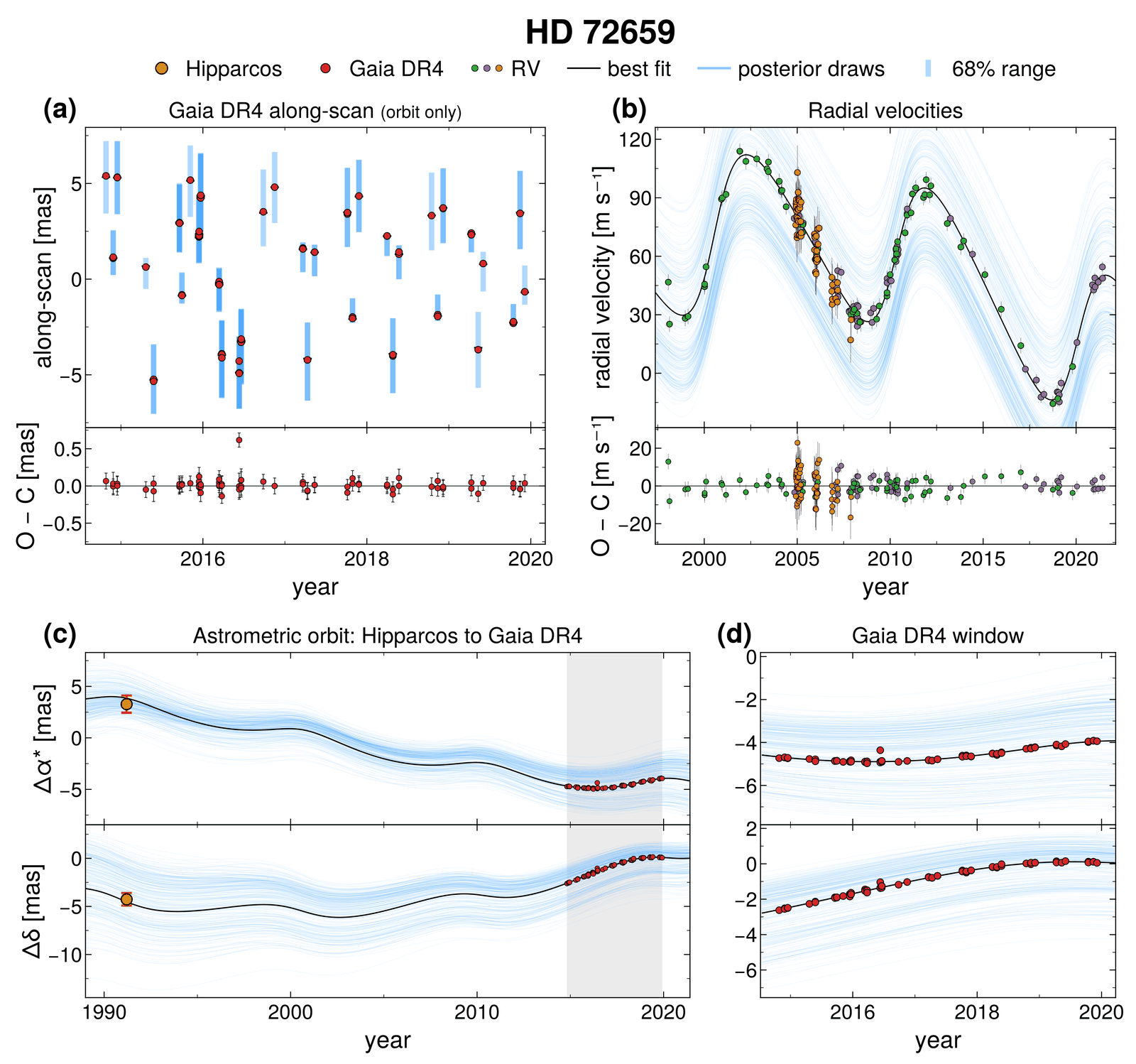}
    \caption{3-D Keplerian orbital models and data of HD~72659~b$\&$c using \textit{Gaia} DR4 epoch astrometry, RVs and \textit{Hipparcos} astrometry. Similar to Figure~\ref{fig:model}.}
    \label{fig:fit_hd72659}
\end{figure*}
\clearpage

% HD 66428 b-c, run 16946_icgt90, psi MAP 10.05 deg
\begin{figure*}[tp]
    \centering
    \includegraphics[width=0.9\linewidth]{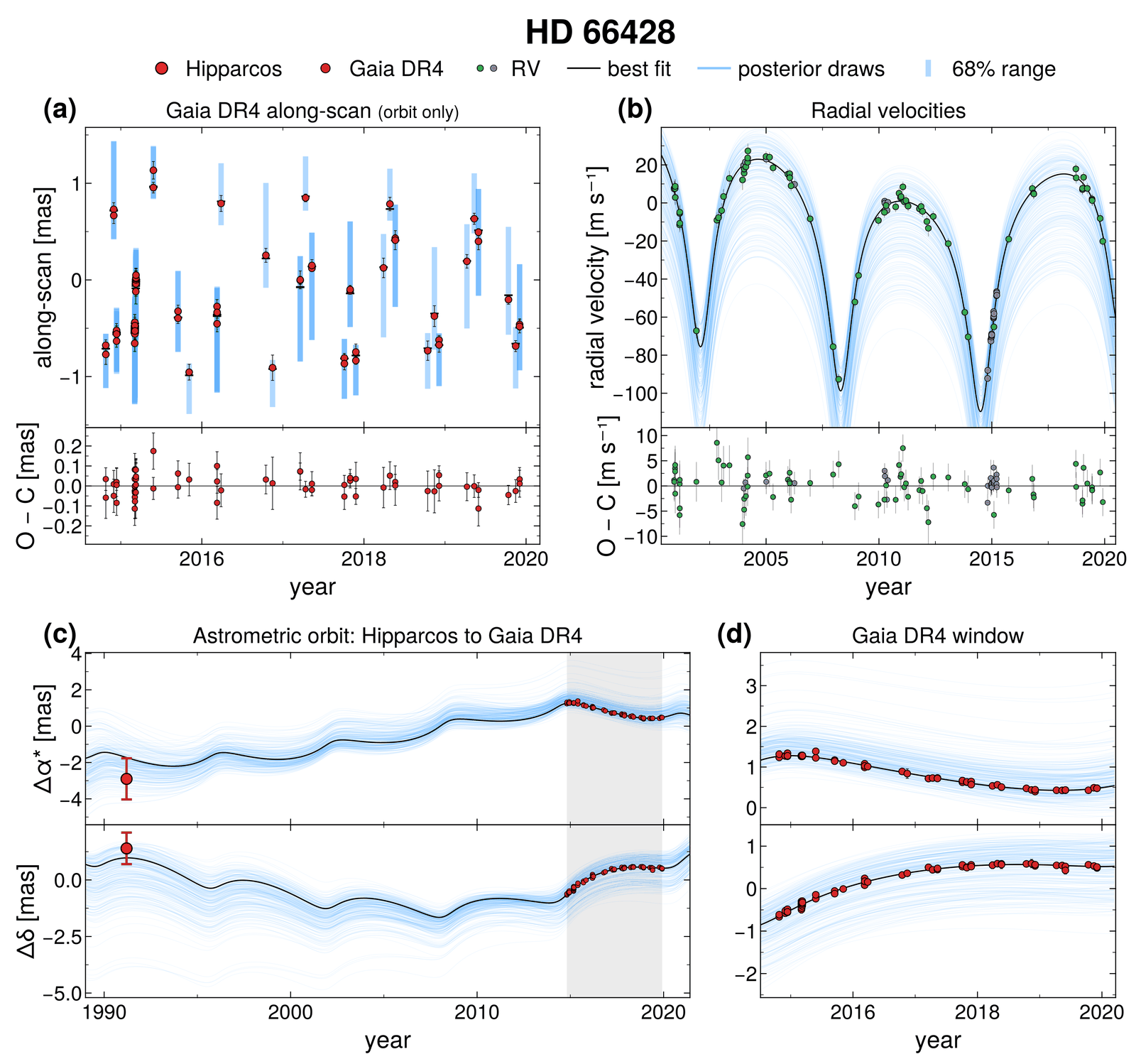}
    \caption{3-D Keplerian orbital models and data of HD~66428~b$\&$c using \textit{Gaia} DR4 epoch astrometry, RVs and \textit{Hipparcos} astrometry. Similar to Figure~\ref{fig:model}.}
    \label{fig:fit_hd66428}
\end{figure*}
\clearpage

% HD 164604 b-c, run 16943, psi MAP 10.15 deg
\begin{figure*}[tp]
    \centering
    \includegraphics[width=0.9\linewidth]{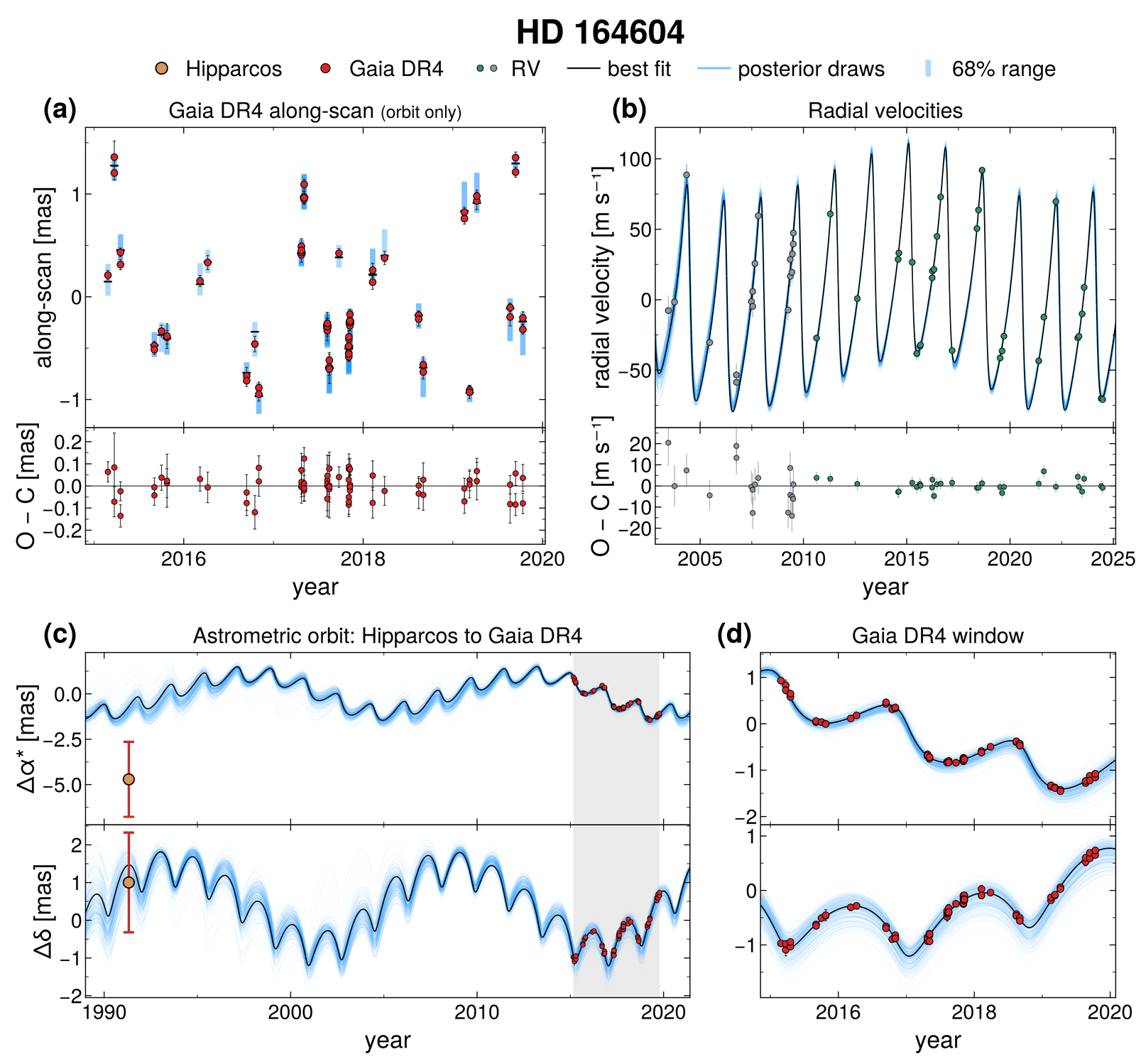}
    \caption{3-D Keplerian orbital models and data of HD~164604~b$\&$c using \textit{Gaia} DR4 epoch astrometry, RVs and \textit{Hipparcos} astrometry. Similar to Figure~\ref{fig:model}.}
    \label{fig:fit_hd164604}
\end{figure*}
\clearpage

% HD 156279 b-c, run 16963, psi MAP 10.20 deg
\begin{figure*}[tp]
    \centering
    \includegraphics[width=0.9\linewidth]{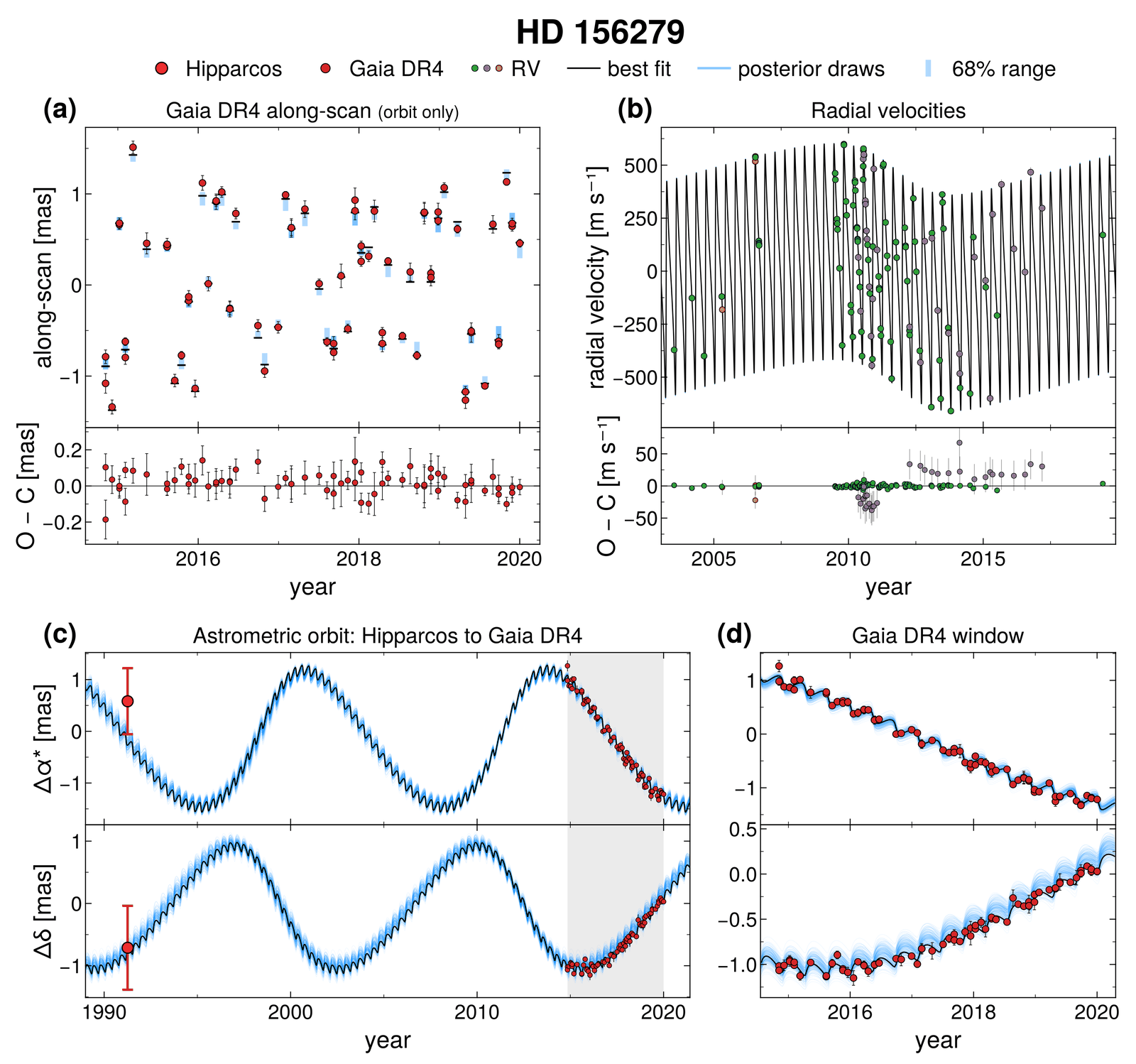}
    \caption{3-D Keplerian orbital models and data of HD~156279~b$\&$c using \textit{Gaia} DR4 epoch astrometry, RVs and \textit{Hipparcos} astrometry. Similar to Figure~\ref{fig:model}.}
    \label{fig:fit_hd156279}
\end{figure*}
\clearpage

% HD 155358 b-c, run 16996, psi MAP 10.20 deg
\begin{figure*}[tp]
    \centering
    \includegraphics[width=0.9\linewidth]{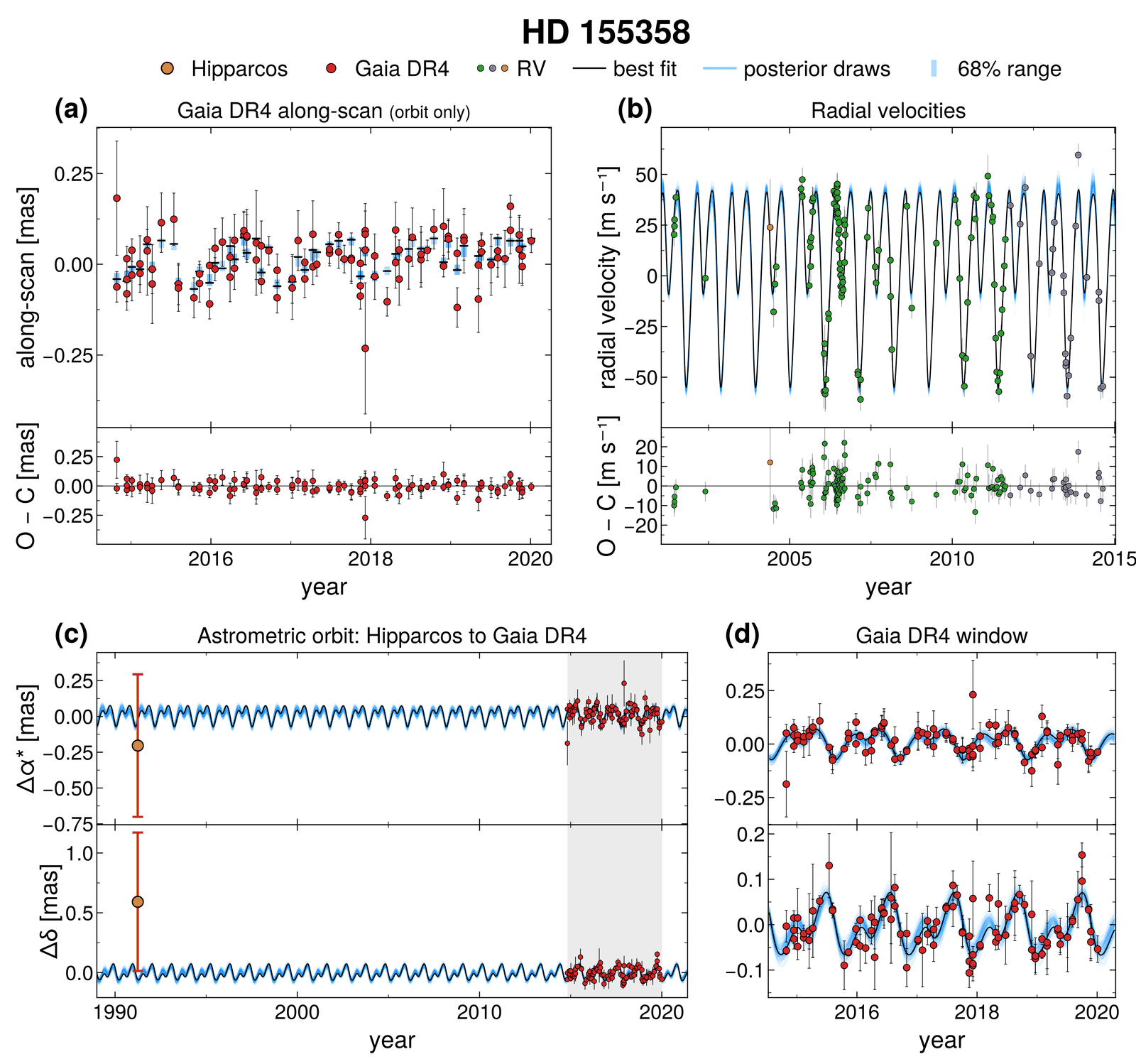}
    \caption{3-D Keplerian orbital models and data of HD~155358~b$\&$c using \textit{Gaia} DR4 epoch astrometry, RVs and \textit{Hipparcos} astrometry. Similar to Figure~\ref{fig:model}.}
    \label{fig:fit_hd155358}
\end{figure*}
\clearpage

% HD 65216 b-c, run 16960, psi MAP 11.95 deg
\begin{figure*}[tp]
    \centering
    \includegraphics[width=0.9\linewidth]{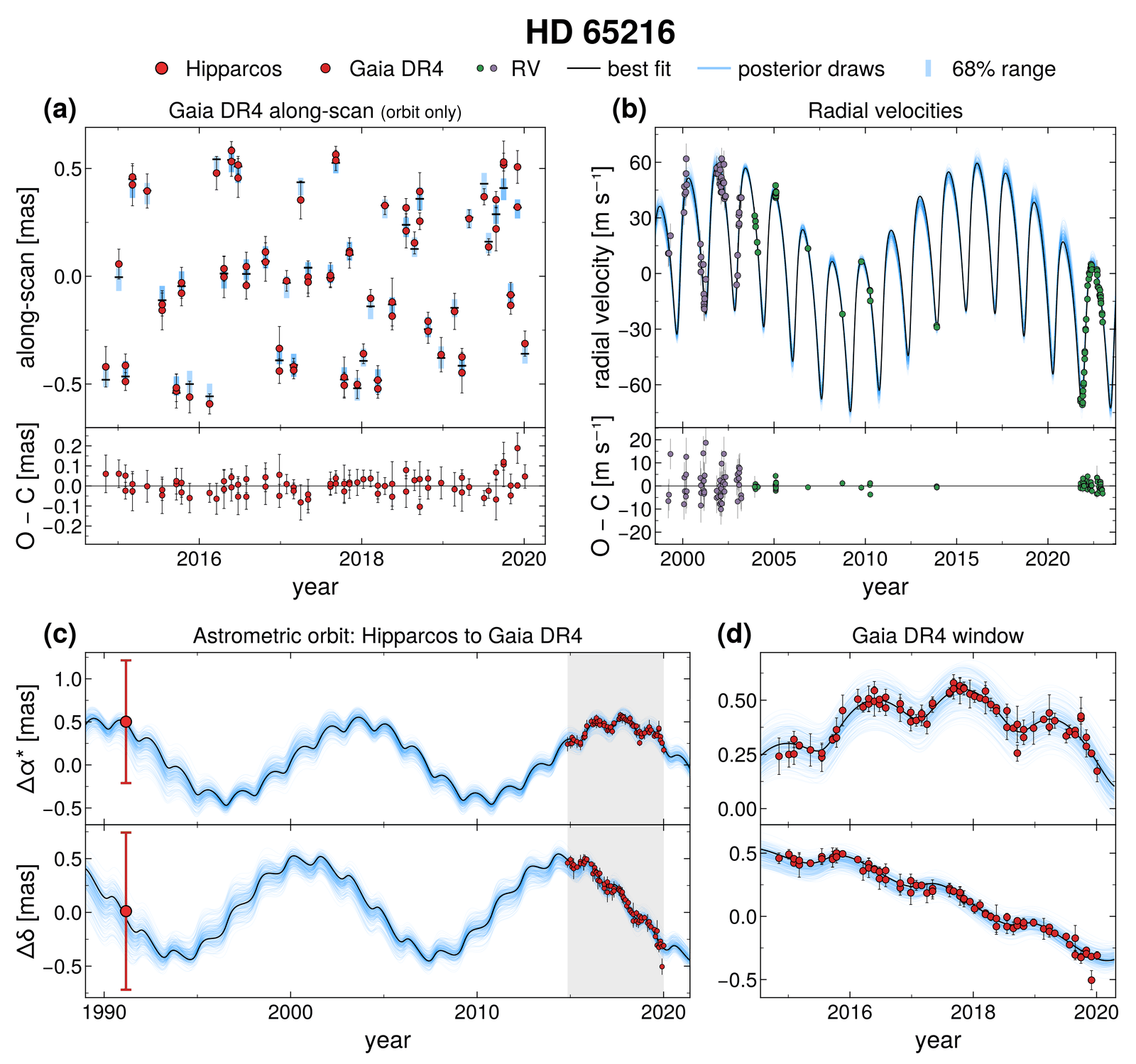}
    \caption{3-D Keplerian orbital models and data of HD~65216~b$\&$c using \textit{Gaia} DR4 epoch astrometry, RVs and \textit{Hipparcos} astrometry. Similar to Figure~\ref{fig:model}.}
    \label{fig:fit_hd65216}
\end{figure*}
\clearpage

% BD-210397 b-c, run 16951, psi MAP 13.25 deg
\begin{figure*}[tp]
    \centering
    \includegraphics[width=0.9\linewidth]{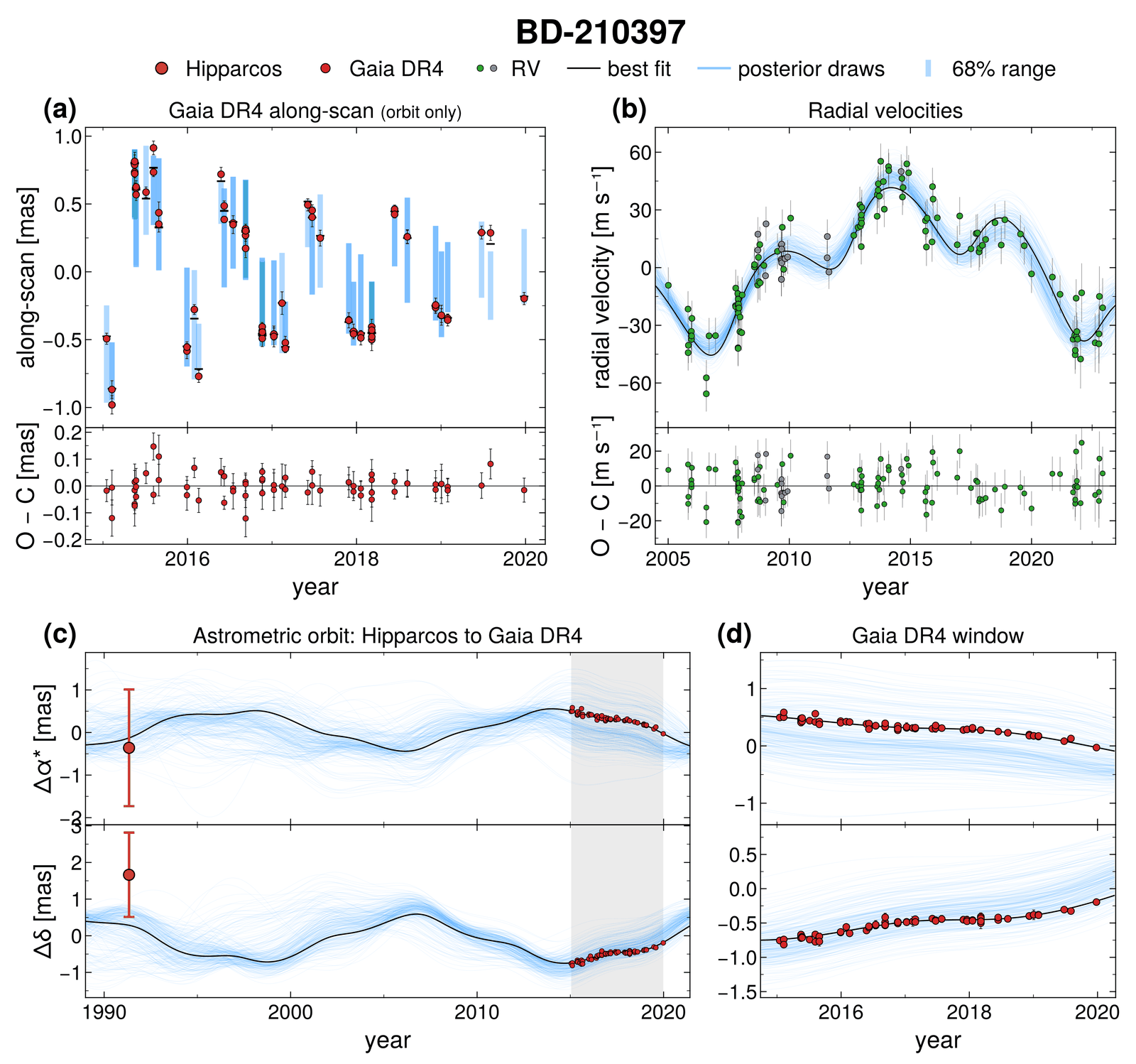}
    \caption{3-D Keplerian orbital models and data of BD$-$21~397~b$\&$c using \textit{Gaia} DR4 epoch astrometry, RVs and \textit{Hipparcos} astrometry. Similar to Figure~\ref{fig:model}.}
    \label{fig:fit_bd-210397}
\end{figure*}
\clearpage

% HD 202206 b-c, run 16876, psi MAP 14.65 deg
\begin{figure*}[tp]
    \centering
    \includegraphics[width=0.9\linewidth]{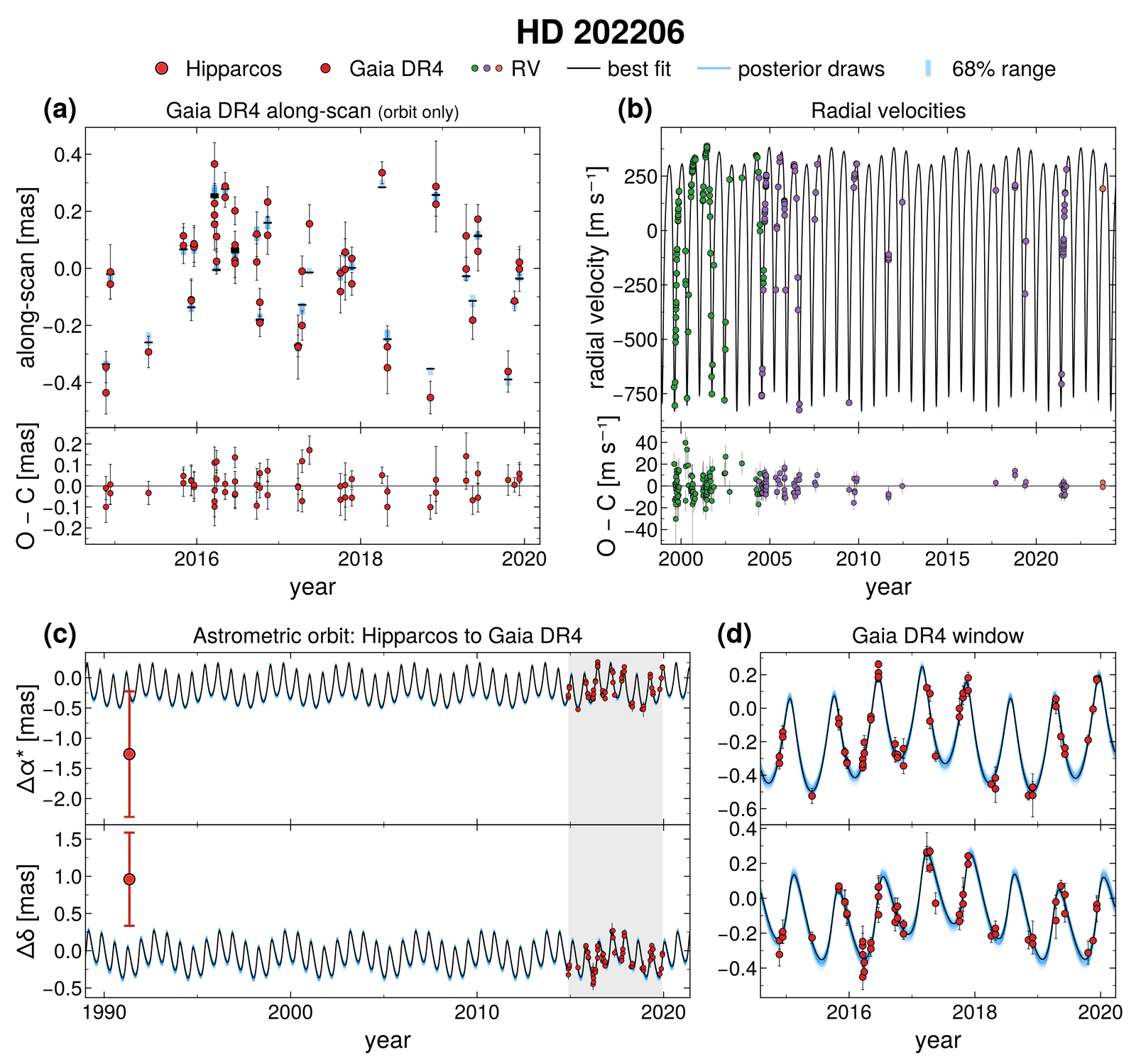}
    \caption{3-D Keplerian orbital models and data of HD~202206~b$\&$c using \textit{Gaia} DR4 epoch astrometry, RVs and \textit{Hipparcos} astrometry. Similar to Figure~\ref{fig:model}.}
    \label{fig:fit_hd202206}
\end{figure*}
\clearpage

% GJ 317 b-c, run 17111, psi MAP 14.65 deg
\begin{figure*}[tp]
    \centering
    \includegraphics[width=0.9\linewidth]{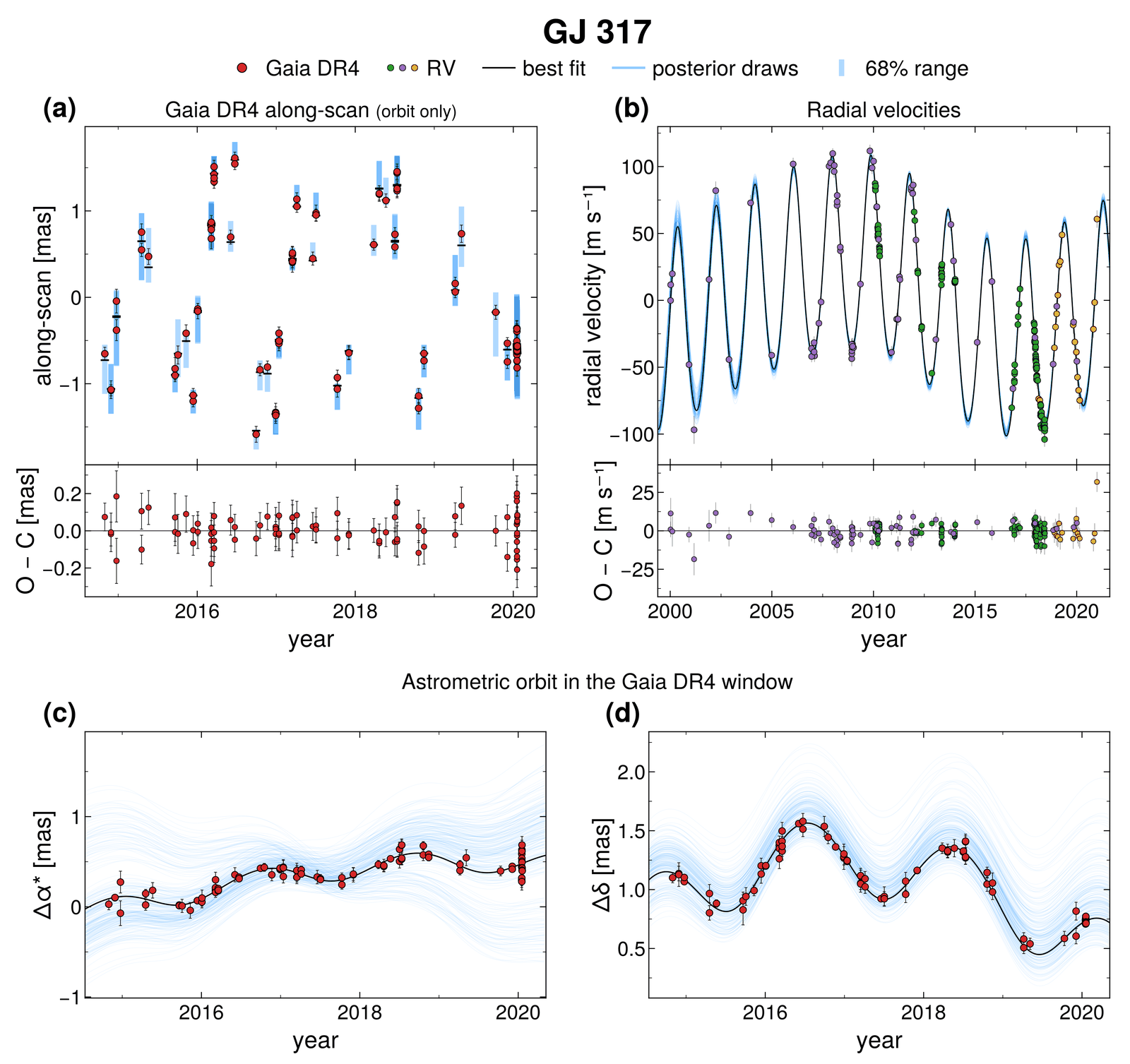}
    \caption{3-D Keplerian orbital models and data of GJ~317~b$\&$c using \textit{Gaia} DR4 epoch astrometry and RVs. Similar to Figure~\ref{fig:model}.}
    \label{fig:fit_gj317}
\end{figure*}
\clearpage

% HD 92788 b-c, run 16964, psi MAP 19.70 deg
\begin{figure*}[tp]
    \centering
    \includegraphics[width=0.9\linewidth]{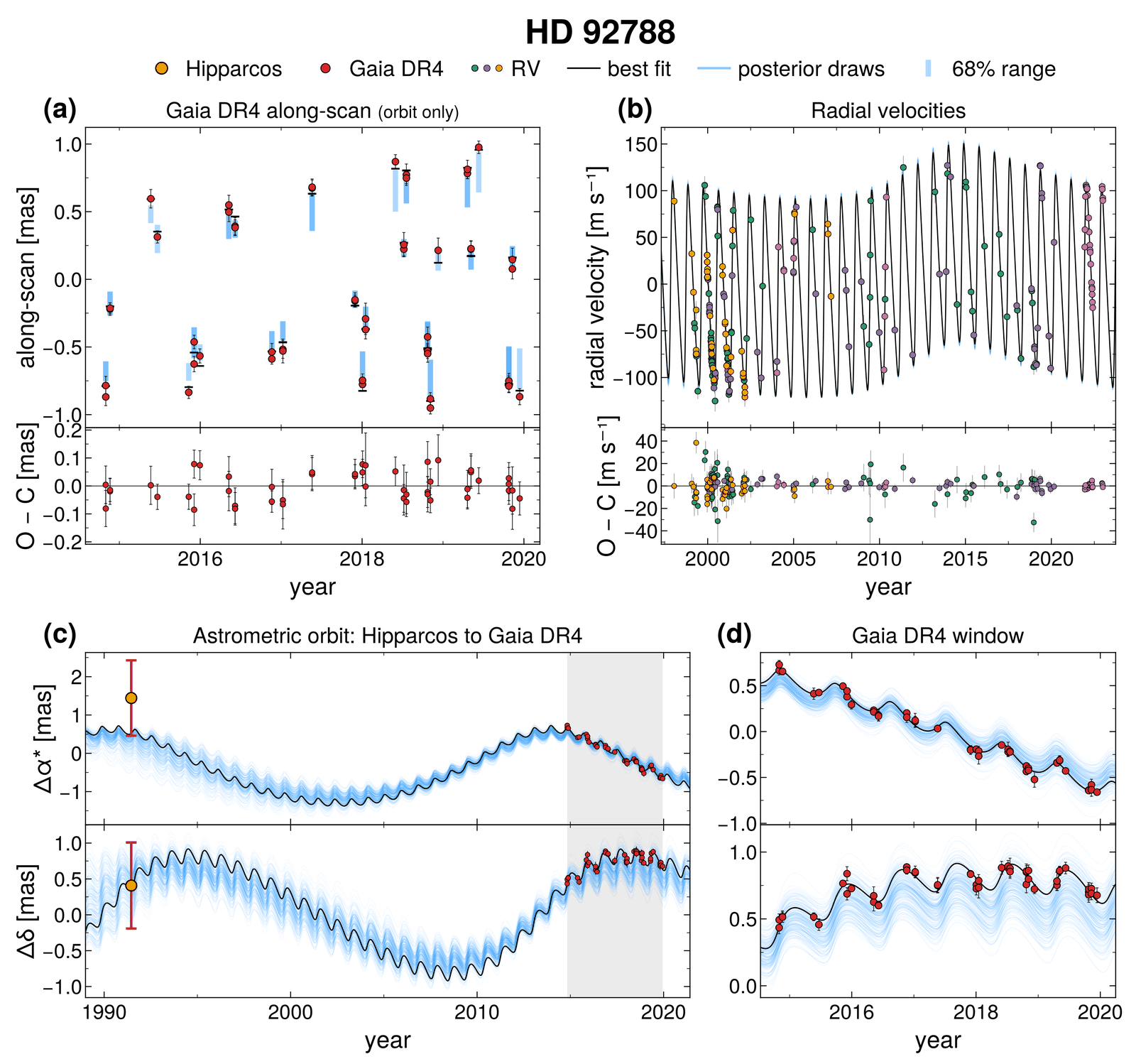}
    \caption{3-D Keplerian orbital models and data of HD~92788~b$\&$c using \textit{Gaia} DR4 epoch astrometry, RVs and \textit{Hipparcos} astrometry. Similar to Figure~\ref{fig:model}.}
    \label{fig:fit_hd92788}
\end{figure*}
\clearpage

% HD 37124 c-d, run 18413_iclt90, psi MAP 20.30 deg
\begin{figure*}[tp]
    \centering
    \includegraphics[width=0.9\linewidth]{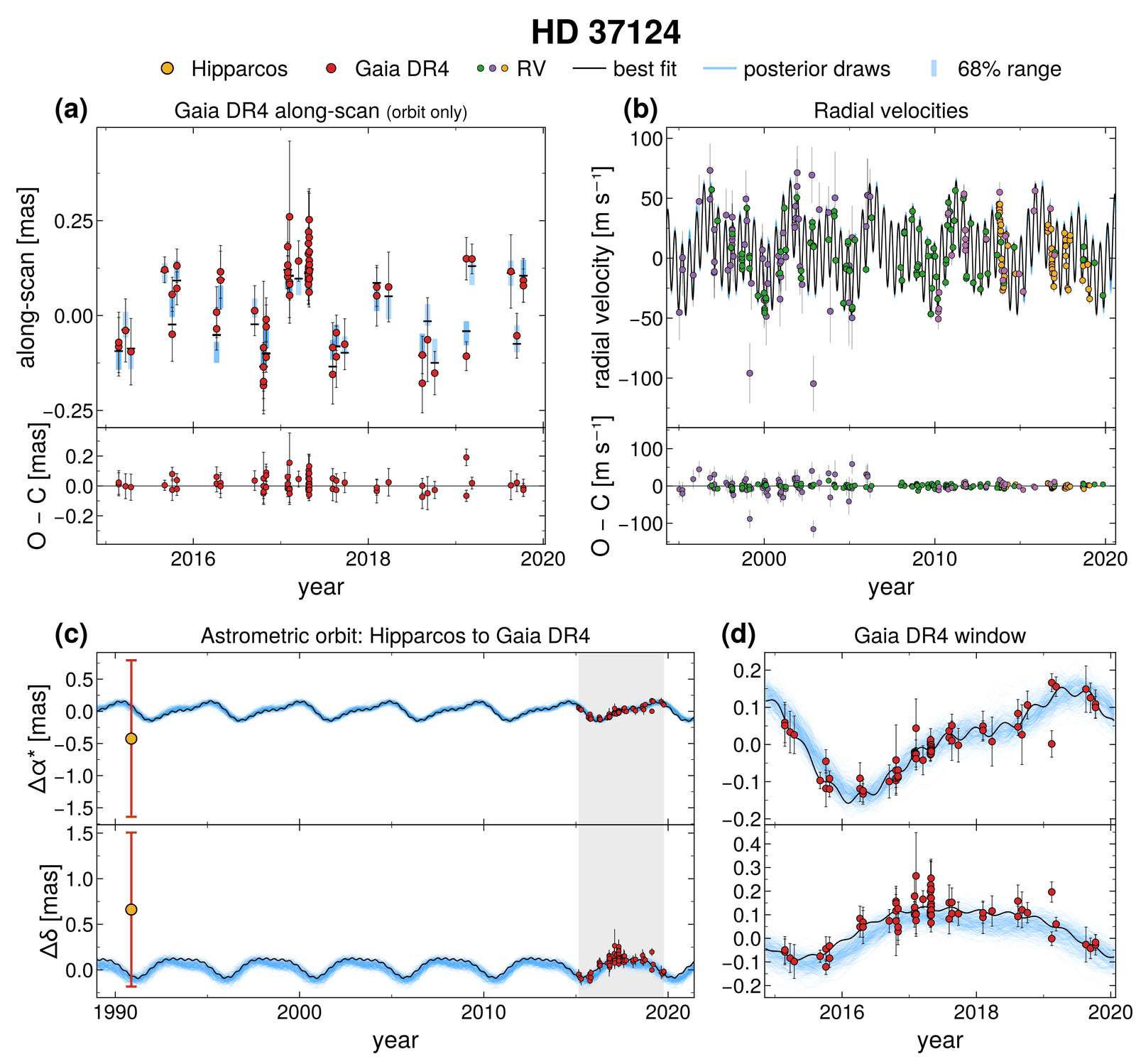}
    \caption{3-D Keplerian orbital models and data of HD~37124~b, c$\&$d using \textit{Gaia} DR4 epoch astrometry, RVs and \textit{Hipparcos} astrometry. Similar to Figure~\ref{fig:model}.}
    \label{fig:fit_hd37124}
\end{figure*}
\clearpage

% 47 UMa b-d, run 16968, psi MAP 20.95 deg
\begin{figure*}[tp]
    \centering
    \includegraphics[width=0.9\linewidth]{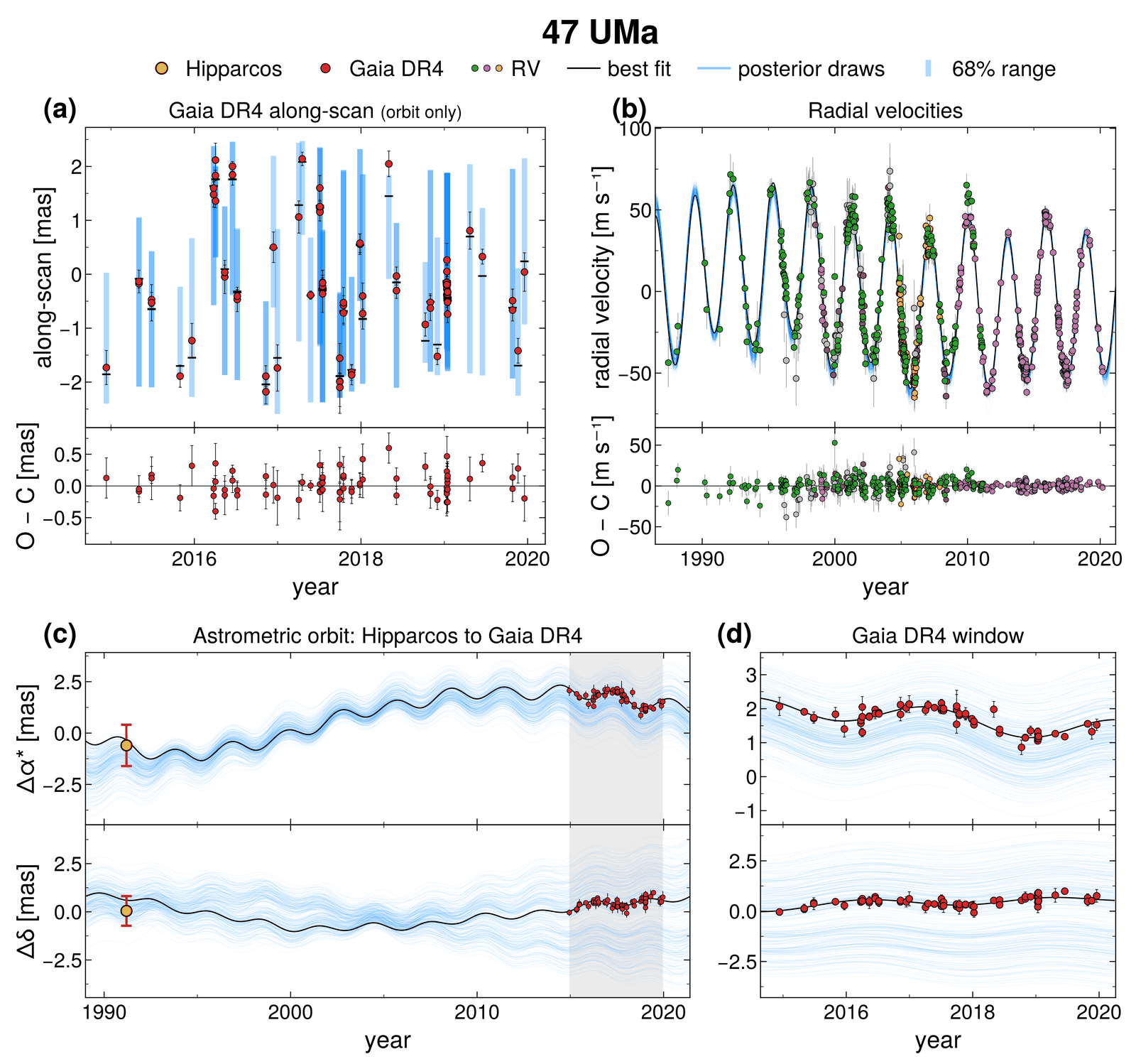}
    \caption{3-D Keplerian orbital models and data of 47~UMa~b, c$\&$d using \textit{Gaia} DR4 epoch astrometry, RVs and \textit{Hipparcos} astrometry. Similar to Figure~\ref{fig:model}.}
    \label{fig:fit_47uma}
\end{figure*}
\clearpage

% HD 125612 b-d, run 29346, psi MAP 21.20 deg
\begin{figure*}[tp]
    \centering
    \includegraphics[width=0.9\linewidth]{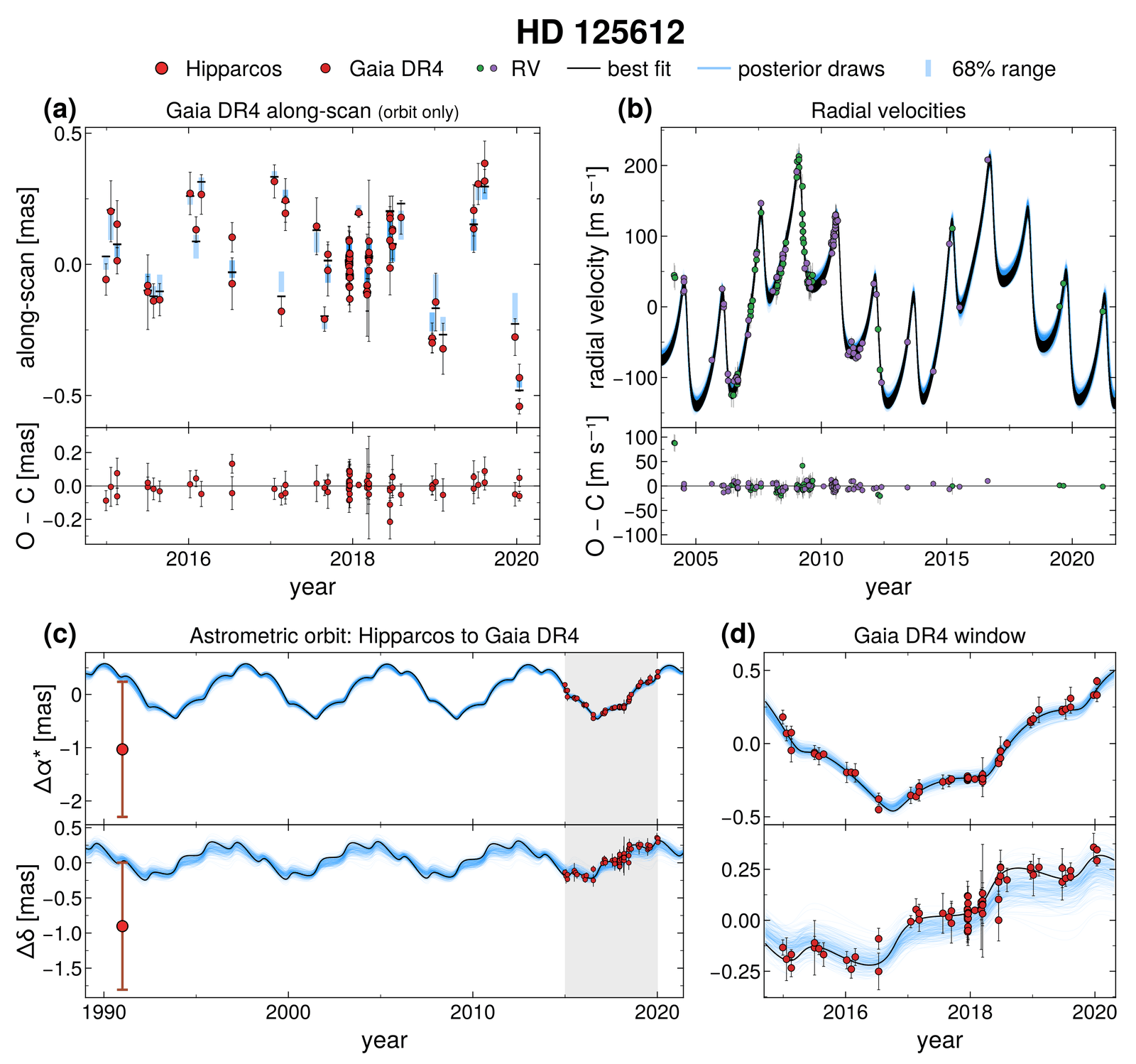}
    \caption{3-D Keplerian orbital models and data of HD~125612~b, c$\&$d using \textit{Gaia} DR4 epoch astrometry, RVs and \textit{Hipparcos} astrometry. Similar to Figure~\ref{fig:model}.}
    \label{fig:fit_hd125612}
\end{figure*}
\clearpage

% HD 75898 b-c, run 17098, psi MAP 23.40 deg
\begin{figure*}[tp]
    \centering
    \includegraphics[width=0.9\linewidth]{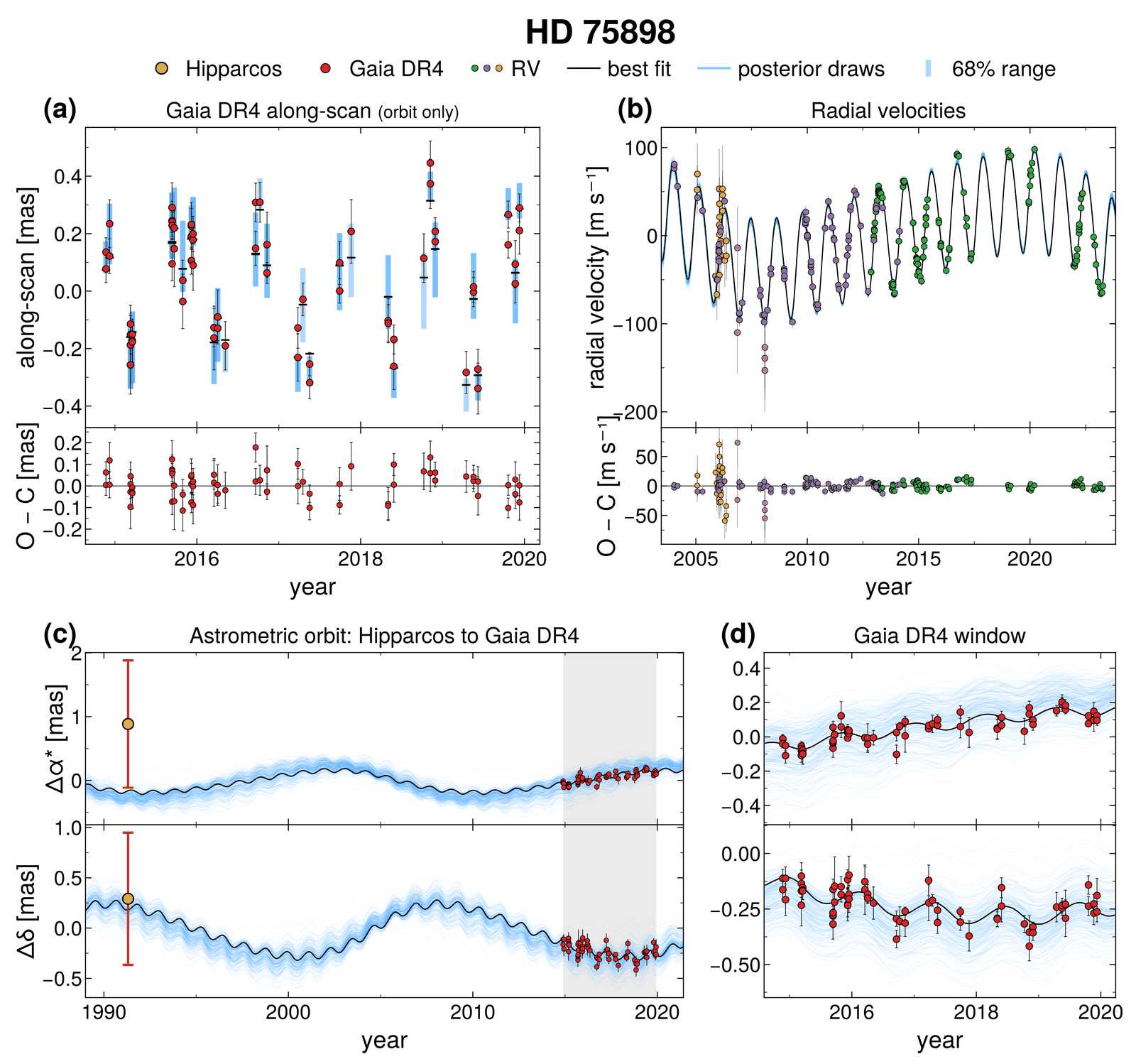}
    \caption{3-D Keplerian orbital models and data of HD~75898~b$\&$c using \textit{Gaia} DR4 epoch astrometry, RVs and \textit{Hipparcos} astrometry. Similar to Figure~\ref{fig:model}.}
    \label{fig:fit_hd75898}
\end{figure*}
\clearpage

% HIP 5158 b-c, run 16978, psi MAP 25.40 deg
\begin{figure*}[tp]
    \centering
    \includegraphics[width=0.9\linewidth]{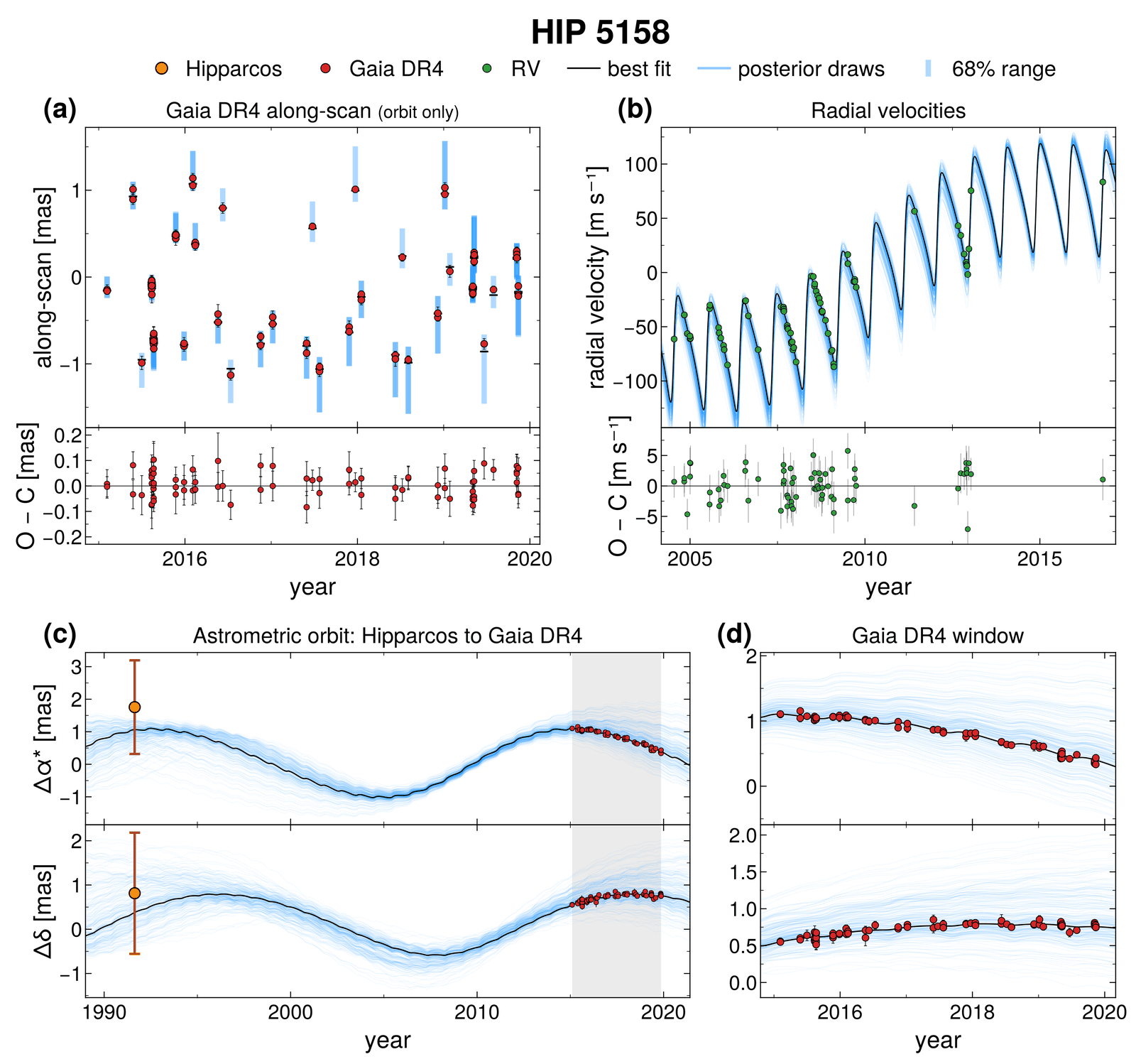}
    \caption{3-D Keplerian orbital models and data of HIP~5158~b$\&$c using \textit{Gaia} DR4 epoch astrometry, RVs and \textit{Hipparcos} astrometry. Similar to Figure~\ref{fig:model}.}
    \label{fig:fit_hip5158}
\end{figure*}
\clearpage

% HD 67087 b-c, run 17066, psi MAP 25.90 deg
\begin{figure*}[tp]
    \centering
    \includegraphics[width=0.9\linewidth]{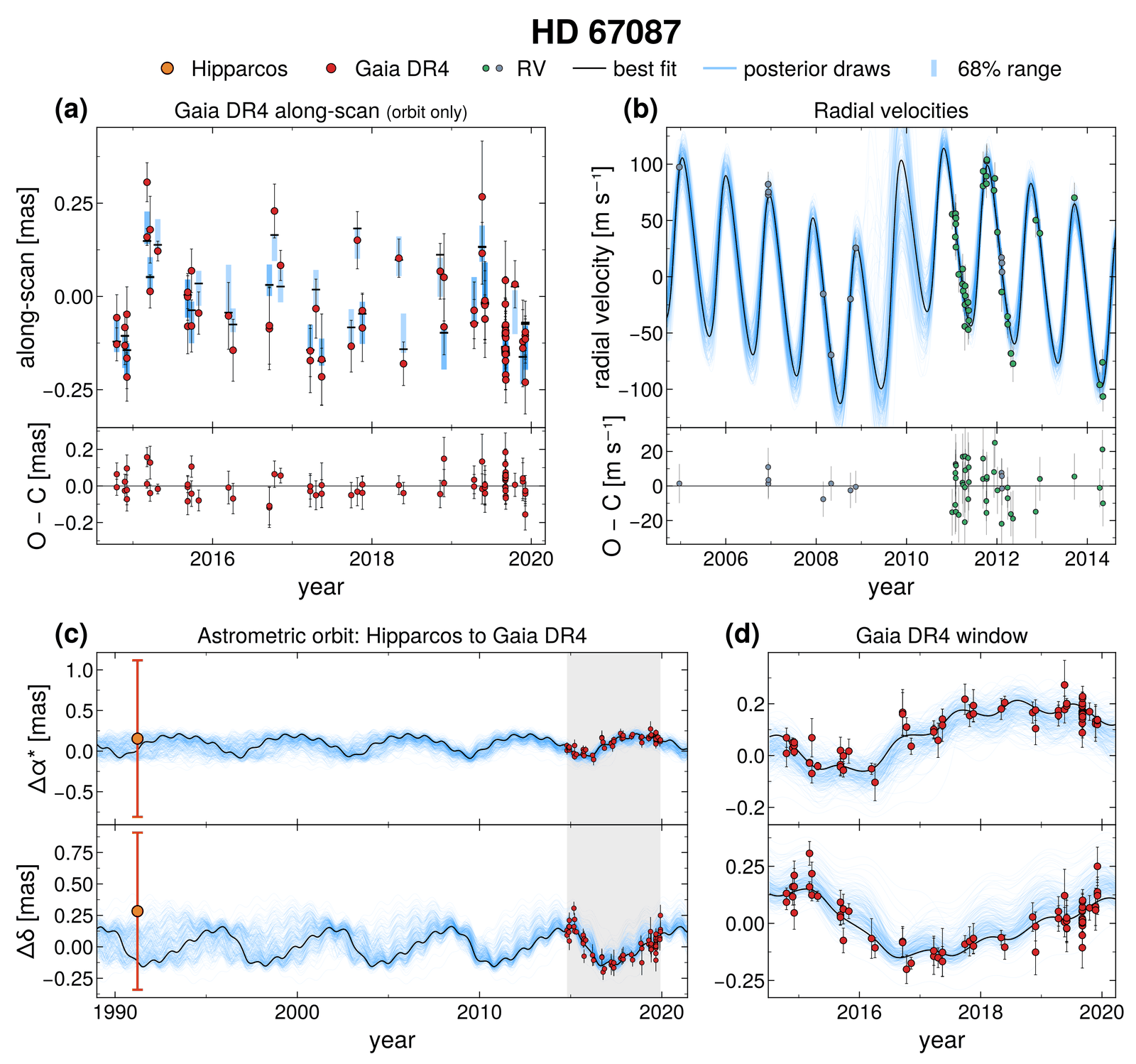}
    \caption{3-D Keplerian orbital models and data of HD~67087~b$\&$c using \textit{Gaia} DR4 epoch astrometry, RVs and \textit{Hipparcos} astrometry. Similar to Figure~\ref{fig:model}.}
    \label{fig:fit_hd67087}
\end{figure*}
\clearpage

% HD 48265 b-c, run 16947, psi MAP 26.45 deg
\begin{figure*}[tp]
    \centering
    \includegraphics[width=0.9\linewidth]{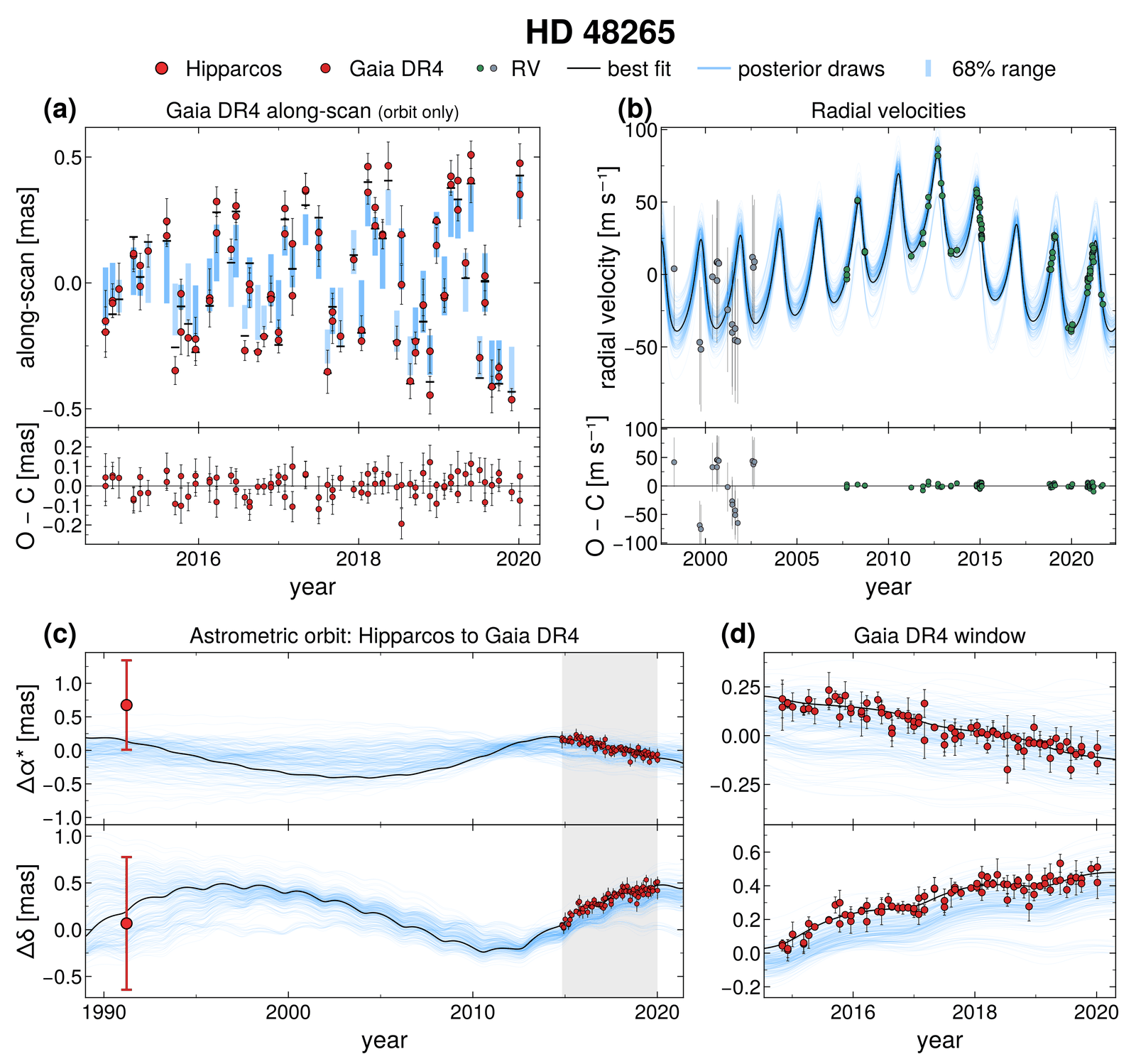}
    \caption{3-D Keplerian orbital models and data of HD~48265~b$\&$c using \textit{Gaia} DR4 epoch astrometry, RVs and \textit{Hipparcos} astrometry. Similar to Figure~\ref{fig:model}.}
    \label{fig:fit_hd48265}
\end{figure*}
\clearpage

% HD 30177 b-c, run 17156, psi MAP 26.45 deg
\begin{figure*}[tp]
    \centering
    \includegraphics[width=0.9\linewidth]{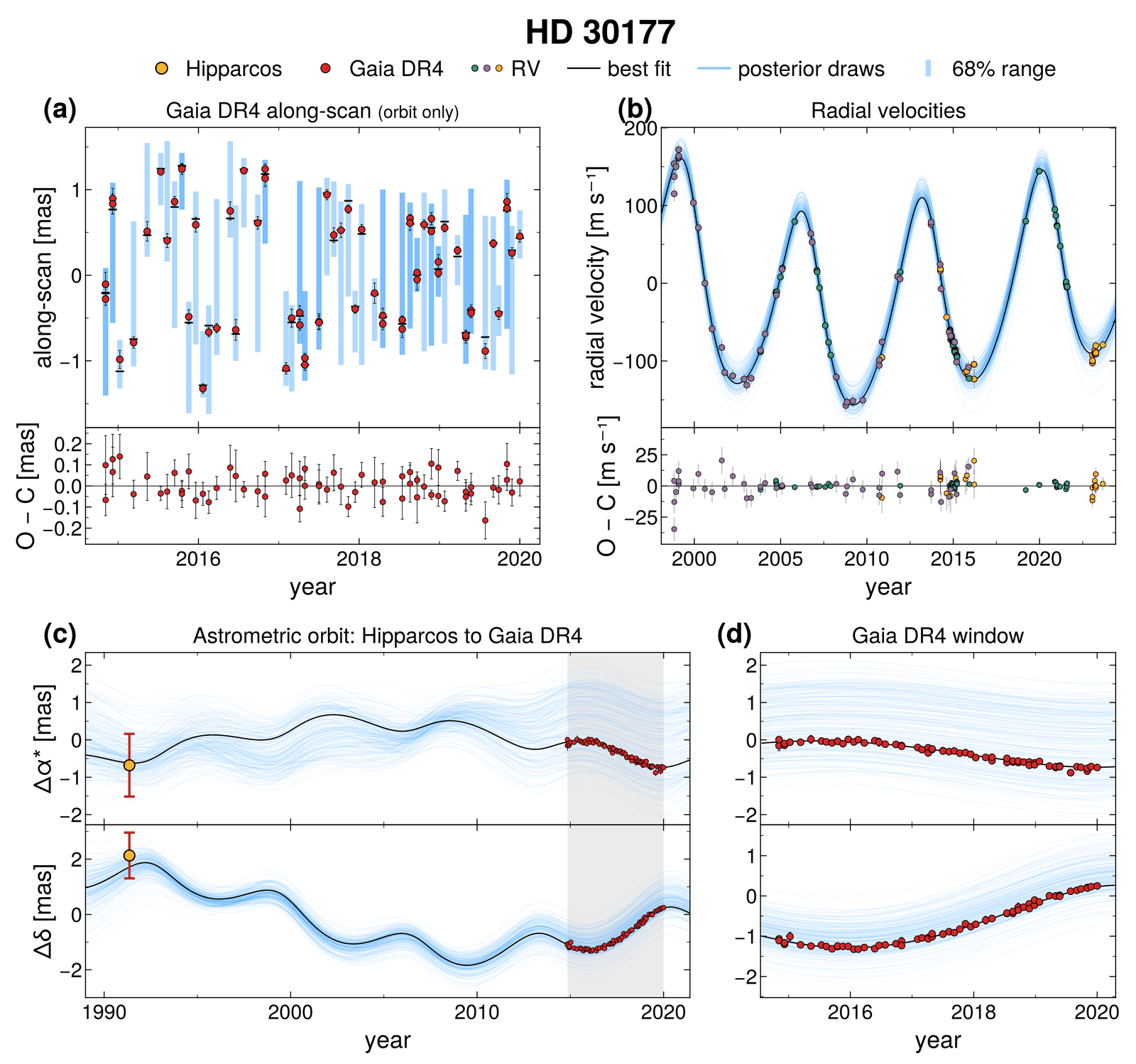}
    \caption{3-D Keplerian orbital models and data of HD~30177~b$\&$c using \textit{Gaia} DR4 epoch astrometry, RVs and \textit{Hipparcos} astrometry. Similar to Figure~\ref{fig:model}.}
    \label{fig:fit_hd30177}
\end{figure*}
\clearpage

% nu Oph b-c, run 17082, psi MAP 26.95 deg
\begin{figure*}[tp]
    \centering
    \includegraphics[width=0.9\linewidth]{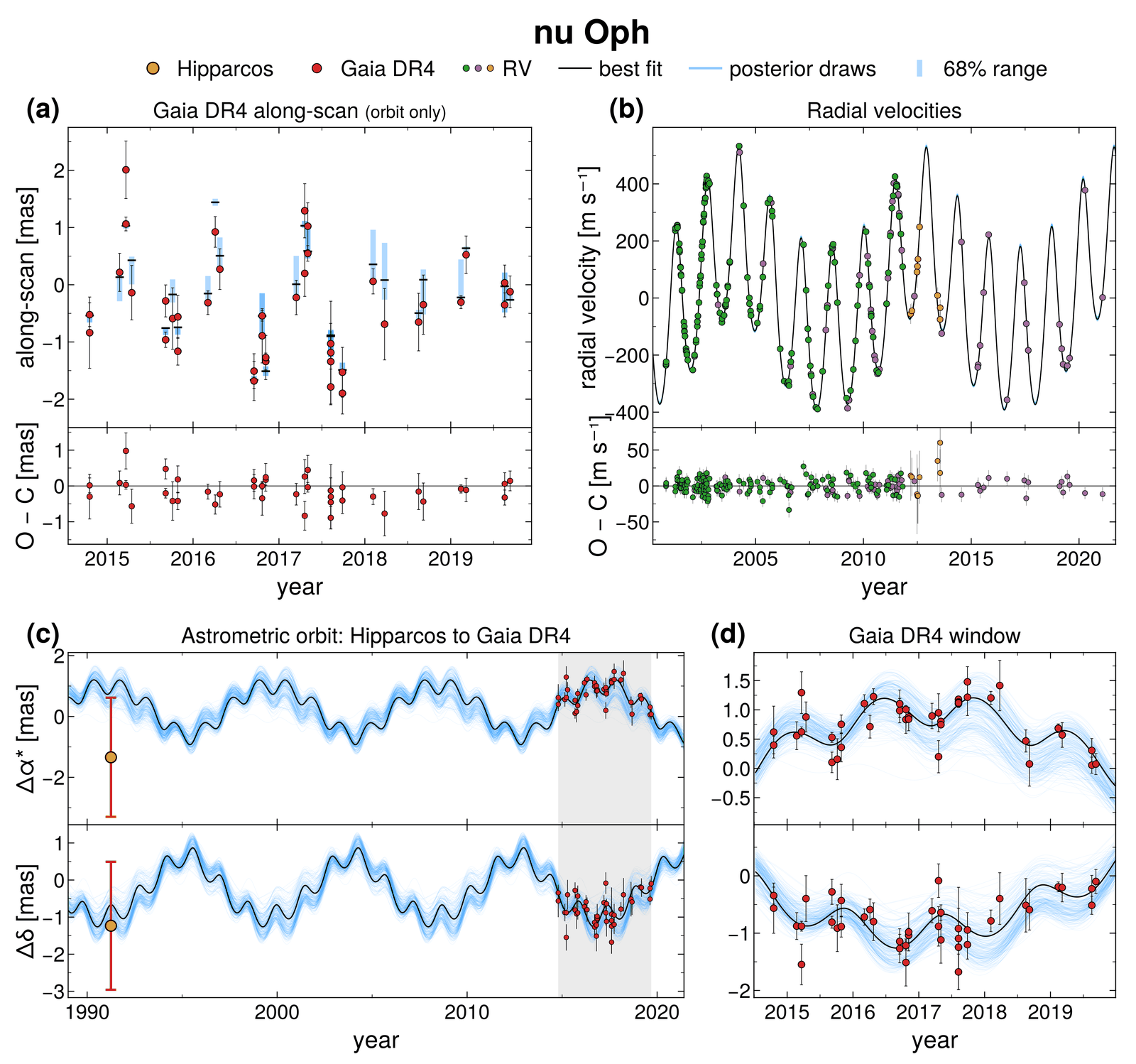}
    \caption{3-D Keplerian orbital models and data of $\nu$~Oph~b$\&$c using \textit{Gaia} DR4 epoch astrometry, RVs and \textit{Hipparcos} astrometry. Similar to Figure~\ref{fig:model}.}
    \label{fig:fit_nuoph}
\end{figure*}
\clearpage

% GJ 849 b-c, run 17064, psi MAP 27.65 deg
\begin{figure*}[tp]
    \centering
    \includegraphics[width=0.9\linewidth]{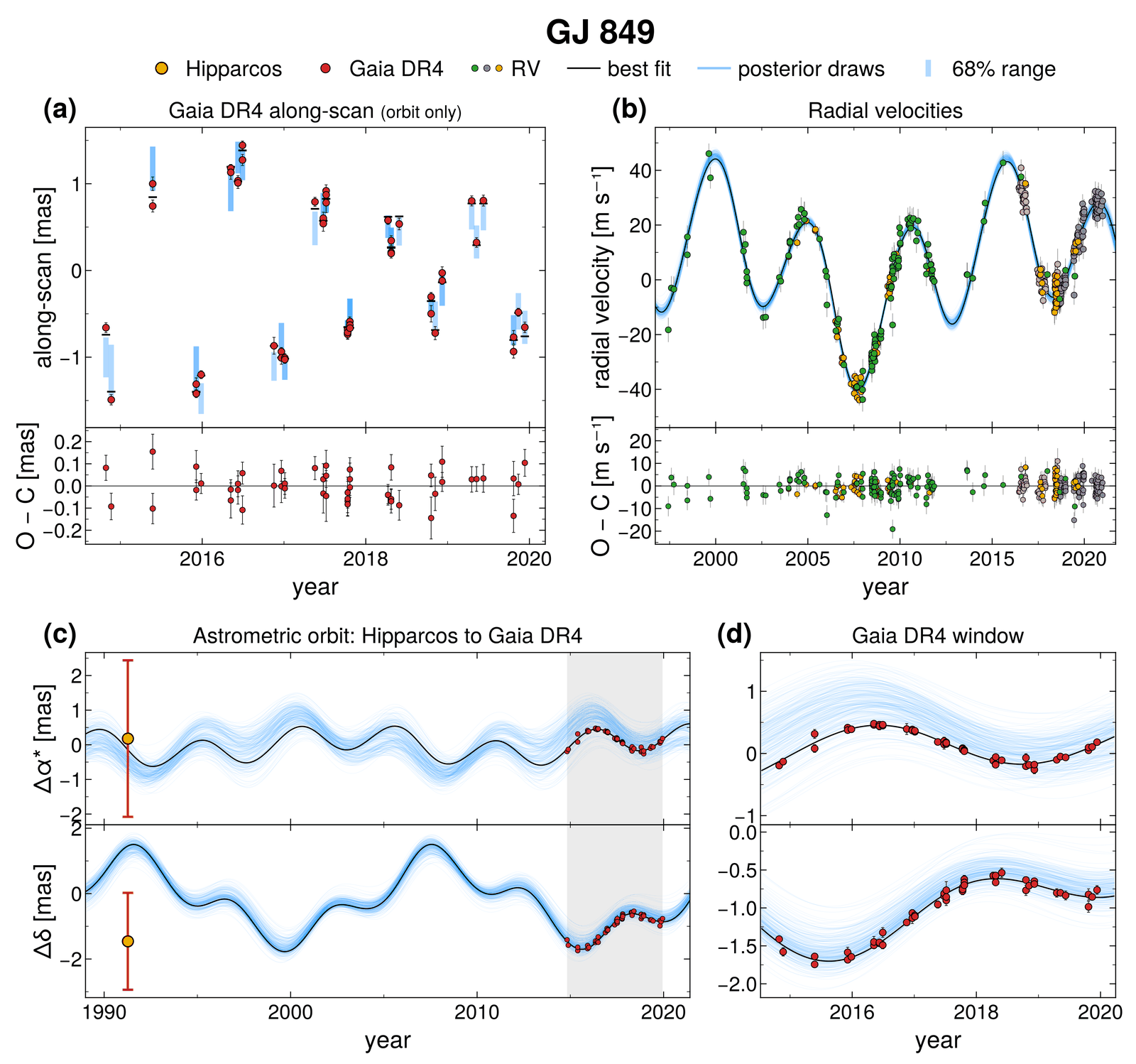}
    \caption{3-D Keplerian orbital models and data of GJ~849~b$\&$c using \textit{Gaia} DR4 epoch astrometry, RVs and \textit{Hipparcos} astrometry. Similar to Figure~\ref{fig:model}.}
    \label{fig:fit_gj849}
\end{figure*}
\clearpage

% HD 73267 b-c, run 17081, psi MAP 29.95 deg
\begin{figure*}[tp]
    \centering
    \includegraphics[width=0.9\linewidth]{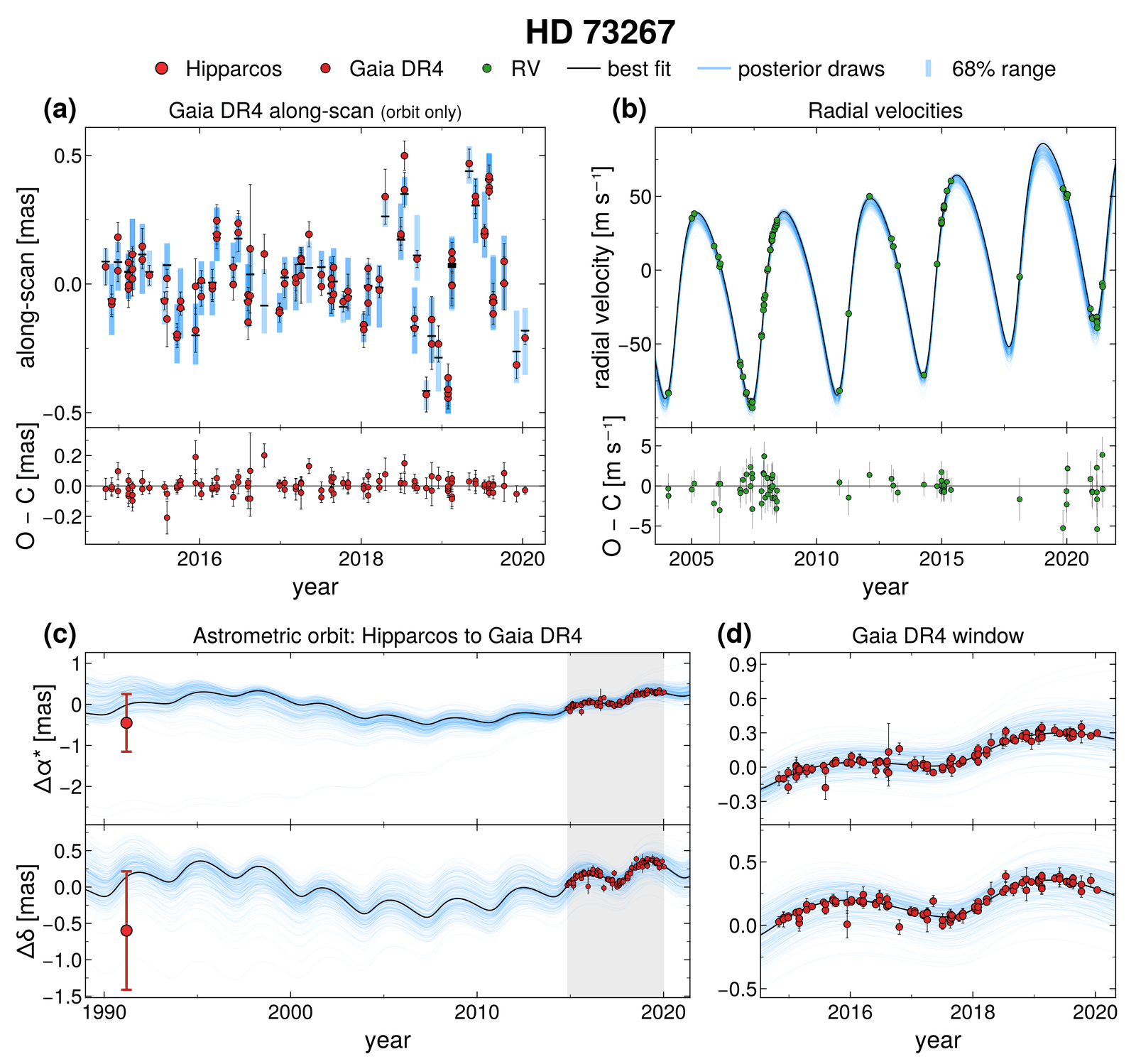}
    \caption{3-D Keplerian orbital models and data of HD~73267~b$\&$c using \textit{Gaia} DR4 epoch astrometry, RVs and \textit{Hipparcos} astrometry. Similar to Figure~\ref{fig:model}.}
    \label{fig:fit_hd73267}
\end{figure*}
\clearpage

% HD 154857 b-c, run 18500, psi MAP 30.00 deg
\begin{figure*}[tp]
    \centering
    \includegraphics[width=0.9\linewidth]{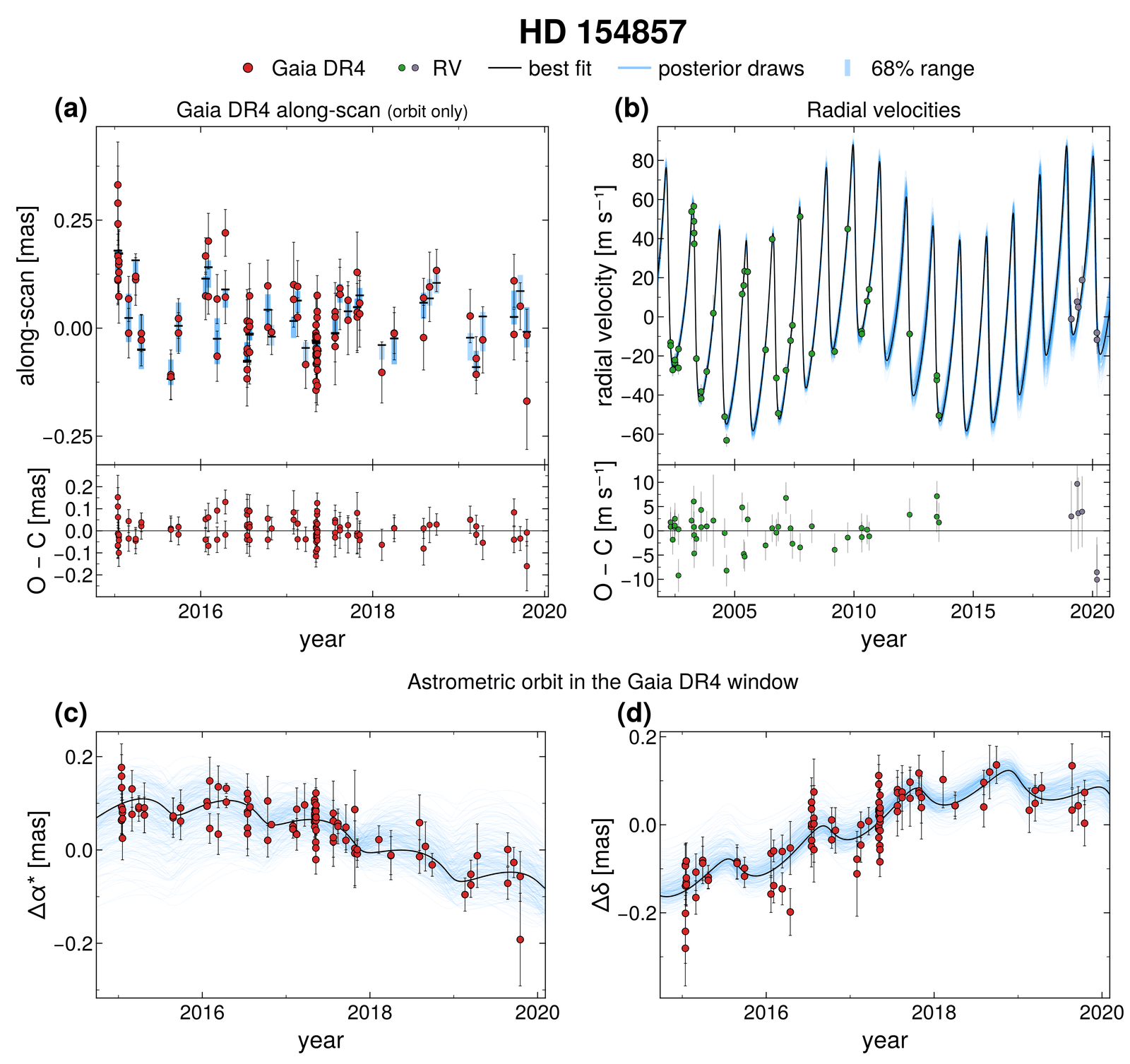}
    \caption{3-D Keplerian orbital models and data of HD~154857~b$\&$c using \textit{Gaia} DR4 epoch astrometry and RVs. Similar to Figure~\ref{fig:model}.}
    \label{fig:fit_hd154857}
\end{figure*}
\clearpage

% 7 CMa b-c, run 17084, psi MAP 31.30 deg
\begin{figure*}[tp]
    \centering
    \includegraphics[width=0.9\linewidth]{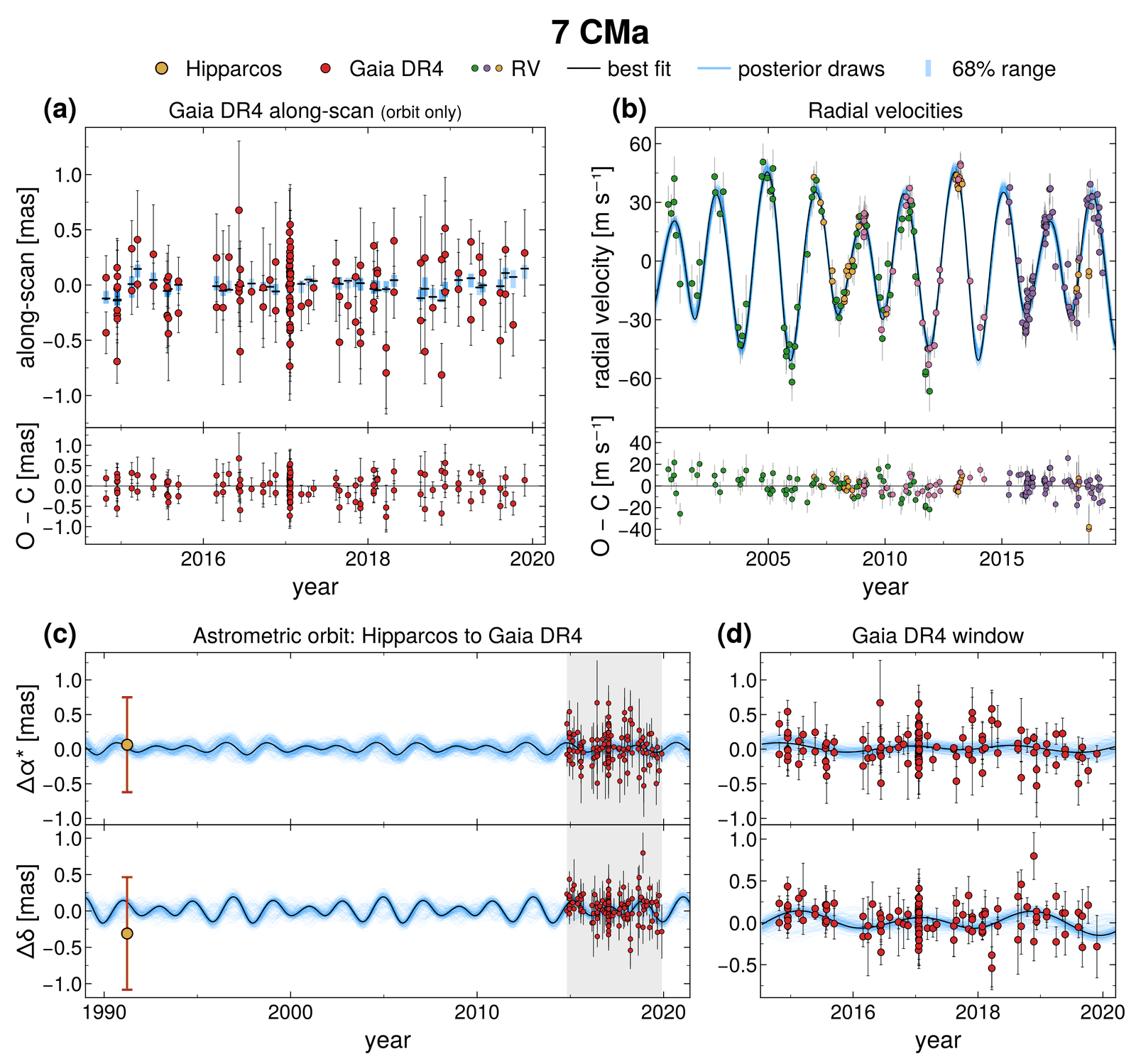}
    \caption{3-D Keplerian orbital models and data of 7~CMa~b$\&$c using \textit{Gaia} DR4 epoch astrometry, RVs and \textit{Hipparcos} astrometry. Similar to Figure~\ref{fig:model}.}
    \label{fig:fit_7cma}
\end{figure*}
\clearpage

% HD 113538 b-c, run 16971, psi MAP 31.95 deg
\begin{figure*}[tp]
    \centering
    \includegraphics[width=0.9\linewidth]{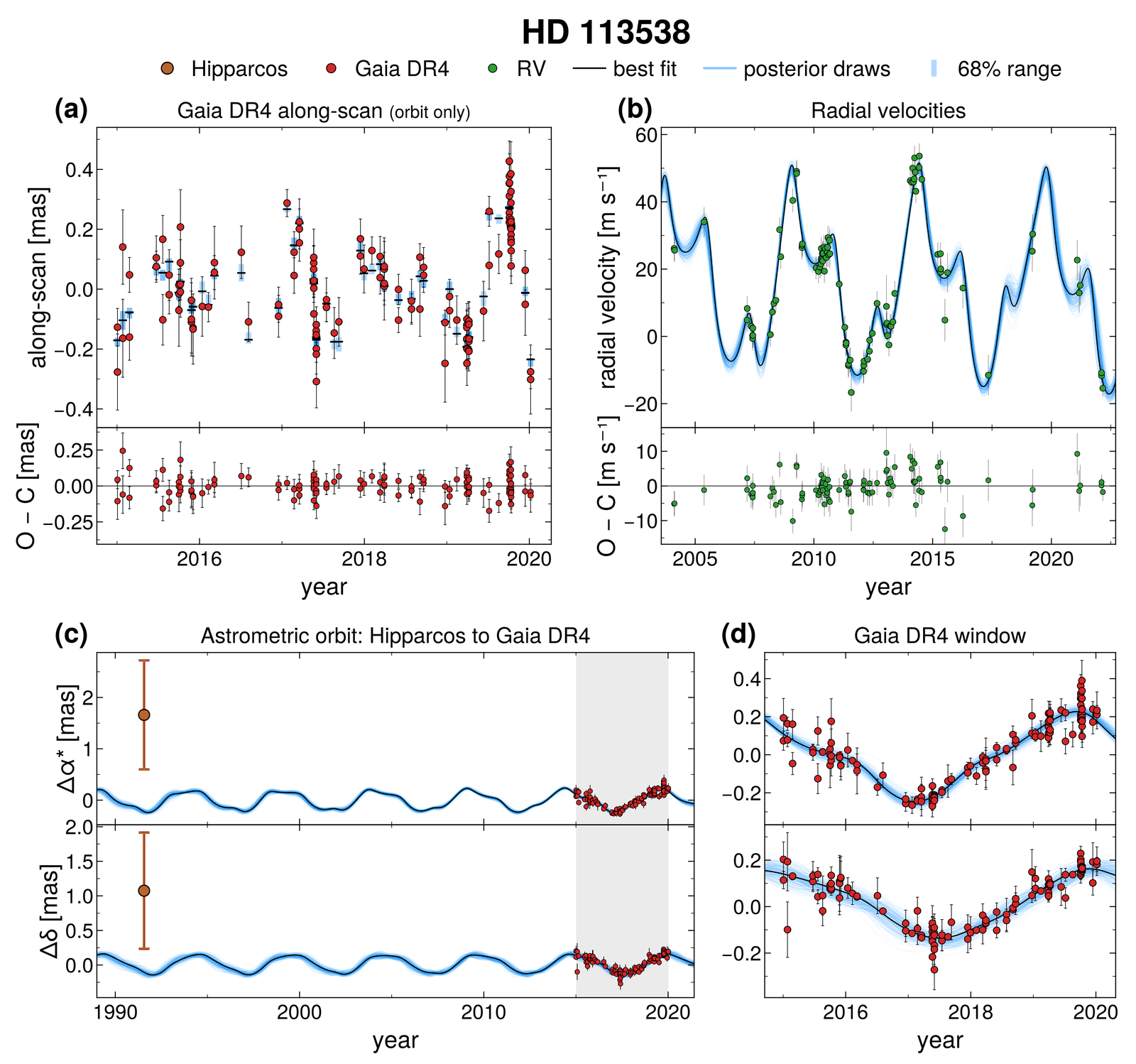}
    \caption{3-D Keplerian orbital models and data of HD~113538~b$\&$c using \textit{Gaia} DR4 epoch astrometry, RVs and \textit{Hipparcos} astrometry. Similar to Figure~\ref{fig:model}.}
    \label{fig:fit_hd113538}
\end{figure*}
\clearpage

% HD 4203 b-c, run 17153, psi MAP 32.95 deg
\begin{figure*}[tp]
    \centering
    \includegraphics[width=0.9\linewidth]{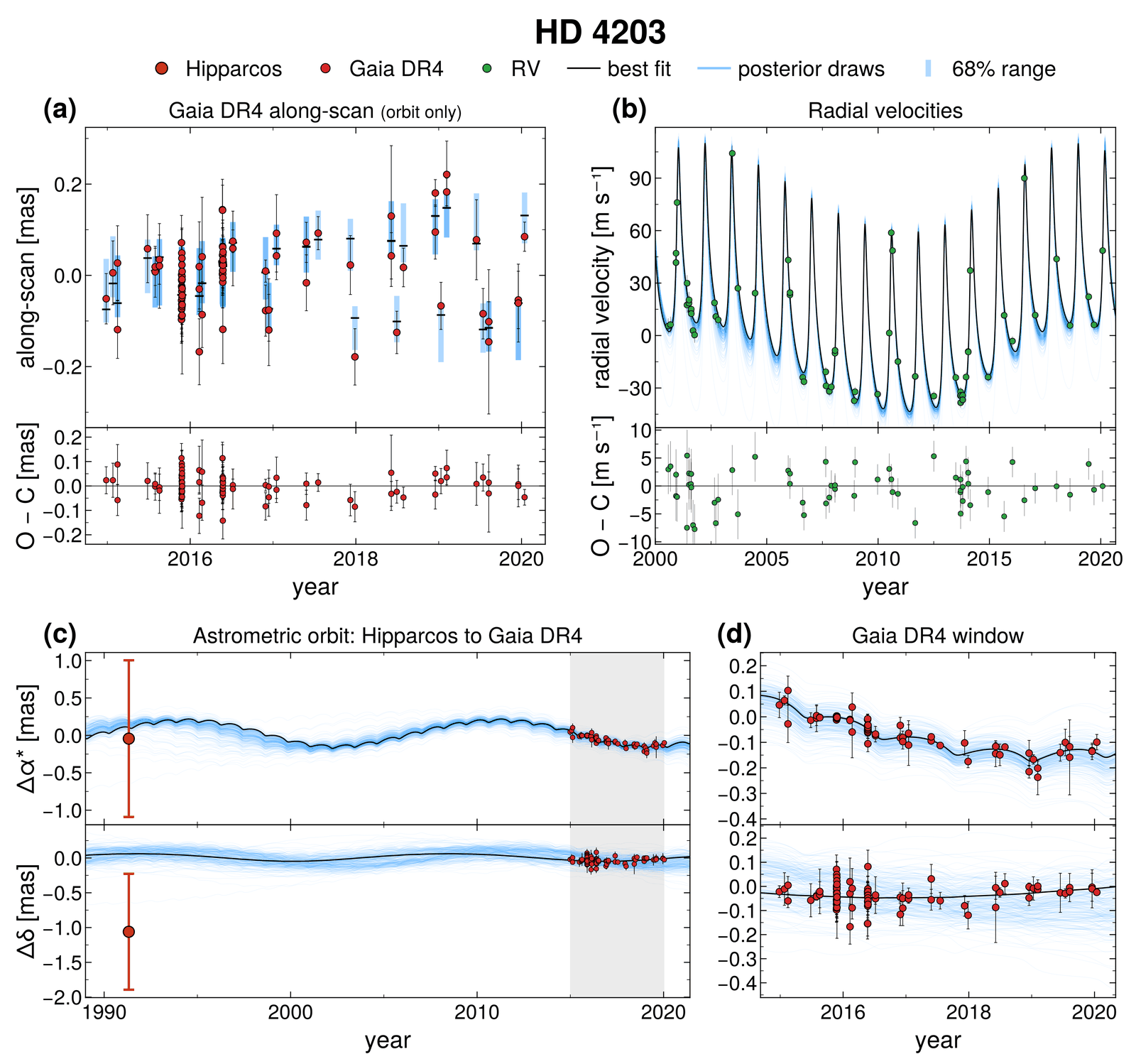}
    \caption{3-D Keplerian orbital models and data of HD~4203~b$\&$c using \textit{Gaia} DR4 epoch astrometry, RVs and \textit{Hipparcos} astrometry. Similar to Figure~\ref{fig:model}.}
    \label{fig:fit_hd4203}
\end{figure*}
\clearpage

% HD 142 b-c, run 17115, psi MAP 36.80 deg
\begin{figure*}[tp]
    \centering
    \includegraphics[width=0.9\linewidth]{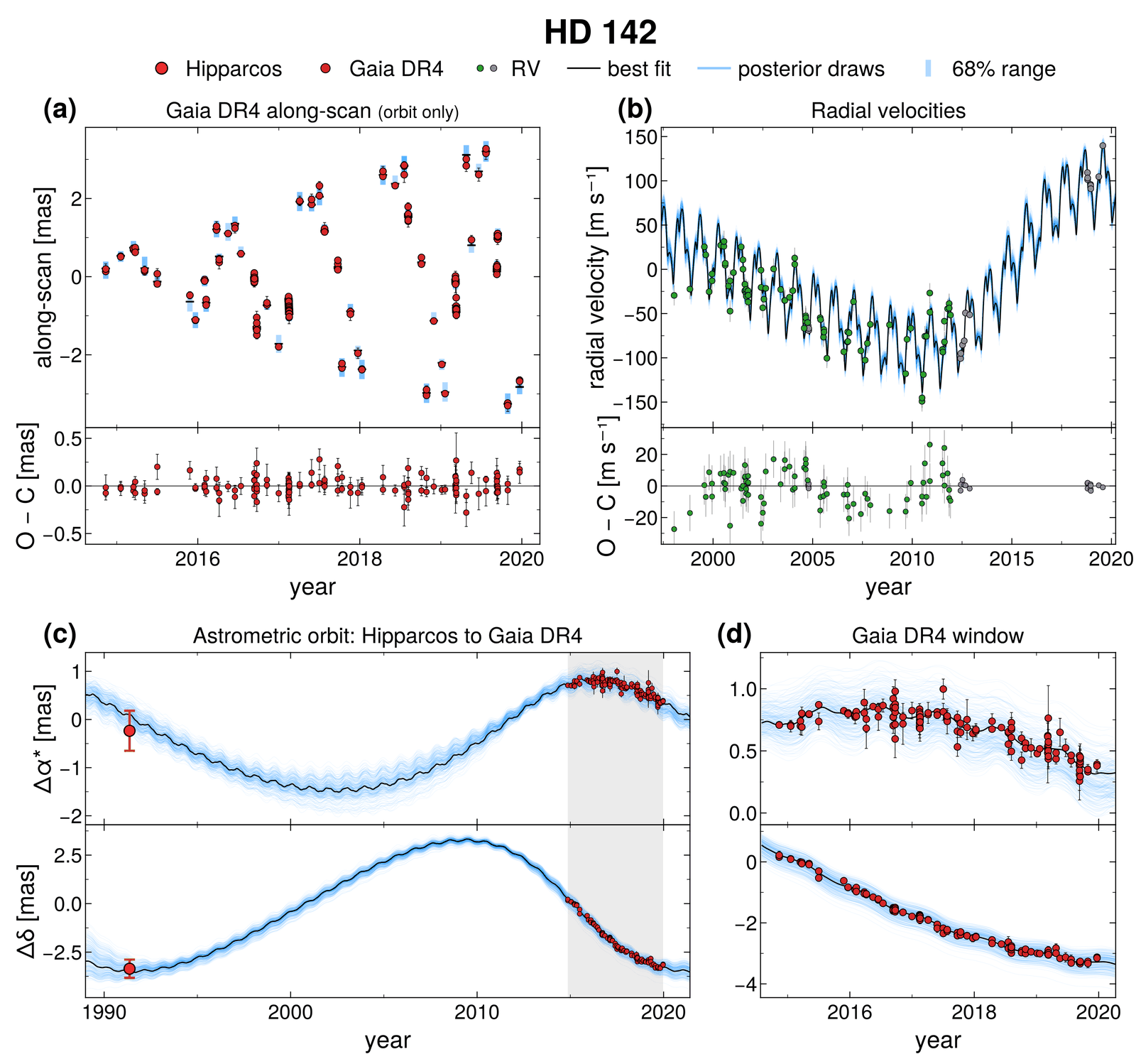}
    \caption{3-D Keplerian orbital models and data of HD~142~b, c$\&$d using \textit{Gaia} DR4 epoch astrometry, RVs and \textit{Hipparcos} astrometry. Similar to Figure~\ref{fig:model}.}
    \label{fig:fit_hd142}
\end{figure*}
\clearpage

% HD 50499 b-c, run 16982, psi MAP 42.00 deg
\begin{figure*}[tp]
    \centering
    \includegraphics[width=0.9\linewidth]{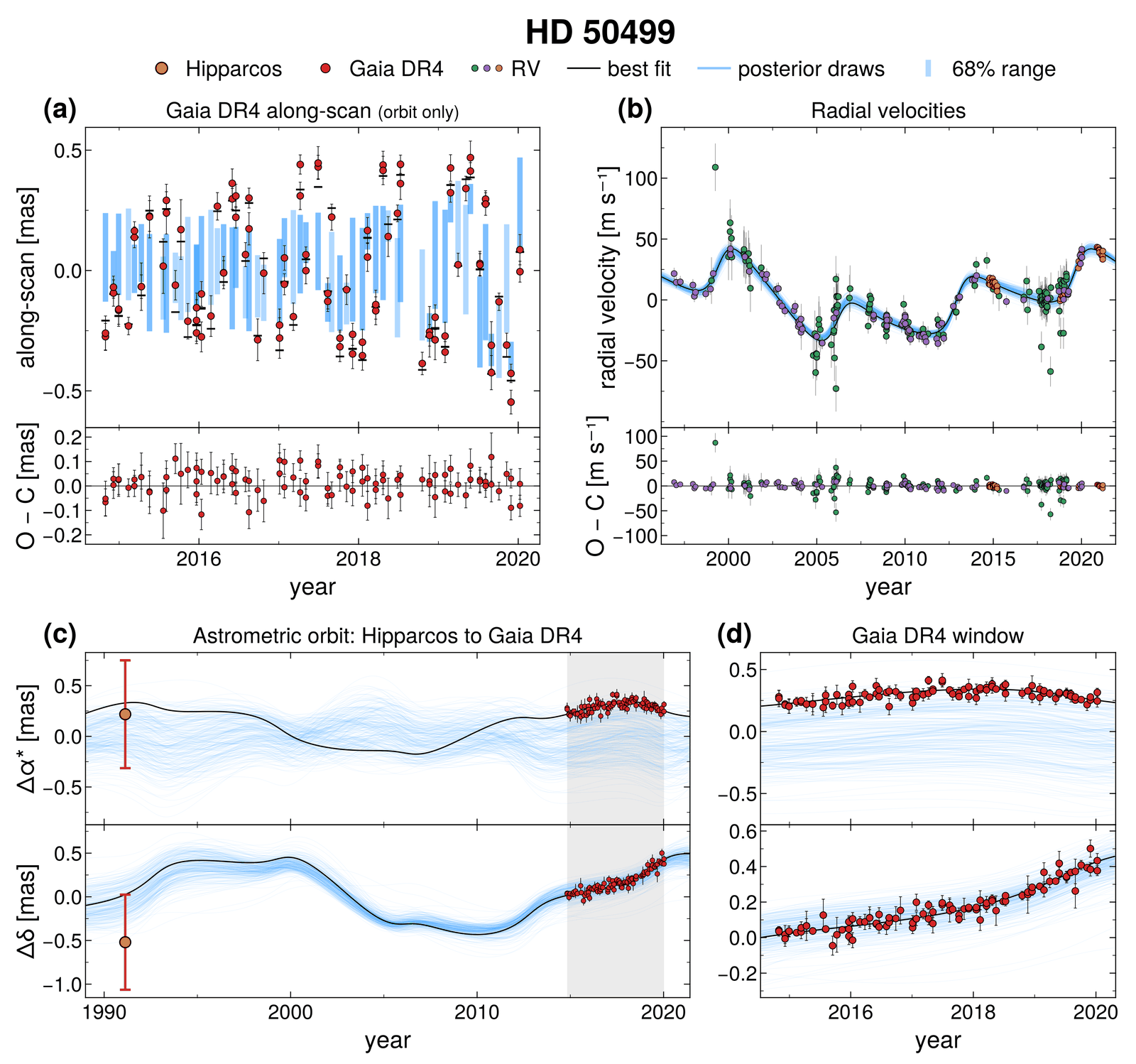}
    \caption{3-D Keplerian orbital models and data of HD~50499~b$\&$c using \textit{Gaia} DR4 epoch astrometry, RVs and \textit{Hipparcos} astrometry. Similar to Figure~\ref{fig:model}.}
    \label{fig:fit_hd50499}
\end{figure*}
\clearpage

% HD 159868 c-b, run 17105, psi MAP 43.00 deg
\begin{figure*}[tp]
    \centering
    \includegraphics[width=0.9\linewidth]{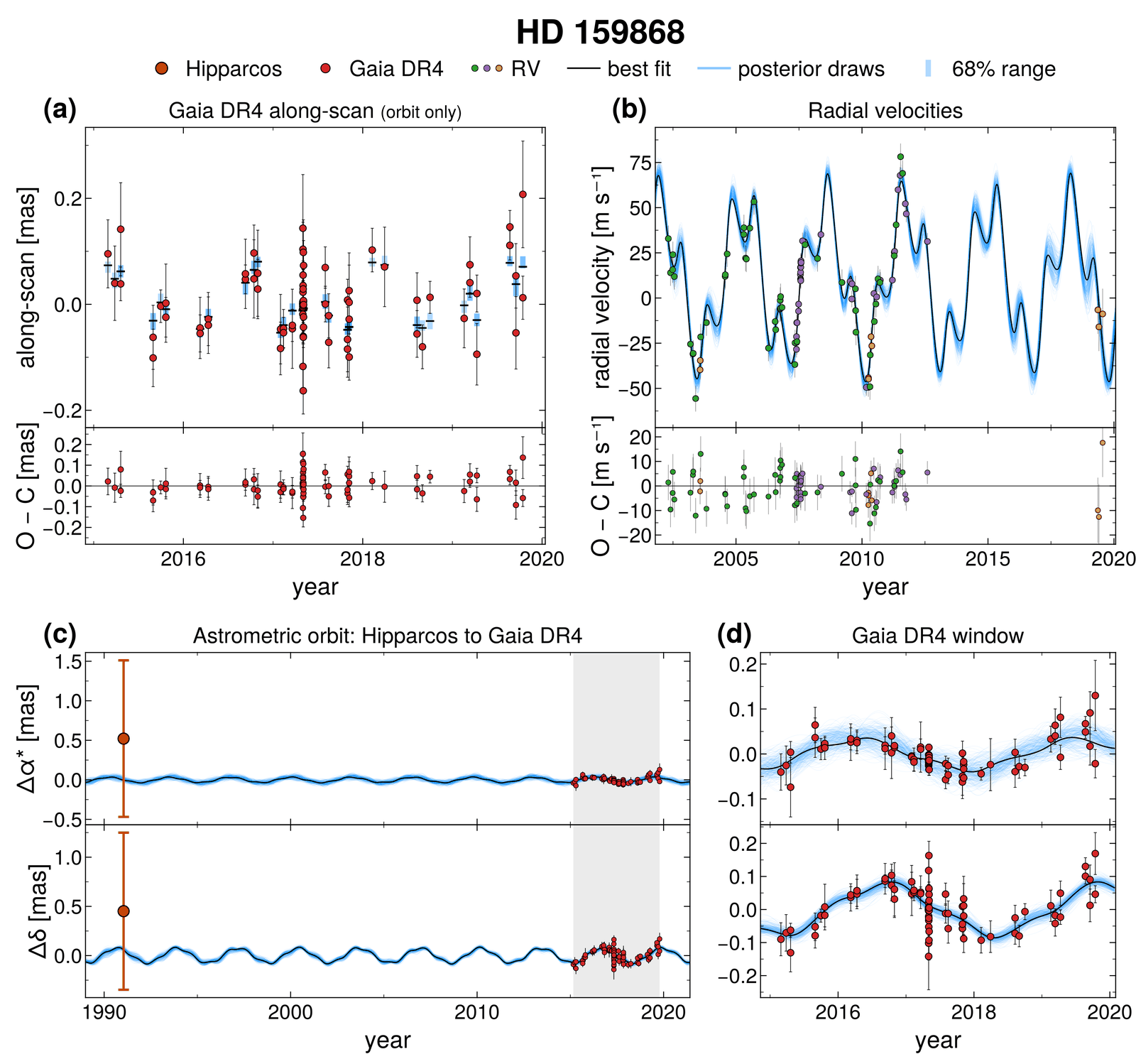}
    \caption{3-D Keplerian orbital models and data of HD~159868~b$\&$c using \textit{Gaia} DR4 epoch astrometry, RVs and \textit{Hipparcos} astrometry. Similar to Figure~\ref{fig:model}.}
    \label{fig:fit_hd159868}
\end{figure*}
\clearpage

% ---------------- misaligned pairs (ridge plot order: psi MAP ascending) ----------------

% HD 169830 b-c, run 16956, psi MAP 23.10 deg
\begin{figure*}[tp]
    \centering
    \includegraphics[width=0.9\linewidth]{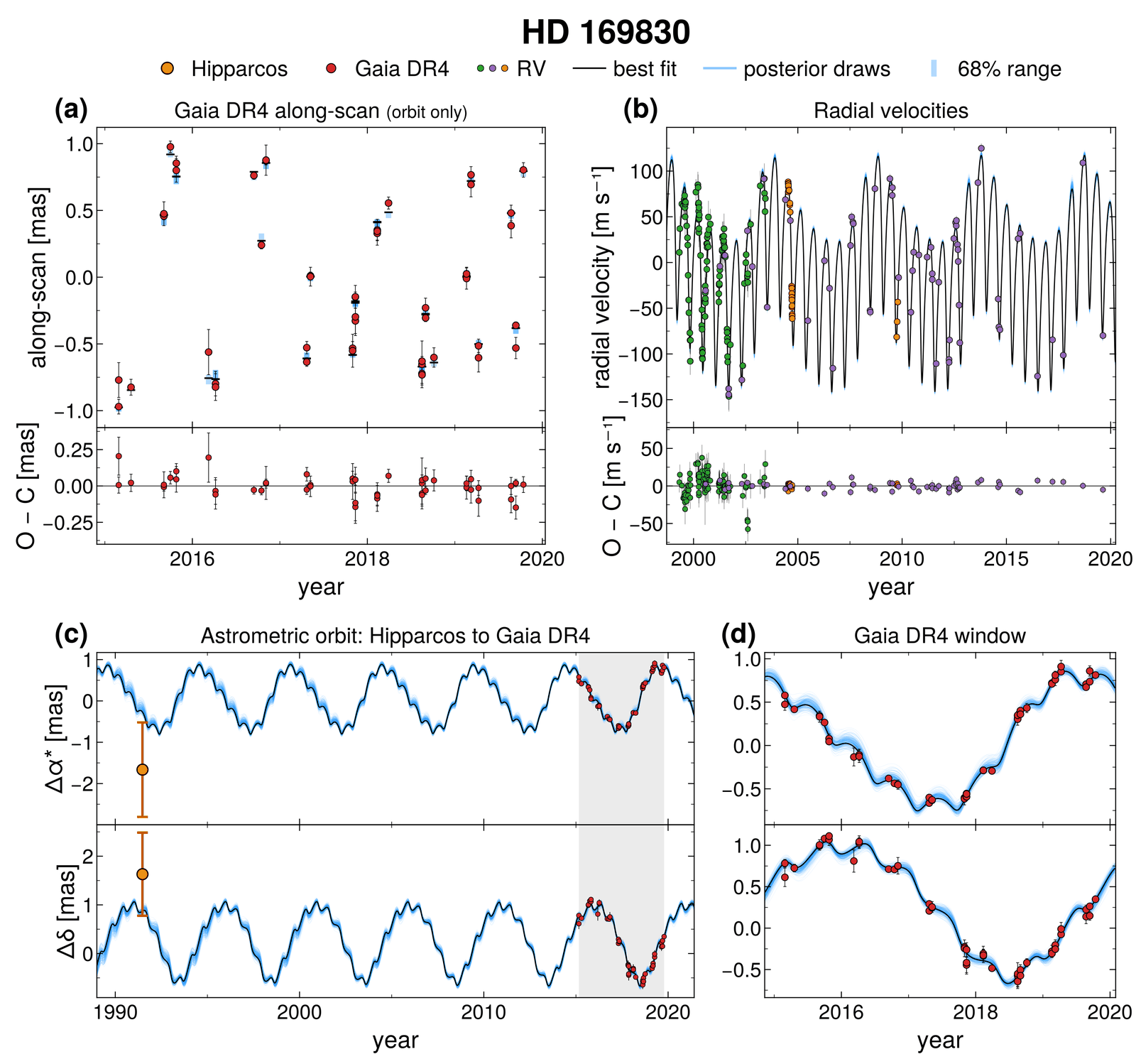}
    \caption{3-D Keplerian orbital models and data of HD~169830~b$\&$c using \textit{Gaia} DR4 epoch astrometry, RVs and \textit{Hipparcos} astrometry. Similar to Figure~\ref{fig:model}.}
    \label{fig:fit_hd169830}
\end{figure*}
\clearpage

% HD 141399 d-e, run 17136, psi MAP 23.50 deg
\begin{figure*}[tp]
    \centering
    \includegraphics[width=0.9\linewidth]{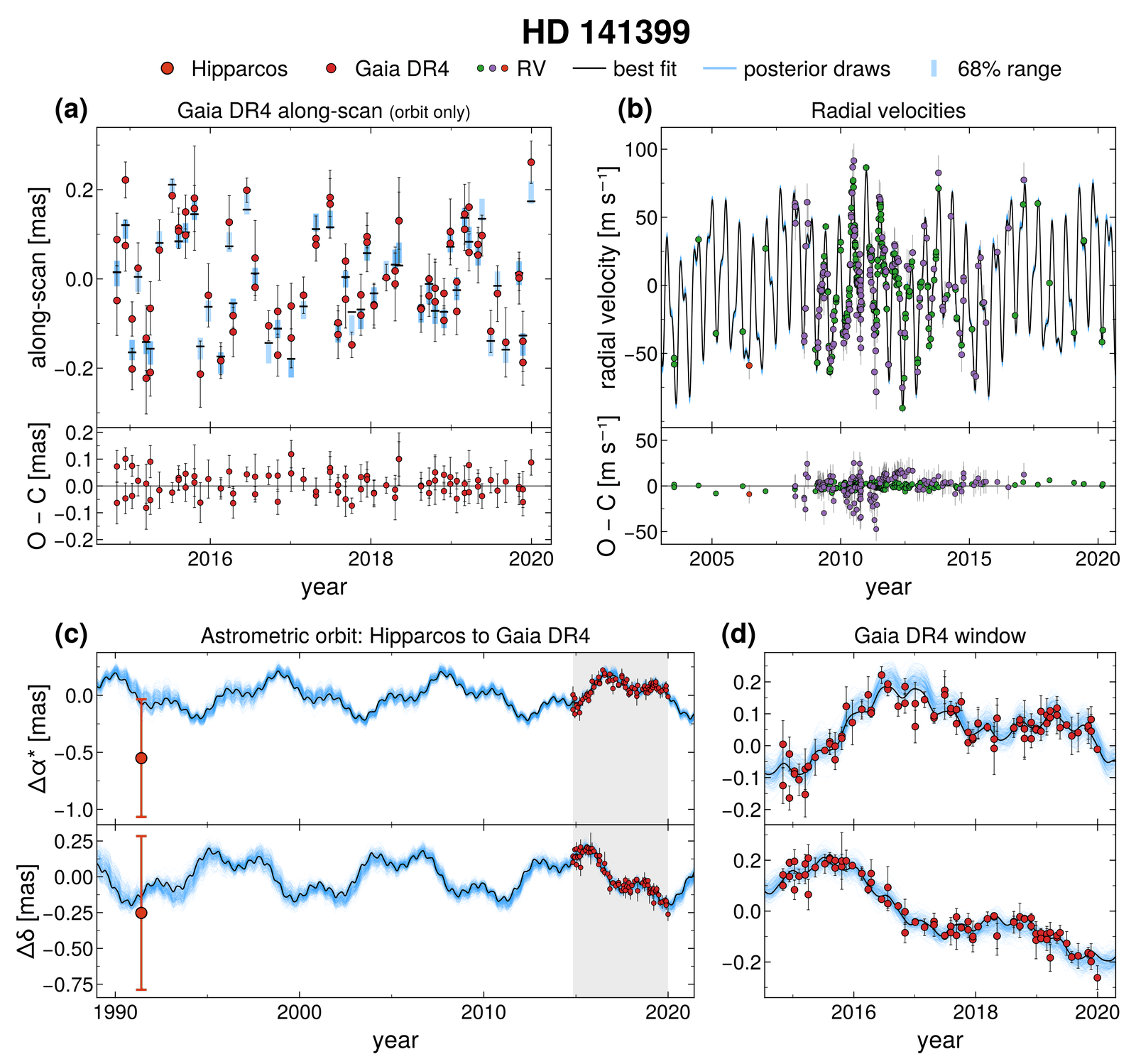}
    \caption{3-D Keplerian orbital models and data of HD~141399~b, c, d$\&$e using \textit{Gaia} DR4 epoch astrometry, RVs and \textit{Hipparcos} astrometry. Similar to Figure~\ref{fig:model}.}
    \label{fig:fit_hd141399}
\end{figure*}
\clearpage

% HD 114783 b-c, run 16949, psi MAP 41.70 deg
\begin{figure*}[tp]
    \centering
    \includegraphics[width=0.9\linewidth]{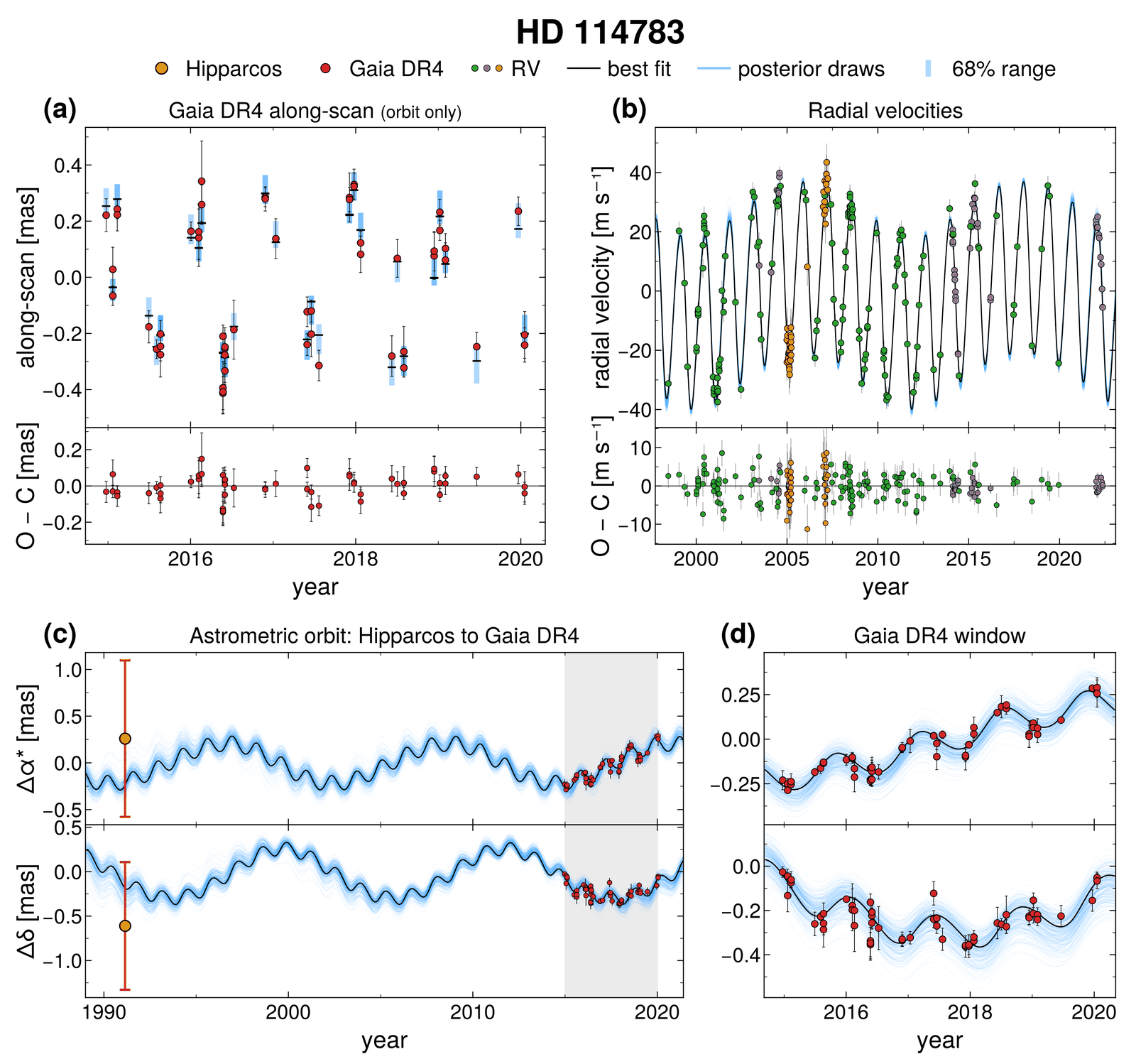}
    \caption{3-D Keplerian orbital models and data of HD~114783~b$\&$c using \textit{Gaia} DR4 epoch astrometry, RVs and \textit{Hipparcos} astrometry. Similar to Figure~\ref{fig:model}.}
    \label{fig:fit_hd114783}
\end{figure*}
\clearpage

% HD 114386 c-b, run 16986, psi MAP 53.05 deg
\begin{figure*}[tp]
    \centering
    \includegraphics[width=0.9\linewidth]{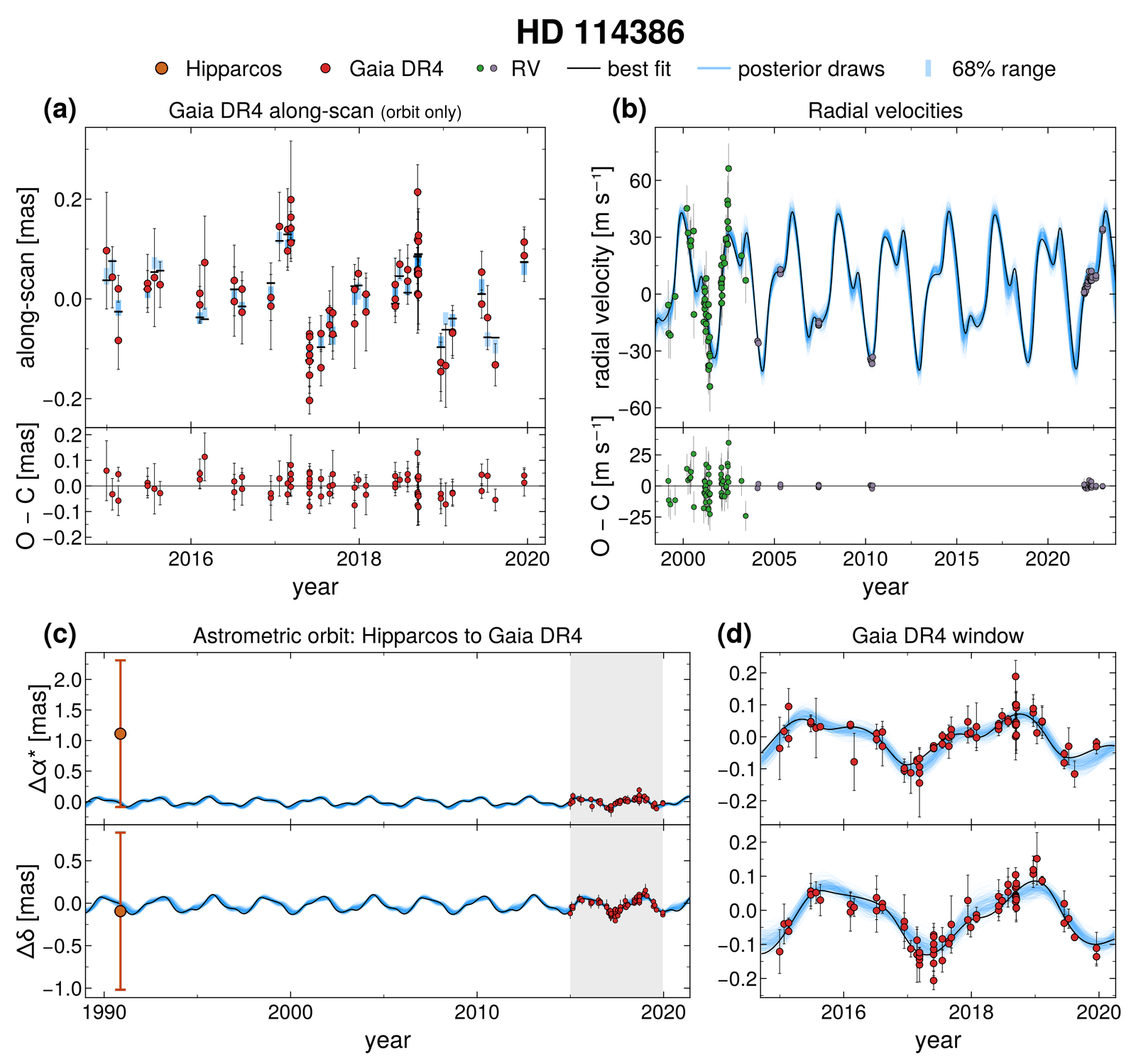}
    \caption{3-D Keplerian orbital models and data of HD~114386~b$\&$c using \textit{Gaia} DR4 epoch astrometry, RVs and \textit{Hipparcos} astrometry. Similar to Figure~\ref{fig:model}.}
    \label{fig:fit_hd114386}
\end{figure*}
\clearpage

% HD 134987 b-c, run 16976, psi MAP 54.25 deg
\begin{figure*}[tp]
    \centering
    \includegraphics[width=0.9\linewidth]{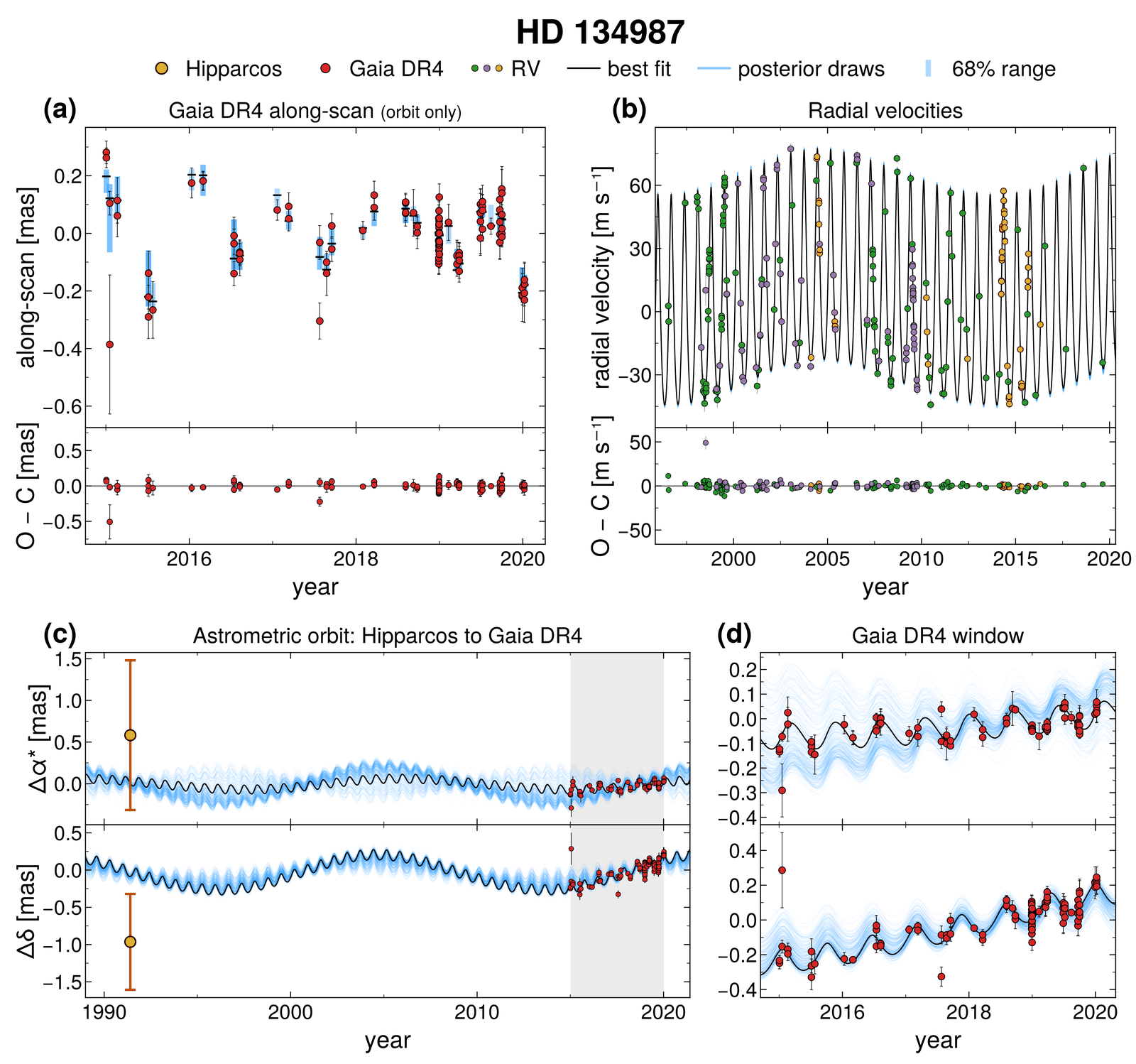}
    \caption{3-D Keplerian orbital models and data of HD~134987~b$\&$c using \textit{Gaia} DR4 epoch astrometry, RVs and \textit{Hipparcos} astrometry. Similar to Figure~\ref{fig:model}.}
    \label{fig:fit_hd134987}
\end{figure*}
\clearpage

% HD 47366 b-c, run 28194, psi MAP 64.10 deg
\begin{figure*}[tp]
    \centering
    \includegraphics[width=0.9\linewidth]{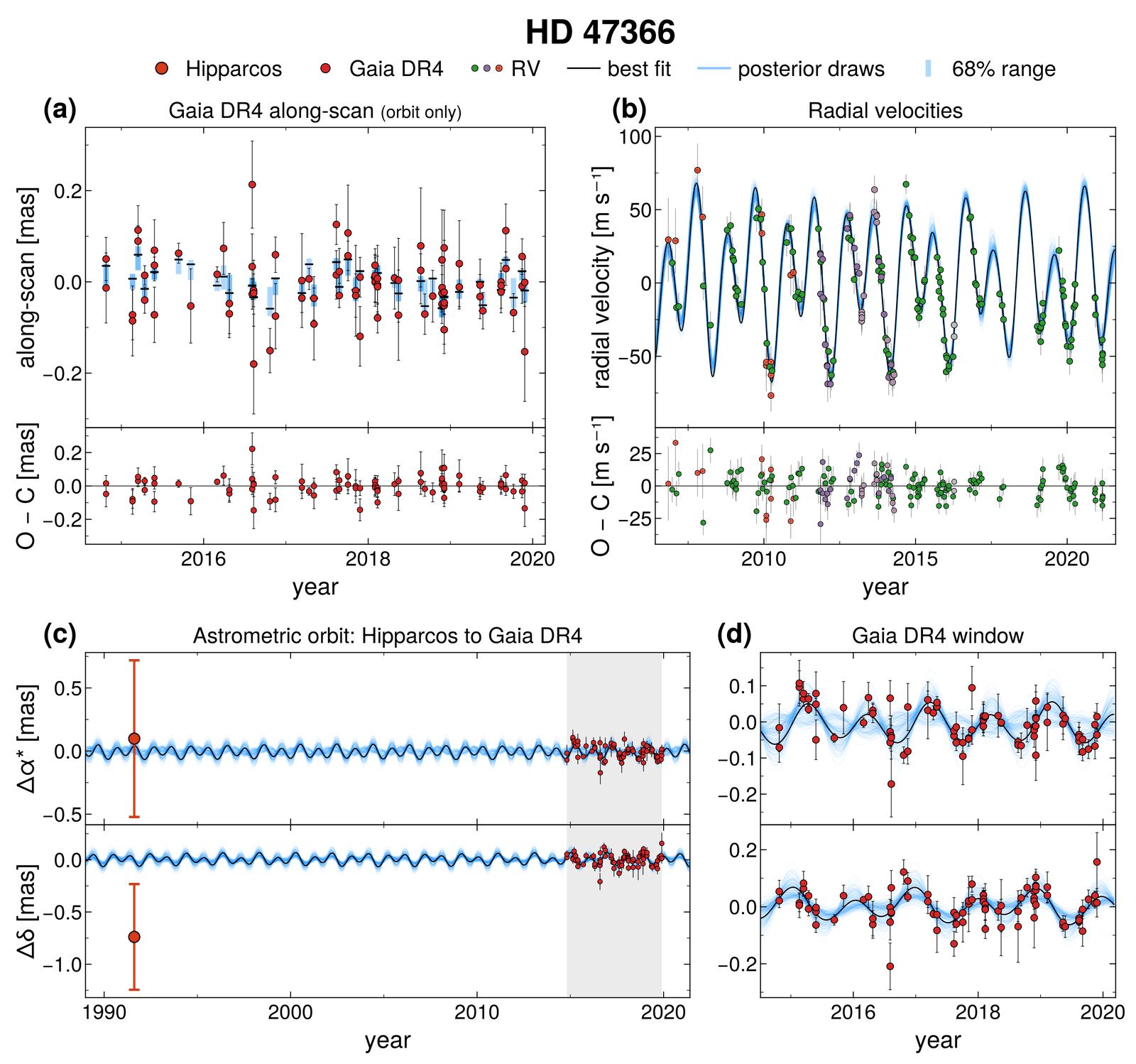}
    \caption{3-D Keplerian orbital models and data of HD~47366~b$\&$c using \textit{Gaia} DR4 epoch astrometry, RVs and \textit{Hipparcos} astrometry. Similar to Figure~\ref{fig:model}.}
    \label{fig:fit_hd47366}
\end{figure*}
\clearpage

% HD 108874 b-c, run 17154, psi MAP 75.35 deg
\begin{figure*}[tp]
    \centering
    \includegraphics[width=0.9\linewidth]{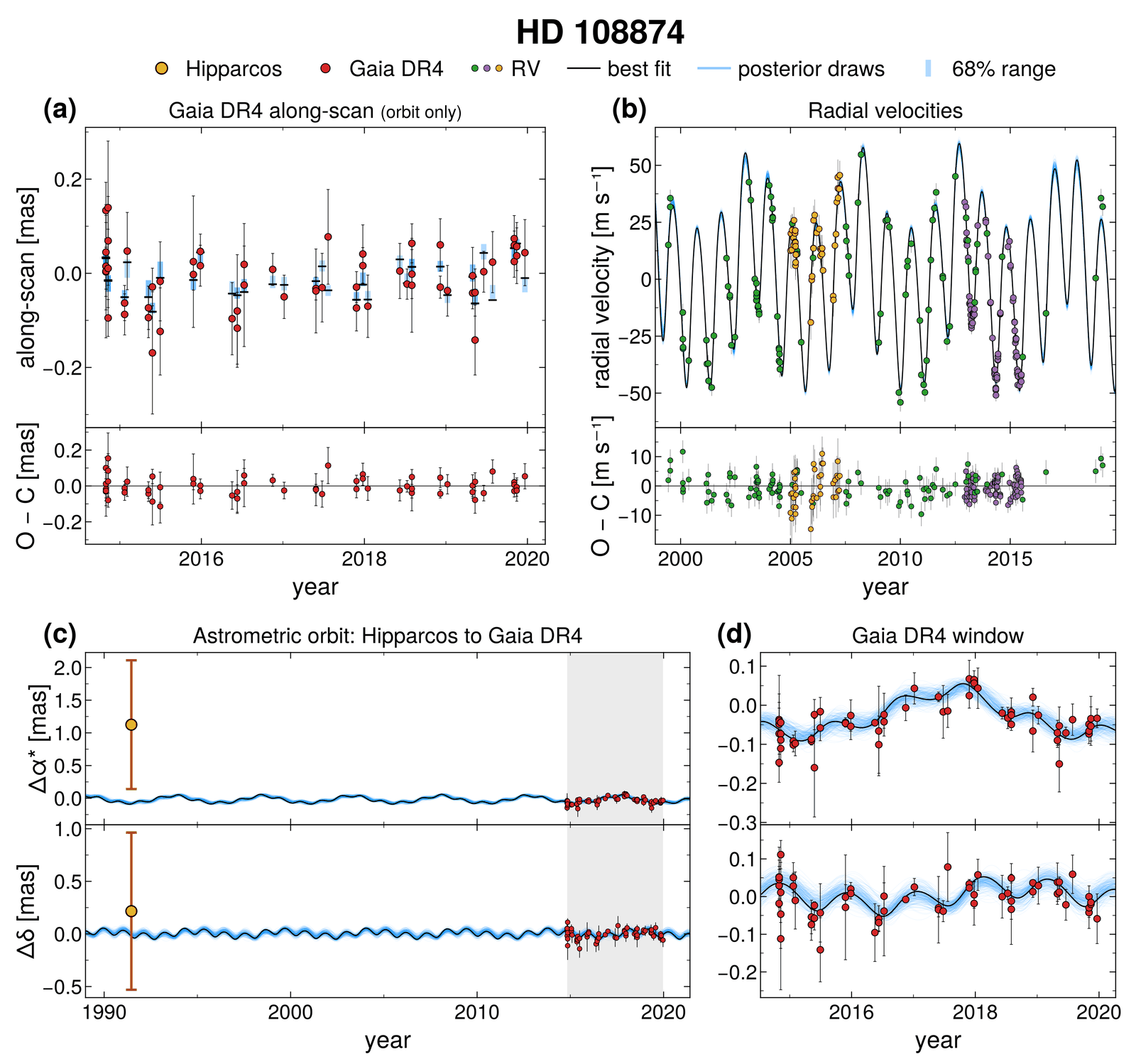}
    \caption{3-D Keplerian orbital models and data of HD~108874~b$\&$c using \textit{Gaia} DR4 epoch astrometry, RVs and \textit{Hipparcos} astrometry. Similar to Figure~\ref{fig:model}.}
    \label{fig:fit_hd108874}
\end{figure*}
\clearpage

% HD 4732 b-c, run 17127, psi MAP 75.35 deg
\begin{figure*}[tp]
    \centering
    \includegraphics[width=0.9\linewidth]{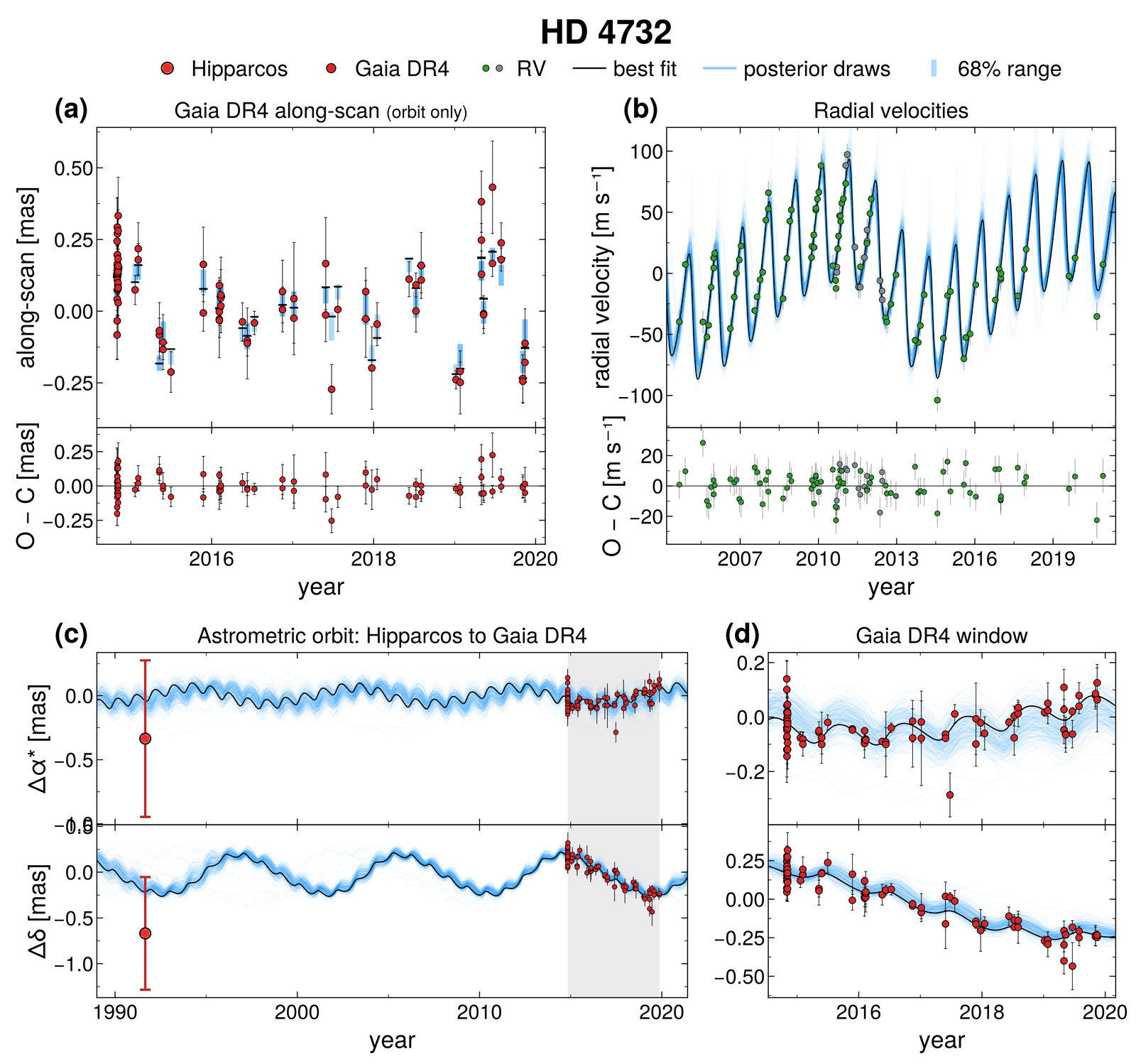}
    \caption{3-D Keplerian orbital models and data of HD~4732~b$\&$c using \textit{Gaia} DR4 epoch astrometry, RVs and \textit{Hipparcos} astrometry. Similar to Figure~\ref{fig:model}.}
    \label{fig:fit_hd4732}
\end{figure*}
\clearpage

%% For this sample we use BibTeX plus aasjournalv7.bst to generate the

\bibliography{sample701}{}

@ARTICLE{Butler2006,
  author = {Butler, R. P. and Wright, J. T. and Marcy, G. W. and Fischer, D. A. and Vogt, S. S. and Tinney, C. G. and Jones, H. R. A. and Carter, B. D. and Johnson, J. A. and McCarthy, C. and Penny, A. J.},
  title = "{Catalog of Nearby Exoplanets}",
  journal = {\apj},
  year = 2006,
  volume = {646},
  number = {1},
  pages = {505},
  doi = {10.1086/504701}
}

@misc{ThompsonBlakely2026,
  author    = {Thompson, William and Blakely, Dori},
  title     = {The {HipTyc} Catalogue: {Hipparcos} and {Tycho-2}
               calibrated against {Gaia} {DR4} (and {DR3})},
  year      = {2026},
  version   = {v0.4},
  publisher = {GitHub},
  url       = {https://github.com/sefffal/HipTyc/releases/tag/v0.4}
}

@ARTICLE{Winn2015,
  author = {Winn, Joshua N. and Fabrycky, Daniel C.},
  title = "{The Occurrence and Architecture of Exoplanetary Systems}",
  journal = {\araa},
  year = 2015,
  volume = {53},
  number = {1},
  pages = {409},
  doi = {10.1146/annurev-astro-082214-122246}
}

@ARTICLE{Rasio1996,
  author = {Rasio, Frederic A. and Ford, Eric B.},
  title = "{Dynamical Instabilities and the Formation of Extrasolar Planetary Systems}",
  journal = {Science},
  year = 1996,
  volume = {274},
  number = {5289},
  pages = {954},
  doi = {10.1126/science.274.5289.954}
}

@ARTICLE{Fabrycky2007,
  author = {Fabrycky, Daniel and Tremaine, Scott},
  title = "{Shrinking Binary and Planetary Orbits by {Kozai} Cycles with Tidal Friction}",
  journal = {\apj},
  year = 2007,
  volume = {669},
  number = {2},
  pages = {1298},
  doi = {10.1086/521702}
}

@ARTICLE{Albrecht2022,
  author = {Albrecht, Simon H. and Dawson, Rebekah I. and Winn, Joshua N.},
  title = "{Stellar Obliquities in Exoplanetary Systems}",
  journal = {\pasp},
  year = 2022,
  volume = {134},
  number = {1038},
  pages = {082001},
  doi = {10.1088/1538-3873/ac6c09}
}

@ARTICLE{Chatterjee2008,
  author = {Chatterjee, Sourav and Ford, Eric B. and Matsumura, Soko and Rasio, Frederic A.},
  title = "{Dynamical Outcomes of Planet-Planet Scattering}",
  journal = {\apj},
  year = 2008,
  volume = {686},
  number = {1},
  pages = {580},
  doi = {10.1086/590227}
}

@ARTICLE{Juric2008,
  author = {Juri{\'c}, Mario and Tremaine, Scott},
  title = "{Dynamical Origin of Extrasolar Planet Eccentricity Distribution}",
  journal = {\apj},
  year = 2008,
  volume = {686},
  number = {1},
  pages = {603},
  doi = {10.1086/590047}
}

@ARTICLE{Wu2011,
  author = {Wu, Yanqin and Lithwick, Yoram},
  title = "{Secular Chaos and the Production of Hot {Jupiters}}",
  journal = {\apj},
  year = 2011,
  volume = {735},
  number = {2},
  pages = {109},
  doi = {10.1088/0004-637x/735/2/109}
}

@ARTICLE{Naoz2016,
  author = {Naoz, Smadar},
  title = "{The Eccentric {Kozai}-{Lidov} Effect and Its Applications}",
  journal = {\araa},
  year = 2016,
  volume = {54},
  number = {1},
  pages = {441},
  doi = {10.1146/annurev-astro-081915-023315}
}

@ARTICLE{Brandt2018,
  author = {Brandt, Timothy D.},
  title = "{The {Hipparcos}--{Gaia} Catalog of Accelerations}",
  journal = {\apjs},
  year = 2018,
  volume = {239},
  number = {2},
  pages = {31},
  doi = {10.3847/1538-4365/aaec06}
}

@ARTICLE{Brandt2021,
  author = {Brandt, Timothy D.},
  title = "{The {Hipparcos}--{Gaia} Catalog of Accelerations: {Gaia} {EDR3} Edition}",
  journal = {\apjs},
  year = 2021,
  volume = {254},
  number = {2},
  pages = {42},
  doi = {10.3847/1538-4365/abf93c}
}

@ARTICLE{Kervella2019,
  author = {Kervella, Pierre and Arenou, Fr{\'e}d{\'e}ric and Mignard, Fran{\c{c}}ois and Th{\'e}venin, Fr{\'e}d{\'e}ric},
  title = "{Stellar and substellar companions of nearby stars from {Gaia} {DR2}. Binarity from proper motion anomaly}",
  journal = {\aap},
  year = 2019,
  volume = {623},
  pages = {A72},
  doi = {10.1051/0004-6361/201834371}
}

@ARTICLE{Kervella2022,
  author = {Kervella, Pierre and Arenou, Fr{\'e}d{\'e}ric and Th{\'e}venin, Fr{\'e}d{\'e}ric},
  title = "{Stellar and substellar companions from {Gaia} {EDR3}. Proper-motion anomaly and resolved common proper-motion pairs}",
  journal = {\aap},
  year = 2022,
  volume = {657},
  pages = {A7},
  doi = {10.1051/0004-6361/202142146}
}

@ARTICLE{DeRosa2020,
  author = {De Rosa, Robert J. and Dawson, Rebekah and Nielsen, Eric L.},
  title = "{A significant mutual inclination between the planets within the $\pi$ {Mensae} system}",
  journal = {\aap},
  year = 2020,
  volume = {640},
  pages = {A73},
  doi = {10.1051/0004-6361/202038496}
}

@ARTICLE{Xuan2020,
  author = {Xuan, Jerry W and Wyatt, Mark C},
  title = "{Evidence for a high mutual inclination between the cold {Jupiter} and transiting super {Earth} orbiting $\pi$ {Men}}",
  journal = {\mnras},
  year = 2020,
  volume = {497},
  number = {2},
  pages = {2096},
  doi = {10.1093/mnras/staa2033}
}

@ARTICLE{McArthur2010,
  author = {McArthur, Barbara E. and Benedict, G. Fritz. and Barnes, Rory and Martioli, Eder and Korzennik, Sylvain and Nelan, Ed and Butler, R. Paul},
  title = "{New Observational Constraints on the $\upsilon$ {Andromedae} System with Data from the {Hubble Space Telescope} and {Hobby-Eberly} Telescope}",
  journal = {\apj},
  year = 2010,
  volume = {715},
  number = {2},
  pages = {1203},
  doi = {10.1088/0004-637x/715/2/1203}
}

@ARTICLE{McArthur2014,
  author = {McArthur, Barbara. E. and Benedict, G. Fritz. and Henry, Gregory W. and Hatzes, Artie and Cochran, William D. and Harrison, Tom E. and Johns-Krull, Chris and Nelan, Ed},
  title = "{Astrometry, Radial Velocity, and Photometry: The {HD} 128311 System Remixed with Data from {HST}, {HET}, and {APT}}",
  journal = {\apj},
  year = 2014,
  volume = {795},
  number = {1},
  pages = {41},
  doi = {10.1088/0004-637x/795/1/41}
}

@ARTICLE{Dawson2014,
  author = {Dawson, Rebekah I. and Johnson, John Asher and Fabrycky, Daniel C. and Foreman-Mackey, Daniel and Murray-Clay, Ruth A. and Buchhave, Lars A. and Cargile, Phillip A. and Clubb, Kelsey I. and Fulton, Benjamin J. and Hebb, Leslie and Howard, Andrew W. and Huber, Daniel and Shporer, Avi and Valenti, Jeff A.},
  title = "{Large Eccentricity, Low Mutual Inclination: The Three-dimensional Architecture of a Hierarchical System of Giant Planets}",
  journal = {\apj},
  year = 2014,
  volume = {791},
  number = {2},
  pages = {89},
  doi = {10.1088/0004-637x/791/2/89}
}

@ARTICLE{Mills2017,
  author = {Mills, Sean M. and Fabrycky, Daniel C.},
  title = "{{Kepler}-108: A Mutually Inclined Giant Planet System}",
  journal = {\aj},
  year = 2017,
  volume = {153},
  number = {1},
  pages = {45},
  doi = {10.3847/1538-3881/153/1/45}
}

@ARTICLE{Lacour2021,
  author = {Lacour, S. and Wang, J. J. and Rodet, L. and Nowak, M. and Shangguan, J. and Beust, H. and Lagrange, A.-M. and Abuter, R. and Amorim, A. and Asensio-Torres, R. and Benisty, M. and Berger, J.-P. and Blunt, S. and Boccaletti, A. and Bohn, A. and Bolzer, M.-L. and Bonnefoy, M. and Bonnet, H. and Bourdarot, G. and Brandner, W. and Cantalloube, F. and Caselli, P. and Charnay, B. and Chauvin, G. and Choquet, E. and Christiaens, V. and Cl{\'e}net, Y. and Coud{\'e} du Foresto, V. and Cridland, A. and Dembet, R. and Dexter, J. and de Zeeuw, P. T. and Drescher, A. and Duvert, G. and Eckart, A. and Eisenhauer, F. and Gao, F. and Garcia, P. and Garcia Lopez, R. and Gendron, E. and Genzel, R. and Gillessen, S. and Girard, J. H. and Haubois, X. and Heißel, G. and Henning, Th. and Hinkley, S. and Hippler, S. and Horrobin, M. and Houll{\'e}, M. and Hubert, Z. and Jocou, L. and Kammerer, J. and Keppler, M. and Kervella, P. and Kreidberg, L. and Lapeyr{\`e}re, V. and Le Bouquin, J.-B. and L{\'e}na, P. and Lutz, D. and Maire, A.-L. and M{\'e}rand, A. and Molli{\`e}re, P. and Monnier, J. D. and Mouillet, D. and Nasedkin, E. and Ott, T. and Otten, G. P. P. L. and Paladini, C. and Paumard, T. and Perraut, K. and Perrin, G. and Pfuhl, O. and Rickman, E. and Pueyo, L. and Rameau, J. and Rousset, G. and Rustamkulov, Z. and Samland, M. and Shimizu, T. and Sing, D. and Stadler, J. and Stolker, T. and Straub, O. and Straubmeier, C. and Sturm, E. and Tacconi, L. J. and van Dishoeck, E. F. and Vigan, A. and Vincent, F. and von Fellenberg, S. D. and Ward-Duong, K. and Widmann, F. and Wieprecht, E. and Wiezorrek, E. and Woillez, J. and Yazici, S. and Young, A. and },
  title = "{The mass of $\beta$ {Pictoris} c from $\beta$ {Pictoris} b orbital motion}",
  journal = {\aap},
  year = 2021,
  volume = {654},
  pages = {L2},
  doi = {10.1051/0004-6361/202141889}
}

@ARTICLE{GaiaCollaboration2026,
       author = {{Gaia Collaboration} and {Brown}, A.~G.~A. and {Vallenari}, A. and {Sahlmann}, J. and {de Bruijne}, J.~H.~J. and {Prusti}, T. and {Arenou}, F. and {Babusiaux}, C. and {Bakker}, J. and {Barbier}, A. and {Biermann}, M. and {Creevey}, O.~L. and {Ducourant}, C. and {Evans}, D.~W. and {Eyer}, L. and {Jordi}, C. and {Klioner}, S.~A. and {Lammers}, U. and {Lindegren}, L. and {Luri}, X. and {Mignard}, F. and {Randich}, S. and {Sartoretti}, P. and {Smiljanic}, R. and {Tanga}, P. and {Teyssier}, D. and {Walton}, N.~A. and {Aerts}, C. and {Bailer-Jones}, C.~A.~L. and {Bastian}, U. and {Cropper}, M. and {Drimmel}, R. and {Hutton}, A. and {Jansen}, F. and {Katz}, D. and {Lattanzi}, M.~G. and {Nicolas}, C. and {Soubiran}, C. and {Th{\'e}venin}, F. and {van Leeuwen}, F. and {Andrae}, R. and {Audard}, M. and {Blomme}, R. and {Casta{\~n}eda}, J. and {De Angeli}, F. and {Fabricius}, C. and {Fouesneau}, M. and {Fr{\'e}mat}, Y. and {Galluccio}, L. and {Guerrier}, A. and {Heiter}, U. and {Masana}, E. and {Messineo}, R. and {Nienartowicz}, K. and {Pailler}, F. and {Panuzzo}, P. and {Roux}, W. and {Seabroke}, G.~M. and {Sordo}, R. and {Gracia-Abril}, G. and {Mora}, A. and {Portell}, J. and {Altmann}, M. and {Benson}, K. and {Berthier}, J. and {Burgess}, P.~W. and {Busonero}, D. and {Busso}, G. and {Cacciari}, C. and {C{\'a}novas}, H. and {Carrasco}, J.~M. and {Carry}, B. and {Cellino}, A. and {Cheek}, N. and {Clementini}, G. and {Damerdji}, Y. and {Davidson}, M. and {de Teodoro}, P. and {Delchambre}, L. and {Dell'Oro}, A. and {Fraile Garcia}, E. and {Garabato}, D. and {Garc{\'\i}a-Lario}, P. and {Garralda Torres}, N. and {Gavras}, P. and {Haigron}, R. and {Hambly}, N.~C. and {Harrison}, D.~L. and {Hatzidimitriou}, D. and {Hern{\'a}ndez}, J. and {Hestroffer}, D. and {Hodgkin}, S.~T. and {Holl}, B. and {Jamal}, S. and {Jevardat de Fombelle}, G. and {Jordan}, S. and {Krone-Martins}, A. and {Lanzafame}, A.~C. and {Lobel}, A. and {L{\"o}ffler}, W. and {Lorca}, A. and {Marchal}, O. and {Marrese}, P.~M. and {Moitinho}, A. and {Montegriffo}, P. and {Muinonen}, K. and {Nu{\~n}ez Campos}, M. and {Oreshina-Slezak}, I. and {Osborne}, P. and {Pancino}, E. and {Pauwels}, T. and {Recio-Blanco}, A. and {Riello}, M. and {Robin}, A.~C. and {Roegiers}, T. and {Sarro}, L.~M. and {Siopis}, C. and {Smith}, M. and {Sozzetti}, A. and {Utrilla}, E. and {Weingrill}, K. and {Zhao}, H. and {Abbas}, U. and {{\'A}brah{\'a}m}, P. and {Abreu Aramburu}, A. and {Ahmed}, S. and {Akhmetov}, V.~S. and {Alessi}, B. and {Almeida}, D. and {Altavilla}, G. and {{\'A}lvarez}, M.~A. and {Anders}, F. and {Anderson}, R.~I. and {Anglada Varela}, E. and {Antoja}, T. and {Baig}, S. and {Baines}, D. and {Bakaev}, N. and {Baker}, S.~G. and {Balaguer-N{\'u}{\~n}ez}, L. and {Balog}, Z. and {Barache}, C. and {Barbieri}, A. and {Barstow}, M.~A. and {Bartolom{\'e}}, S. and {Bashi}, D. and {Bassilana}, J.-L. and {Baudeau}, N. and {Becciani}, U. and {Bellas-Velidis}, I. and {Bellazzini}, M. and {Beordo}, W. and {Bernet}, M. and {Bertolotto}, C. and {Bertone}, S. and {Bianchi}, L. and {Binnenfeld}, A. and {Bland-Hawthorn}, J. and {Boch}, T. and {Boeche}, C. and {Boix Duran}, F. and {Bombrun}, A. and {Bossini}, D. and {Bouquillon}, S. and {Bragaglia}, A. and {Braine}, J. and {Bramante}, L. and {Breedt}, E. and {Brouillet}, N. and {Bucciarelli}, B. and {Butkevich}, A.~G. and {Buzzi}, R. and {Caballero}, I. and {Cabezas}, D. and {Caffau}, E. and {Cancelliere}, R. and {Cantat-Gaudin}, T. and {Cantero Mitjans}, C. and {Capilla Guilarte}, D. and {Carballo}, R. and {Carlucci}, T. and {Carnerero}, M.~I. and {Casamiquela}, L. and {Casey}, A.~R. and {Cassam-Chena{\"\i}}, G. and {Castellani}, M. and {Castro-Ginard}, A. and {Cesare}, V. and {Chamarthi}, S. and {Charlot}, P. and {Chaudet}, C. and {Chemin}, L. and {Chiavassa}, A. and {Chornay}, N. and {Chosson}, D. and {Chritin}, M. and {Cooper}, W.~J. and {Cornez}, T. and {Couanon}, A. and {Cowell}, S.},
        title = "{Gaia Data Release 4. Content and Properties}",
      journal = {arXiv e-prints},
         year = 2026,
        month = dec,
          eid = {arXiv:2612.06191},
        pages = {arXiv:2612.06191},
          doi = {10.48550/arXiv.2612.06191},
archivePrefix = {arXiv},
       eprint = {2612.06191},
 primaryClass = {astro-ph.IM},
       adsurl = {https://scixplorer.org/abs/2026arXiv261206191G}
}

@ARTICLE{Hernandez2026,
       author = {{Hern{\'a}ndez}, J. and {Lindegren}, L. and {Klioner}, S. and {Bastian}, U. and {Bombrun}, A. and {Crowley}, C. and {Gerlach}, E. and {Ramos-Lerate}, M. and {Steidelm{\"u}ller}, H. and {Casta{\~n}eda}, J. and {Davidson}, M. and {Rowell}, N. and {de Torres}, A. and {Delgado}, A. and {Sahlmann}, J. and {Teyssier}, D. and {Hobbs}, D. and {Dolgakov}, I. and {Geyer}, R. and {Meichsner}, J. and {Torra}, F. and {Biermann}, M. and {Lammers}, U. and {Ortiz de Landaluce}, I. and {Gaillard}, N. and {Fabricius}, C. and {Portell}, J. and {Gracia-Abril}, G. and {Abbas}, U. and {Abreu Aramburu}, A. and {Akhmetov}, V.~S. and {Altmann}, M. and {Balaguer-N{\'u}{\~n}ez}, L. and {Balog}, Z. and {Barache}, C. and {Becciani}, U. and {Bernet}, M. and {Bertolotto}, C. and {Bertone}, S. and {Bianchi}, L. and {Bouquillon}, S. and {Brown}, A.~G.~A. and {Bucciarelli}, B. and {Busonero}, D. and {Butkevich}, A.~G. and {Buzzi}, R. and {Cabezas}, D. and {Cancelliere}, R. and {C{\'a}novas}, H. and {Carlucci}, T. and {Cesare}, V. and {Charlot}, P. and {Crosta}, M. and {Drimmel}, R. and {Esquej}, P. and {Fernandez Centeno}, A. and {Fern{\'a}ndez-Hern{\'a}ndez}, J. and {Fienga}, A. and {Filipello}, L. and {Fraile Garcia}, E. and {Gai}, M. and {Garralda Torres}, N. and {Guerra}, R. and {Guti{\'e}rrez-S{\'a}nchez}, R. and {Hambly}, N.~C. and {Hilger}, T. and {Hurtado Moreno}, J. and {Jordan}, S. and {Jorissen}, A. and {Lattanzi}, M.~G. and {Liao}, S. and {Licata}, E. and {Lister}, T.~A. and {L{\"o}ffler}, W. and {L{\'o}pez-Miralles}, J. and {Manche}, H. and {Marchant}, J.~M. and {Mar{\'\i}n Pina}, D. and {Mart{\'\i}n-Fleitas}, J.~M. and {Masip}, A. and {McMillan}, P.~J. and {Mignard}, F. and {Mints}, A. and {Molina}, D. and {Montero}, A. and {Mora}, A. and {Morbidelli}, R. and {Mudimadugula}, R. and {Nu{\~n}ez Campos}, M. and {Pagani}, C. and {Panuzzo}, P. and {del Peloso}, E.~F. and {Perina}, S. and {Poggio}, E. and {Prusti}, T. and {Re Fiorentin}, P. and {Riva}, A. and {Sagrist{\`a} Sell{\'e}s}, A. and {Sanchez Gimenez}, V. and {Sarasso}, M. and {Sciacca}, E. and {Serpell}, E. and {Smart}, R.~L. and {Souami}, D. and {Spagna}, A. and {Steele}, I.~A. and {Stuhlinger}, M. and {Taris}, F. and {Utrilla}, E. and {Vecchiato}, A. and {Villar}, E. and {Weingrill}, K.},
        title = "{Gaia Data Release 4: The astrometric solution}",
      journal = {arXiv e-prints},
         year = 2026,
        month = dec,
          eid = {arXiv:2612.03167},
        pages = {arXiv:2612.03167},
          doi = {10.48550/arXiv.2612.03167},
archivePrefix = {arXiv},
       eprint = {2612.03167},
 primaryClass = {astro-ph.GA},
       adsurl = {https://scixplorer.org/abs/2026arXiv261203167H}
}

@ARTICLE{Tsiganis2005,
  author = {Tsiganis, K. and Gomes, R. and Morbidelli, A. and Levison, H. F.},
  title = "{Origin of the orbital architecture of the giant planets of the {Solar System}}",
  journal = {Nature},
  year = 2005,
  volume = {435},
  number = {7041},
  pages = {459},
  doi = {10.1038/nature03539}
}

@ARTICLE{Walsh2011,
  author = {Walsh, Kevin J. and Morbidelli, Alessandro and Raymond, Sean N. and O'Brien, David P. and Mandell, Avi M.},
  title = "{A low mass for Mars from {Jupiter}'s early gas-driven migration}",
  journal = {Nature},
  year = 2011,
  volume = {475},
  number = {7355},
  pages = {206},
  doi = {10.1038/nature10201}
}

@ARTICLE{Nesvorny2012,
  author = {Nesvorn{\'y}, David and Morbidelli, Alessandro},
  title = "{Statistical Study of the Early {Solar System}'s Instability with Four, Five, and Six Giant Planets}",
  journal = {\aj},
  year = 2012,
  volume = {144},
  number = {4},
  pages = {117},
  doi = {10.1088/0004-6256/144/4/117}
}

@ARTICLE{Nesvorny2018,
  author = {Nesvorn{\'y}, David},
  title = "{Dynamical Evolution of the Early {Solar System}}",
  journal = {\araa},
  year = 2018,
  volume = {56},
  number = {1},
  pages = {137},
  doi = {10.1146/annurev-astro-081817-052028}
}

@ARTICLE{Orcas_I,
       author = {{Biddle}, Lauren I. and {Zhang}, Jingwen},
        title = "{Stellar Obliquities of Cold Jupiter and Brown Dwarf Systems I: Spin-Orbit Misalignment Grows with Orbital Eccentricity}",
      journal = {arXiv e-prints},
         year = 2026,
        month = nov,
          eid = {arXiv:2611.33506},
        pages = {arXiv:2611.33506},
          doi = {10.48550/arXiv.2611.33506},
archivePrefix = {arXiv},
       eprint = {2611.33506},
 primaryClass = {astro-ph.EP},
       adsurl = {https://scixplorer.org/abs/2026arXiv261133506B}
}

@ARTICLE{Thompson2026,
       author = {{Thompson}, William and {Blakely}, Dori and {Xuan}, Jerry W. and {Blouin}, Simon and {Zhang}, Jingwen and {Johnstone}, Doug and {Ruffio}, Jean-Baptiste and {Nielsen}, Eric and {Speedie}, Jessica and {Bowler}, Brendan P. and {Bouchard-C{\^o}t{\'e}}, Alexandre and {Franson}, Kyle and {Blunt}, Sarah and {Roberson}, William and {Cloutier}, Ryan and {Fogal}, Andre and {Hessel}, Kaitlyn and {Marois}, Christian and {Rochon}, Alexandra},
        title = "{Detecting and Characterizing Companions with a Calibrated Gaia DR2, DR3, and Hipparcos Catalog (G23H)}",
      journal = {arXiv e-prints},
         year = 2026,
        month = jan,
          eid = {arXiv:2602.00235},
        pages = {arXiv:2602.00235},
          doi = {10.48550/arXiv.2602.00235},
archivePrefix = {arXiv},
       eprint = {2602.00235},
 primaryClass = {astro-ph.EP},
       adsurl = {https://ui.adsabs.harvard.edu/abs/2026arXiv260200235T}
}

@ARTICLE{Christiansen2025,
  author = {Christiansen, Jessie L. and McElroy, Douglas L. and Harbut, Marcy and Ciardi, David R. and Crane, Megan and Good, John and Hardegree-Ullman, Kevin K. and Kesseli, Aurora Y. and Lund, Michael B. and Lynn, Meca and Muthiar, Ananda and Nilsson, Ricky and Oluyide, Toba and Papin, Michael and Rivera, Amalia and Swain, Melanie and Susemiehl, Nicholas D. and Tam, Raymond and van Eyken, Julian and Beichman, Charles},
  title = "{The {NASA} Exoplanet Archive and Exoplanet Follow-up Observing Program: Data, Tools, and Usage}",
  journal = {\psj},
  year = 2025,
  volume = {6},
  number = {8},
  pages = {186},
  doi = {10.3847/psj/ade3c2}
}

@ARTICLE{Thompson2023,
  author = {Thompson, William and Lawrence, Jensen and Blakely, Dori and Marois, Christian and Wang, Jason and Giordano, Mos{\'e} and Brandt, Timothy and Johnstone, Doug and Ruffio, Jean-Baptiste and Ammons, S. Mark and Crotts, Katie A. and Do {\'O}, Clarissa R. and Gonzales, Eileen C. and Rice, Malena},
  title = "{Octofitter: Fast, Flexible, and Accurate Orbit Modeling to Detect Exoplanets}",
  journal = {\aj},
  year = 2023,
  volume = {166},
  number = {4},
  pages = {164},
  doi = {10.3847/1538-3881/acf5cc}
}

@BOOK{ESA1997,
  author = {{ESA}},
  title = "{The HIPPARCOS and TYCHO catalogues. Astrometric and photometric star catalogues derived from the ESA HIPPARCOS Space Astrometry Mission}",
  booktitle = {ESA Special Publication},
  series = {ESA Special Publication},
  volume = {1200},
  year = 1997
}

@ARTICLE{vanLeeuwen2007,
       author = {{van Leeuwen}, F.},
        title = "{Validation of the new Hipparcos reduction}",
      journal = {\aap},
         year = 2007,
        month = nov,
       volume = {474},
       number = {2},
        pages = {653-664},
          doi = {10.1051/0004-6361:20078357},
archivePrefix = {arXiv},
       eprint = {0708.1752},
 primaryClass = {astro-ph},
       adsurl = {https://ui.adsabs.harvard.edu/abs/2007A&A...474..653V}
}

@ARTICLE{Lee2006,
  author = {Lee, Man Hoi and Butler, R. Paul and Fischer, Debra A. and Marcy, Geoffrey W. and Vogt, Steven S.},
  title = "{On the 2:1 Orbital Resonance in the HD 82943 Planetary System}",
  journal = {\apj}, year = 2006, volume = {641}, pages = {1178-1187},
  eprint = {astro-ph/0512551}, archivePrefix = {arXiv}
}

@ARTICLE{Tan2013,
  author = {Tan, Xianyu and Payne, Matthew J. and Lee, Man Hoi and Ford, Eric B. and Howard, Andrew W. and Johnson, John A. and Marcy, Geoff W. and Wright, Jason T.},
  title = "{Characterizing the Orbital and Dynamical State of the HD 82943 Planetary System with Keck Radial Velocity Data}",
  journal = {\apj}, year = 2013, volume = {777}, number = {2}, pages = {101},
  doi = {10.1088/0004-637X/777/2/101}, eprint = {1306.0687}, archivePrefix = {arXiv}
}

@ARTICLE{Vogt2005,
  author = {Vogt, Steven S. and Butler, R. Paul and Marcy, Geoffrey W. and Fischer, Debra A. and Henry, Gregory W. and Laughlin, Greg and Wright, Jason T. and Johnson, John A.},
  title = "{Five New Multicomponent Planetary Systems}",
  journal = {\apj}, year = 2005, volume = {632}, pages = {638-658}
}

@ARTICLE{Rein2009,
  author = {Rein, H. and Papaloizou, J.~C.~B.},
  title = "{On the evolution of mean motion resonances through stochastic forcing: fast and slow libration modes and the origin of HD 128311}",
  journal = {\aap}, year = 2009, volume = {497}, pages = {595-609}
}

@ARTICLE{Robertson2012,
  author = {Robertson, Paul and Endl, Michael and Cochran, William D. and MacQueen, Phillip J. and Wittenmyer, Robert A. and Horner, J. and Brugamyer, Erik J. and Simon, Attila E. and Barnes, Stuart I. and Caldwell, Caroline},
  title = "{The McDonald Observatory Planet Search: New Long-period Giant Planets and Two Interacting Jupiters in the HD 155358 System}",
  journal = {\apj}, year = 2012, volume = {749}, pages = {39},
  eprint = {1202.0265}, archivePrefix = {arXiv}
}

@ARTICLE{Silburt2017,
  author = {Silburt, Ari and Rein, Hanno},
  title = "{Resonant structure, formation and stability of the planetary system HD155358}",
  journal = {\mnras}, year = 2017, volume = {469}, pages = {4613-4626},
  eprint = {1705.04240}, archivePrefix = {arXiv}
}

@ARTICLE{Wright2011,
  author = {Wright, J.~T. and Veras, D. and Ford, E.~B. and Johnson, J.~A. and Marcy, G.~W. and Howard, A.~W. and Isaacson, H. and Fischer, D.~A. and Spronck, J. and Anderson, J. and Valenti, J.},
  title = "{The California Planet Survey. III. A Possible 2:1 Resonance in the Exoplanetary Triple System HD 37124}",
  journal = {\apj}, year = 2011, volume = {730}, pages = {93}
}

@ARTICLE{Luque2019,
  author = {Luque, R. and Trifonov, T. and Reffert, S. and Quirrenbach, A. and Lee, M.~H. and Albrecht, S. and Fredslund Andersen, M. and Antoci, V. and Grundahl, F. and Schwab, C. and Wolthoff, V.},
  title = "{Precise radial velocities of giant stars. XIII. A second Jupiter orbiting in 4:3 resonance in the 7 CMa system}",
  journal = {\aap}, year = 2019, volume = {631}, pages = {A136},
  doi = {10.1051/0004-6361/201936464}, eprint = {1910.05853}, archivePrefix = {arXiv}
}

@ARTICLE{Correia2005,
  author = {Correia, A.~C.~M. and Udry, S. and Mayor, M. and Laskar, J. and Naef, D. and Pepe, F. and Queloz, D. and Santos, N.~C.},
  title = "{The CORALIE survey for southern extra-solar planets. XIII. A pair of planets around HD 202206 or a circumbinary planet?}",
  journal = {\aap}, year = 2005, volume = {440}, pages = {751-758}
}

@ARTICLE{Couetdic2010,
  author = {Couetdic, J. and Laskar, J. and Correia, A.~C.~M. and Mayor, M. and Udry, S.},
  title = "{Dynamical stability analysis of the HD 202206 system and constraints to the planetary orbits}",
  journal = {\aap}, year = 2010, volume = {519}, pages = {A10}
}

@ARTICLE{Quirrenbach2019,
  author = {Quirrenbach, A. and Trifonov, T. and Lee, M.~H. and Reffert, S.},
  title = "{Precise radial velocities of giant stars. XI. Two brown dwarfs in 6:1 mean motion resonance around the K giant star {$\nu$} Ophiuchi}",
  journal = {\aap}, year = 2019, volume = {624}, pages = {A18}
}

@ARTICLE{Lee2002,
  author = {Lee, Man Hoi and Peale, S.~J.},
  title = "{Dynamics and Origin of the 2:1 Orbital Resonances of the GJ 876 Planets}",
  journal = {\apj}, year = 2002, volume = {567}, pages = {596-609}
}

@ARTICLE{Kley2004,
  author = {Kley, W. and Peitz, J. and Bryden, G.},
  title = "{Evolution of planetary systems in resonance}",
  journal = {\aap}, year = 2004, volume = {414}, pages = {735-747}
}

@ARTICLE{Thommes2003,
  author = {Thommes, E.~W. and Lissauer, J.~J.},
  title = "{Resonant Inclination Excitation of Migrating Giant Planets}",
  journal = {\apj}, year = 2003, volume = {597}, pages = {566-580}
}

@ARTICLE{Libert2009,
  author = {Libert, A.-S. and Tsiganis, K.},
  title = "{Trapping in high-order orbital resonances and inclination excitation in extrasolar systems}",
  journal = {\mnras}, year = 2009, volume = {400}, pages = {1373-1382}
}

@ARTICLE{zhang2025,
       author = {{Zhang}, Jingwen and {Weiss}, Lauren M. and {Huber}, Daniel and {Xuan}, Jerry W. and {Bottom}, Michael and {Fulton}, Benjamin J. and {Isaacson}, Howard and {MacDougall}, Mason G. and {Saunders}, Nicholas},
        title = "{Discovery of a Jupiter Analog Misaligned to the Inner Planetary System in HD 73344}",
      journal = {\aj},
         year = 2025,
        month = apr,
       volume = {169},
       number = {4},
          eid = {200},
        pages = {200},
          doi = {10.3847/1538-3881/ada60a},
archivePrefix = {arXiv},
       eprint = {2408.09614},
 primaryClass = {astro-ph.EP},
       adsurl = {https://scixplorer.org/abs/2025AJ....169..200Z}
}

@ARTICLE{zhang2024,
       author = {{Zhang}, Jingwen and {Huber}, Daniel and {Weiss}, Lauren M. and {Xuan}, Jerry W. and {Burt}, Jennifer A. and {Dai}, Fei and {Saunders}, Nicholas and {Petigura}, Erik A. and {Rubenzahl}, Ryan A. and {Winn}, Joshua N. and et al.},
        title = "{A Testbed for Tidal Migration: The 3D Architecture of an Eccentric Hot Jupiter HD 118203 b Accompanied by a Possibly Aligned Outer Giant Planet}",
      journal = {\aj},
         year = 2024,
        month = dec,
       volume = {168},
       number = {6},
          eid = {295},
        pages = {295},
          doi = {10.3847/1538-3881/ad86c4},
archivePrefix = {arXiv},
       eprint = {2407.21377},
 primaryClass = {astro-ph.EP},
       adsurl = {https://scixplorer.org/abs/2024AJ....168..295Z}
}

@article{pigeons,
  title   = {Pigeons.jl: {D}istributed sampling from intractable distributions},
  author  = {Surjanovic, Nikola and Biron-Lattes, Miguel and Tiede, Paul and Syed, Saifuddin and Campbell, Trevor and Bouchard-C{\^o}t{\'e}, Alexandre},
  journal = {arXiv:2308.09769},
  year    = {2023}
}

@article{Kullback1951,
  author  = {Kullback, S. and Leibler, R. A.},
  title   = {On Information and Sufficiency},
  journal = {The Annals of Mathematical Statistics},
  year    = {1951}, volume = {22}, number = {1}, pages = {79--86},
  doi     = {10.1214/aoms/1177729694}}

@article{Lindley1956,
  author  = {Lindley, D. V.},
  title   = {On a Measure of the Information Provided by an Experiment},
  journal = {The Annals of Mathematical Statistics},
  year    = {1956}, volume = {27}, number = {4}, pages = {986--1005},
  doi     = {10.1214/aoms/1177728069}}

@article{Seehars2014,
  author  = {Seehars, S. and Amara, A. and Refregier, A. and Paranjape, A. and Akeret, J.},
  title   = {Information gains from cosmic microwave background experiments},
  journal = {Phys. Rev. D}, year = {2014}, volume = {90}, pages = {023533},
  eprint  = {1402.3593}}

@article{Handley2019,
  author  = {Handley, W. and Lemos, P.},
  title   = {Quantifying dimensionality: Bayesian cosmological model complexities},
  journal = {Phys. Rev. D}, year = {2019}, volume = {100}, pages = {023512},
  eprint  = {1903.06682}}

@ARTICLE{Handley2026,
       author = {{Handley}, Luke B. and {Howard}, Andrew W. and {Sanghi}, Aniket and {Mawet}, Dimitri and {Weiss}, Lauren M. and {Petigura}, Erik A. and {Fulton}, Benjamin J. and {Isaacson}, Howard and {Giacalone}, Steven and {Foley}, Jack},
        title = "{CLS-Gaia. II. Mutual Inclinations of Giant Planets}",
      journal = {arXiv e-prints},
         year = 2026,
        month = dec,
          eid = {arXiv:2612.06266},
        pages = {arXiv:2612.06266},
          doi = {10.48550/arXiv.2612.06266},
archivePrefix = {arXiv},
       eprint = {2612.06266},
 primaryClass = {astro-ph.EP},
       adsurl = {https://scixplorer.org/abs/2026arXiv261206266H}
}

@ARTICLE{KalinowskiAlbrecht2026,
       author = {{Kalinowski}, Kamil K. and {Albrecht}, Simon H.},
        title = "{Nearly coplanar orbits of giant planets with periods between one month and a century, from Gaia DR4 and Hipparcos}",
      journal = {arXiv e-prints},
         year = 2026,
        month = dec,
          eid = {arXiv:2612.15394},
        pages = {arXiv:2612.15394},
          doi = {10.48550/arXiv.2612.15394},
archivePrefix = {arXiv},
       eprint = {2612.15394},
 primaryClass = {astro-ph.EP},
       adsurl = {https://scixplorer.org/abs/2026arXiv261215394K}
}

@article{Fisher1953,
  author  = {Fisher, R.},
  title   = {Dispersion on a Sphere},
  journal = {Proc. R. Soc. Lond. A}, year = {1953}, volume = {217}, pages = {295--305},
  doi     = {10.1098/rspa.1953.0064}}

@book{Mardia2000,
  author    = {Mardia, K. V. and Jupp, P. E.},
  title     = {Directional Statistics},
  publisher = {Wiley}, address = {Chichester}, year = {2000}}

@article{Dickey1971,
  author  = {Dickey, J. M.},
  title   = {The Weighted Likelihood Ratio, Linear Hypotheses on Normal Location Parameters},
  journal = {The Annals of Mathematical Statistics}, year = {1971}, volume = {42}, number = {1}, pages = {204--223},
  doi     = {10.1214/aoms/1177693507}}

@article{Verdinelli1995,
  author  = {Verdinelli, I. and Wasserman, L.},
  title   = {Computing Bayes Factors Using a Generalization of the Savage-Dickey Density Ratio},
  journal = {Journal of the American Statistical Association}, year = {1995}, volume = {90}, number = {430}, pages = {614--618}}

@article{Trotta2007,
  author  = {Trotta, R.},
  title   = {Applications of Bayesian model selection to cosmological parameters},
  journal = {MNRAS}, year = {2007}, volume = {378}, pages = {72--82},
  eprint  = {astro-ph/0504022}}

@ARTICLE{Hogg2010,
  author  = {{Hogg}, David W. and {Myers}, Adam D. and {Bovy}, Jo},
  title   = "{Inferring the Eccentricity Distribution}",
  journal = {\apj},
  year    = 2010,
  month   = dec,
  volume  = {725},
  number  = {2},
  pages   = {2166-2175},
  doi     = {10.1088/0004-637X/725/2/2166},
  eprint  = {1008.4146},
  archivePrefix = {arXiv},
  primaryClass  = {astro-ph.SR},
  adsurl  = {https://ui.adsabs.harvard.edu/abs/2010ApJ...725.2166H}
}

@ARTICLE{ForemanMackey2014,
  author  = {{Foreman-Mackey}, Daniel and {Hogg}, David W. and {Morton}, Timothy D.},
  title   = "{Exoplanet Population Inference and the Abundance of Earth Analogs from Noisy, Incomplete Catalogs}",
  journal = {\apj},
  year    = 2014,
  month   = nov,
  volume  = {795},
  number  = {1},
  eid     = {64},
  pages   = {64},
  doi     = {10.1088/0004-637X/795/1/64},
  eprint  = {1406.3020},
  archivePrefix = {arXiv},
  primaryClass  = {astro-ph.EP},
  adsurl  = {https://ui.adsabs.harvard.edu/abs/2014ApJ...795...64F}
}

@ARTICLE{Fang2012,
  author  = {{Fang}, Julia and {Margot}, Jean-Luc},
  title   = "{Architecture of Planetary Systems Based on Kepler Data: Number of Planets and Coplanarity}",
  journal = {\apj},
  year    = 2012,
  volume  = {761},
  number  = {2},
  eid     = {92},
  pages   = {92},
  doi     = {10.1088/0004-637X/761/2/92},
  eprint  = {1207.5250},
  archivePrefix = {arXiv},
  adsurl  = {https://ui.adsabs.harvard.edu/abs/2012ApJ...761...92F}
}

@ARTICLE{Fabrycky2014,
  author  = {{Fabrycky}, Daniel C. and {Lissauer}, Jack J. and {Ragozzine}, Darin and others},
  title   = "{Architecture of Kepler's Multi-transiting Systems. II. New Investigations with Twice as Many Candidates}",
  journal = {\apj},
  year    = 2014,
  volume  = {790},
  number  = {2},
  eid     = {146},
  pages   = {146},
  doi     = {10.1088/0004-637X/790/2/146},
  eprint  = {1202.6328},
  archivePrefix = {arXiv},
  adsurl  = {https://ui.adsabs.harvard.edu/abs/2014ApJ...790..146F}
}

@ARTICLE{zhang2026,
       author = {{Zhang}, Jingwen and {Millar-Blanchaer}, Maxwell A. and {Bowler}, Brendan P. and {Pearce}, Tim D. and {Morgan}, Marvin and {Thompson}, William and {Blakely}, Dori},
        title = "{Exoplanets are predominately aligned with exo-Kuiper Belts}",
      journal = {arXiv e-prints},
         year = 2026,
        month = nov,
          eid = {arXiv:2611.17423},
        pages = {arXiv:2611.17423},
          doi = {10.48550/arXiv.2611.17423},
archivePrefix = {arXiv},
       eprint = {2611.17423},
 primaryClass = {astro-ph.EP},
       adsurl = {https://scixplorer.org/abs/2026arXiv261117423Z}
}

@ARTICLE{Ford2001,
  author  = {{Ford}, Eric B. and {Havlickova}, Marketa and {Rasio}, Frederic A.},
  title   = "{Dynamical Instabilities in Extrasolar Planetary Systems Containing Two Giant Planets}",
  journal = {\icarus},
  year    = 2001,
  month   = apr,
  volume  = {150},
  number  = {2},
  pages   = {303-313},
  doi     = {10.1006/icar.2001.6588},
  eprint  = {astro-ph/0010178},
  archivePrefix = {arXiv},
  adsurl  = {https://ui.adsabs.harvard.edu/abs/2001Icar..150..303F}
}

@ARTICLE{Goldreich2003,
  author  = {{Goldreich}, Peter and {Sari}, Re'em},
  title   = "{Eccentricity Evolution for Planets in Gaseous Disks}",
  journal = {\apj},
  year    = 2003,
  month   = mar,
  volume  = {585},
  number  = {2},
  pages   = {1024-1037},
  doi     = {10.1086/346202},
  eprint  = {astro-ph/0202462},
  archivePrefix = {arXiv},
  adsurl  = {https://ui.adsabs.harvard.edu/abs/2003ApJ...585.1024G}
}

@ARTICLE{Kley2006,
  author  = {{Kley}, W. and {Dirksen}, G.},
  title   = "{Disk eccentricity and embedded planets}",
  journal = {\aap},
  year    = 2006,
  month   = feb,
  volume  = {447},
  number  = {1},
  pages   = {369-377},
  doi     = {10.1051/0004-6361:20053914},
  eprint  = {astro-ph/0510393},
  archivePrefix = {arXiv},
  adsurl  = {https://ui.adsabs.harvard.edu/abs/2006A&A...447..369K}
}

@article{Morgan2025,
    author = {{Morgan}, Marvin and {Bowler}, Brendan P.
              and {Tran}, Quang H. and {Wittenmyer}, Robert A.
              and {Wright}, Duncan J. and {Zhou}, George
              and {Fairnington}, Tyler R.},
    title = "{Exploring Warm Jupiter Migration Pathways with
              Eccentricities. I. Catalog of Uniform Keplerian
              Fits to Radial Velocities of 200 Warm Jupiters}",
    journal = {\apjs},
    year = 2025,
    volume = {280},
    eid = {76},
    pages = {76},
    doi = {10.3847/1538-4365/adf55d},
    eprint = {2510.02564},
    archivePrefix = {arXiv},
    primaryClass = {astro-ph.EP}
}

@article{Addison2013,
    author = {{Addison}, B. C. and {Tinney}, C. G. and
              {Wright}, D. J. and {Bayliss}, D. and
              {Zhou}, G. and {Hartman}, J. D. and
              {Bakos}, G. {\'A}. and {Schmidt}, B.},
    title = "{A Nearly Polar Orbit for the Extrasolar Hot Jupiter WASP-79b}",
    journal = {\apjl},
    year = 2013,
    volume = {774},
    number = {1},
    pages = {L9},
    doi = {10.1088/2041-8205/774/1/L9},
    archivePrefix = {arXiv},
    eprint = {1306.0878},
    primaryClass = {astro-ph.EP}
}

@article{Bayliss2010,
    author = {{Bayliss}, Daniel D. R. and {Winn}, Joshua N.
              and {Mardling}, Rosemary A. and {Sackett}, Penny D.},
    title = "{Confirmation of a Retrograde Orbit for Exoplanet WASP-17b}",
    journal = {\apjl},
    year = 2010,
    volume = {722},
    number = {2},
    pages = {L224--L227},
    doi = {10.1088/2041-8205/722/2/L224},
    archivePrefix = {arXiv},
    eprint = {1009.5061},
    primaryClass = {astro-ph.EP}
}

@ARTICLE{Arriagada2010,
    author = {{Arriagada}, Pamela and {Butler}, R. Paul and {Minniti}, Dante and {L{\'o}pez-Morales}, Mercedes and {Shectman}, Stephen A. and {Adams}, Fred C. and {Boss}, Alan P. and {Chambers}, John E.},
    title = "{Five Long-period Extrasolar Planets in Eccentric orbits from the Magellan Planet Search Program}",
    journal = {\apj},
    year = 2010,
    month = mar,
    volume = {711},
    pages = {1229-1235},
    doi = {10.1088/0004-637x/711/2/1229}
}

@ARTICLE{Baranne1979,
    author = {{Baranne}, A. and {Mayor}, M. and {Poncet}, J.L.},
    title = "{Coravel--- A new tool for radial velocity measurements}",
    journal = {Vistas in Astronomy},
    year = 1979,
    month = jan,
    volume = {23},
    pages = {279-316},
    doi = {10.1016/0083-6656(79)90016-3}
}

@ARTICLE{Benatti2017,
    author = {{Benatti}, S. and {Desidera}, S. and {Damasso}, M. and {Malavolta}, L. and {Lanza}, A. F. and {Biazzo}, K. and {Bonomo}, A. S. and {Claudi}, R. U. and {Marzari}, F. and {Poretti}, E. and {Gratton}, R. and {Micela}, G. and {Pagano}, I. and {Piotto}, G. and {Sozzetti}, A. and {Boccato}, C. and {Cosentino}, R. and {Covino}, E. and {Maggio}, A. and {Molinari}, E. and {Smareglia}, R. and {Affer}, L. and {Andreuzzi}, G. and {Bignamini}, A. and {Borsa}, F. and {di Fabrizio}, L. and {Esposito}, M. and {Martinez Fiorenzano}, A. and {Messina}, S. and {Giacobbe}, P. and {Harutyunyan}, A. and {Knapic}, C. and {Maldonado}, J. and {Masiero}, S. and {Nascimbeni}, V. and {Pedani}, M. and {Rainer}, M. and {Scandariato}, G. and {Silvotti}, R.},
    title = "{The GAPS Programme with HARPS-N at TNG. XII. Characterization of the planetary system around HD 108874}",
    journal = {\aap},
    year = 2017,
    month = mar,
    volume = {599},
    pages = {A90},
    doi = {10.1051/0004-6361/201629484}
}

@ARTICLE{Borgniet2014,
    author = {{Borgniet}, S. and {Boisse}, I. and {Lagrange}, A.-M. and {Bouchy}, F. and {Arnold}, L. and {D{\'\i}az}, R. F. and {Galland}, F. and {Delorme}, P. and {H{\'e}brard}, G. and {Santerne}, A. and {Ehrenreich}, D. and {S{\'e}gransan}, D. and {Bonfils}, X. and {Delfosse}, X. and {Santos}, N. C. and {Forveille}, T. and {Moutou}, C. and {Udry}, S. and {Eggenberger}, A. and {Pepe}, F. and {Astudillo}, N. and {Montagnier}, G.},
    title = "{Extrasolar planets and brown dwarfs around A-F type stars. VIII. A giant planet orbiting the young star HD 113337}",
    journal = {\aap},
    year = 2014,
    month = jan,
    volume = {561},
    pages = {A65},
    doi = {10.1051/0004-6361/201321783}
}

@ARTICLE{Bouchy2009,
    author = {{Bouchy}, F. and {Mayor}, M. and {Lovis}, C. and {Udry}, S. and {Benz}, W. and {Bertaux}, J.-L. and {Delfosse}, X. and {Mordasini}, C. and {Pepe}, F. and {Queloz}, D. and {Segransan}, D.},
    title = "{The HARPS search for southern extra-solar planets. XVII. Super-Earth and Neptune-mass planets in multiple planet systems HD 47 186 and HD 181 433}",
    journal = {\aap},
    year = 2009,
    month = mar,
    volume = {496},
    pages = {527-531},
    doi = {10.1051/0004-6361:200810669}
}

@INPROCEEDINGS{Buchschacher2015,
    author = {{Buchschacher}, N. and {S{\'e}gransan}, D. and {Udry}, S. and {D{\'\i}az}, R.},
    title = "{Data and Analysis Center for Exoplanets}",
    booktitle = {Astronomical Data Analysis Software and Systems XXIV (ADASS XXIV)},
    year = 2015,
    editor = {{Taylor}, A.~R. and {Rosolowsky}, E.},
    series = {Astronomical Society of the Pacific Conference Series},
    volume = {495},
    pages = {7}
}

@ARTICLE{Butler1999,
    author = {{Butler}, R. Paul and {Marcy}, Geoffrey W. and {Fischer}, Debra A. and {Brown}, Timothy M. and {Contos}, Adam R. and {Korzennik}, Sylvain G. and {Nisenson}, Peter and {Noyes}, Robert W.},
    title = "{Evidence for Multiple Companions to Andromedae}",
    journal = {\apj},
    year = 1999,
    month = dec,
    volume = {526},
    pages = {916-927},
    doi = {10.1086/308035}
}

@ARTICLE{Butler2001,
    author = {{Butler}, R. Paul and {Tinney}, C. G. and {Marcy}, Geoffrey W. and {Jones}, Hugh R. A. and {Penny}, Alan J. and {Apps}, Kevin},
    title = "{Two New Planets from the Anglo-Australian Planet Search}",
    journal = {\apj},
    year = 2001,
    month = jul,
    volume = {555},
    pages = {410-417},
    doi = {10.1086/321467}
}

@ARTICLE{Butler2017,
    author = {{Butler}, R. Paul and {Vogt}, Steven S. and {Laughlin}, Gregory and {Burt}, Jennifer A. and {Rivera}, Eugenio J. and {Tuomi}, Mikko and {Teske}, Johanna and {Arriagada}, Pamela and {Diaz}, Matias and {Holden}, Brad and {Keiser}, Sandy},
    title = "{The LCES HIRES/Keck Precision Radial Velocity Exoplanet Survey}",
    journal = {\aj},
    year = 2017,
    month = may,
    volume = {153},
    pages = {208},
    doi = {10.3847/1538-3881/aa66ca}
}

@ARTICLE{Diaz2012,
    author = {{D{\'\i}az}, R. F. and {Santerne}, A. and {Sahlmann}, J. and {H{\'e}brard}, G. and {Eggenberger}, A. and {Santos}, N. C. and {Moutou}, C. and {Arnold}, L. and {Boisse}, I. and {Bonfils}, X. and {Bouchy}, F. and {Delfosse}, X. and {Desort}, M. and {Ehrenreich}, D. and {Forveille}, T. and {Lagrange}, A.-M. and {Lovis}, C. and {Pepe}, F. and {Perrier}, C. and {Queloz}, D. and {S{\'e}gransan}, D. and {Udry}, S. and {Vidal-Madjar}, A.},
    title = "{The SOPHIE search for northern extrasolar planets. IV. Massive companions in the planet-brown dwarf boundary}",
    journal = {\aap},
    year = 2012,
    month = feb,
    volume = {538},
    pages = {A113},
    doi = {10.1051/0004-6361/201117935}
}

@ARTICLE{Diaz2016,
    author = {{D{\'\i}az}, R. F. and {S{\'e}gransan}, D. and {Udry}, S. and {Lovis}, C. and {Pepe}, F. and {Dumusque}, X. and {Marmier}, M. and {Alonso}, R. and {Benz}, W. and {Bouchy}, F. and {Coffinet}, A. and {Collier Cameron}, A. and {Deleuil}, M. and {Figueira}, P. and {Gillon}, M. and {Lo Curto}, G. and {Mayor}, M. and {Mordasini}, C. and {Motalebi}, F. and {Moutou}, C. and {Pollacco}, D. and {Pompei}, E. and {Queloz}, D. and {Santos}, N. and {Wyttenbach}, A.},
    title = "{The HARPS search for southern extra-solar planets. XXXVIII. Bayesian re-analysis of three systems. New super-Earths, unconfirmed signals, and magnetic cycles}",
    journal = {\aap},
    year = 2016,
    month = jan,
    volume = {585},
    pages = {A134},
    doi = {10.1051/0004-6361/201526729}
}

@ARTICLE{Fischer2001,
    author = {{Fischer}, Debra A. and {Marcy}, Geoffrey W. and {Butler}, R. Paul and {Vogt}, Steven S. and {Frink}, Sabine and {Apps}, Kevin},
    title = "{Planetary Companions to HD 12661, HD 92788, and HD 38529 and Variations in Keplerian Residuals of Extrasolar Planets}",
    journal = {\apj},
    year = 2001,
    month = apr,
    volume = {551},
    pages = {1107-1118},
    doi = {10.1086/320224}
}

@ARTICLE{Fischer2002,
    author = {{Fischer}, Debra A. and {Marcy}, Geoffrey W. and {Butler}, R. Paul and {Laughlin}, Gregory and {Vogt}, Steven S.},
    title = "{A Second Planet Orbiting 47 Ursae Majoris}",
    journal = {\apj},
    year = 2002,
    month = jan,
    volume = {564},
    pages = {1028-1034},
    doi = {10.1086/324336}
}

@ARTICLE{Fischer2003,
    author = {{Fischer}, Debra A. and {Marcy}, Geoffrey W. and {Butler}, R. Paul and {Vogt}, Steven S. and {Henry}, Gregory W. and {Pourbaix}, Dimitri and {Walp}, Bernard and {Misch}, Anthony A. and {Wright}, Jason T.},
    title = "{A Planetary Companion to HD 40979 and Additional Planets Orbiting HD 12661 and HD 38529}",
    journal = {\apj},
    year = 2003,
    month = apr,
    volume = {586},
    pages = {1394-1408},
    doi = {10.1086/367889}
}

@ARTICLE{Fischer2014,
    author = {{Fischer}, Debra A. and {Marcy}, Geoffrey W. and {Spronck}, Julien F. P.},
    title = "{The Twenty-Five Year Lick Planet Search}",
    journal = {\apjs},
    year = 2013,
    month = dec,
    volume = {210},
    pages = {5},
    doi = {10.1088/0067-0049/210/1/5}
}

@ARTICLE{Fontanet2025,
    author = {{Fontanet}, E. and {Udry}, S. and {S{\'e}gransan}, D. and {Figueira}, P. and {Acevedo Barroso}, J. A. and {Akinsanmi}, B. and {Attia}, M. and {Battley}, M. and {Bhatnagar}, S. and {Bugatti}, M. and {Carteret}, Y. and {Chakraborty}, H. and {Deline}, A. and {Farret Jentink}, C. and {Frensch}, Y. G. C. and {Houelle}, M. and {Lavie}, B. and {Lovis}, C. and {Mayor}, M. and {Nigioni}, A. and {Ottoni}, G. and {Pepe}, F. and {Petit dit de la Roche}, D. J. M. and {Shinde}, M. and {Santos}, N. C. and {Tavella}, S. and {Unger}, N. and {Viviani}, G.},
    title = "{CORALIE radial-velocity search for companions around evolved stars (CASCADES). IV. New planetary systems around HD 87816, HD 94890, and HD 102888 and an update on HD 121056}",
    journal = {\aap},
    year = 2025,
    month = jul,
    volume = {699},
    pages = {A38},
    doi = {10.1051/0004-6361/202554137}
}

@ARTICLE{Frensch2023,
    author = {{Frensch}, Y. G. C. and {Lo Curto}, G. and {Bouchy}, F. and {Mayor}, M. and {H{\'e}brard}, G. and {Lovis}, C. and {Moutou}, C. and {Pepe}, F. A. and {Queloz}, D. and {Santos}, N. and {Segransan}, D. and {Udry}, S. and {Unger}, N.},
    title = "{The HARPS search for southern extra-solar planets. XLVII. Five Jupiter-mass planets in long-period orbits, one highly irradiated Neptune, one brown dwarf, and five stellar binaries}",
    journal = {\aap},
    year = 2023,
    month = jul,
    volume = {675},
    pages = {A173},
    doi = {10.1051/0004-6361/202346203}
}

@ARTICLE{Haghighipour2012,
    author = {{Haghighipour}, Nader and {Butler}, R. Paul and {Rivera}, Eugenio J. and {Henry}, Gregory W. and {Vogt}, Steven S.},
    title = "{The Lick-Carnegie Survey: A New Two-Planet System Around the Star HD 207832}",
    journal = {\apj},
    year = 2012,
    month = sep,
    volume = {756},
    pages = {91},
    doi = {10.1088/0004-637x/756/1/91}
}

@ARTICLE{Harada2025,
    author = {{Harada}, Caleb K. and {Dressing}, Courtney D. and {Turtelboom}, Emma V. and {Kane}, Stephen R. and {Blunt}, Sarah and {Dietrich}, Jamie and {Hinkel}, Natalie R. and {Li}, Zhexing and {Mamajek}, Eric and {Rice}, Malena and {Tuchow}, Noah W. and {Wittenmyer}, Robert A. and {Chin}, Christopher and {Fernandez}, Aidan and {Kulkarni}, Shivani and {Lin}, Emerald and {Liu}, Nykole and {Liu}, Remy and {Nathan}, Abhi and {Zbriger}, Adam},
    title = "{SPORES-HWO. II. Companion Mass Limits and Updated Planet Properties for 120 Future Exoplanet Imaging Targets from 35 yr of Precise Doppler Monitoring}",
    journal = {\aj},
    year = 2025,
    month = dec,
    volume = {170},
    pages = {343},
    doi = {10.3847/1538-3881/ae0b62}
}

@ARTICLE{Harakawa2015,
    author = {{Harakawa}, Hiroki and {Sato}, Bun'ei and {Omiya}, Masashi and {Fischer}, Debra A. and {Hori}, Yasunori and {Ida}, Shigeru and {Kambe}, Eiji and {Yoshida}, Michitoshi and {Izumiura}, Hideyuki and {Koyano}, Hisashi and {Nagayama}, Shogo and {Shimizu}, Yasuhiro and {Okada}, Norio and {Okita}, Kiichi and {Sakamoto}, Akihiro and {Yamamuro}, Tomoyasu},
    title = "{Five New Exoplanets Orbiting Three Metal-Rich, Massive Stars: Two-Planet Systems Including Long-Period Planets, and an Eccentric Planet}",
    journal = {\apj},
    year = 2015,
    month = jun,
    volume = {806},
    pages = {5},
    doi = {10.1088/0004-637x/806/1/5}
}

@ARTICLE{Hebrard2016,
    author = {{H{\'e}brard}, G. and {Arnold}, L. and {Forveille}, T. and {Correia}, A. C. M. and {Laskar}, J. and {Bonfils}, X. and {Boisse}, I. and {D{\'\i}az}, R. F. and {Hagelberg}, J. and {Sahlmann}, J. and {Santos}, N. C. and {Astudillo-Defru}, N. and {Borgniet}, S. and {Bouchy}, F. and {Bourrier}, V. and {Courcol}, B. and {Delfosse}, X. and {Deleuil}, M. and {Demangeon}, O. and {Ehrenreich}, D. and {Gregorio}, J. and {Jovanovic}, N. and {Labrevoir}, O. and {Lagrange}, A.-M. and {Lovis}, C. and {Lozi}, J. and {Moutou}, C. and {Montagnier}, G. and {Pepe}, F. and {Rey}, J. and {Santerne}, A. and {S{\'e}gransan}, D. and {Udry}, S. and {Vanhuysse}, M. and {Vigan}, A. and {Wilson}, P. A.},
    title = "{The SOPHIE search for northern extrasolar planets. X. Detection and characterization of giant planets by the dozen}",
    journal = {\aap},
    year = 2016,
    month = apr,
    volume = {588},
    pages = {A145},
    doi = {10.1051/0004-6361/201527585}
}

@ARTICLE{Hill2021,
    author = {{Hill}, Michelle L. and {Kane}, Stephen R. and {Campante}, Tiago L. and {Li}, Zhexing and {Dalba}, Paul A. and {Brandt}, Timothy D. and {White}, Timothy R. and {Pope}, Benjamin J. S. and {Stassun}, Keivan G. and {Fulton}, Benjamin J. and {Corsaro}, Enrico and {Li}, Tanda and {Ong}, J. M. Joel and {Bedding}, Timothy R. and {Bossini}, Diego and {Buzasi}, Derek L. and {Chaplin}, William J. and {Cunha}, Margarida S. and {Garc{\'\i}a}, Rafael A. and {Breton}, Sylvain N. and {Hon}, Marc and {Huber}, Daniel and {Jiang}, Chen and {Kayhan}, Cenk and {Kuszlewicz}, James S. and {Mathur}, Savita and {Serenelli}, Aldo and {Stello}, Dennis},
    title = "{Asteroseismology of iota Draconis and Discovery of an Additional Long-period Companion}",
    journal = {\aj},
    year = 2021,
    month = nov,
    volume = {162},
    pages = {211},
    doi = {10.3847/1538-3881/ac1b31}
}

@ARTICLE{Jenkins2017,
    author = {{Jenkins}, J. S. and {Jones}, H. R. A. and {Tuomi}, M. and {D{\'\i}az}, M. and {Cordero}, J. P. and {Aguayo}, A. and {Pantoja}, B. and {Arriagada}, P. and {Mahu}, R. and {Brahm}, R. and {Rojo}, P. and {Soto}, M. G. and {Ivanyuk}, O. and {Becerra Yoma}, N. and {Day-Jones}, A. C. and {Ruiz}, M. T. and {Pavlenko}, Y. V. and {Barnes}, J. R. and {Murgas}, F. and {Pinfield}, D. J. and {Jones}, M. I. and {L{\'o}pez-Morales}, M. and {Shectman}, S. and {Butler}, R. P. and {Minniti}, D.},
    title = "{New planetary systems from the Calan--Hertfordshire Extrasolar Planet Search}",
    journal = {\mnras},
    year = 2017,
    month = apr,
    volume = {466},
    pages = {443-473},
    doi = {10.1093/mnras/stw2811}
}

@ARTICLE{Jenkins2025,
    author = {{Jenkins}, J. S. and {Jones}, M. I. and {Vines}, J. I. and {Rubenstein}, R. I. and {Pe{\~n}a Rojas}, P. A. and {Wittenmyer}, R. and {Brahm}, R. and {Tala Pinto}, M. and {Carson}, J.},
    title = "{Sub-Jupiter gas giants orbiting giant stars uncovered using a Bayesian framework}",
    journal = {\aap},
    year = 2025,
    month = dec,
    volume = {704},
    pages = {A283},
    doi = {10.1051/0004-6361/202554329}
}

@ARTICLE{Johnson2011,
    author = {{Johnson}, John Asher and {Payne}, Matthew and {Howard}, Andrew W. and {Clubb}, Kelsey I. and {Ford}, Eric B. and {Bowler}, Brendan P. and {Henry}, Gregory W. and {Fischer}, Debra A. and {Marcy}, Geoffrey W. and {Brewer}, John M. and {Schwab}, Christian and {Reffert}, Sabine and {Lowe}, Thomas B.},
    title = "{Retired A Stars and Their Companions. VI. A Pair of Interacting Exoplanet Pairs around the Subgiants 24 Sextanis and HD 200964}",
    journal = {\aj},
    year = 2011,
    month = jan,
    volume = {141},
    pages = {16},
    doi = {10.1088/0004-6256/141/1/16}
}

@ARTICLE{Jones2002,
    author = {{Jones}, H. R. A. and {Paul Butler}, R. and {Marcy}, G. W. and {Tinney}, C. G. and {Penny}, A. J. and {McCarthy}, C. and {Carter}, B. D.},
    title = "{Extrasolar planets around HD 196050, HD 216437 and HD 160691}",
    journal = {\mnras},
    year = 2002,
    month = dec,
    volume = {337},
    pages = {1170-1178},
    doi = {10.1046/j.1365-8711.2002.05787.x}
}

@ARTICLE{Jones2010,
    author = {{Jones}, Hugh R. A. and {Butler}, R. Paul and {Tinney}, C. G. and {O'Toole}, Simon and {Wittenmyer}, Rob and {Henry}, Gregory W. and {Meschiari}, Stefano and {Vogt}, Steve and {Rivera}, Eugenio and {Laughlin}, Greg and {Carter}, Brad D. and {Bailey}, Jeremy and {Jenkins}, James S.},
    title = "{A long-period planet orbiting a nearby Sun-like star}",
    journal = {\mnras},
    year = 2010,
    month = apr,
    volume = {403},
    pages = {1703-1713},
    doi = {10.1111/j.1365-2966.2009.16232.x}
}

@ARTICLE{LoCurto2010,
    author = {{Lo Curto}, G. and {Mayor}, M. and {Benz}, W. and {Bouchy}, F. and {Lovis}, C. and {Moutou}, C. and {Naef}, D. and {Pepe}, F. and {Queloz}, D. and {Santos}, N. C. and {Segransan}, D. and {Udry}, S.},
    title = "{The HARPS search for southern extra-solar planets. XXII. Multiple planet systems from the HARPS volume limited sample}",
    journal = {\aap},
    year = 2010,
    month = mar,
    volume = {512},
    pages = {A48},
    doi = {10.1051/0004-6361/200913523}
}

@ARTICLE{Mayor2004,
    author = {{Mayor}, M. and {Udry}, S. and {Naef}, D. and {Pepe}, F. and {Queloz}, D. and {Santos}, N. C. and {Burnet}, M.},
    title = "{The CORALIE survey for southern extra-solar planets. XII. Orbital solutions for 16 extra-solar planets discovered with CORALIE}",
    journal = {\aap},
    year = 2004,
    month = feb,
    volume = {415},
    pages = {391-402},
    doi = {10.1051/0004-6361:20034250}
}

@ARTICLE{McCarthy2004,
    author = {{McCarthy}, Chris and {Butler}, R. Paul and {Tinney}, C. G. and {Jones}, Hugh R. A. and {Marcy}, Geoffrey W. and {Carter}, Brad and {Penny}, Alan J. and {Fischer}, Debra A.},
    title = "{Multiple Companions to HD 154857 and HD 160691}",
    journal = {\apj},
    year = 2004,
    month = dec,
    volume = {617},
    pages = {575-579},
    doi = {10.1086/425214}
}

@ARTICLE{Ment2018,
    author = {{Ment}, Kristo and {Fischer}, Debra A. and {Bakos}, Gaspar and {Howard}, Andrew W. and {Isaacson}, Howard},
    title = "{Radial Velocities from the N2K Project: Six New Cold Gas Giant Planets Orbiting HD 55696, HD 98736, HD 148164, HD 203473, and HD 211810}",
    journal = {\aj},
    year = 2018,
    month = nov,
    volume = {156},
    pages = {213},
    doi = {10.3847/1538-3881/aae1f5}
}

@ARTICLE{Minniti2009,
    author = {{Minniti}, Dante and {Butler}, R. Paul and {L{\'o}pez-Morales}, Mercedes and {Shectman}, Stephen A. and {Adams}, Fred C. and {Arriagada}, Pamela and {Boss}, Alan P. and {Chambers}, John E.},
    title = "{Low Mass Companions for Five Solar-Type Stars from the Magellan Planet Search Program}",
    journal = {\apj},
    year = 2009,
    month = mar,
    volume = {693},
    pages = {1424-1430},
    doi = {10.1088/0004-637x/693/2/1424}
}

@ARTICLE{Moultaka2004,
    author = {{Moultaka}, J. and {Ilovaisky}, S. A. and {Prugniel}, P. and {Soubiran}, C.},
    title = "{The ELODIE Archive}",
    journal = {\pasp},
    year = 2004,
    month = jul,
    volume = {116},
    pages = {693-698},
    doi = {10.1086/422177}
}

@ARTICLE{Naef2001,
    author = {{Naef}, D. and {Mayor}, M. and {Pepe}, F. and {Queloz}, D. and {Santos}, N. C. and {Udry}, S. and {Burnet}, M.},
    title = "{The CORALIE survey for southern extrasolar planets. V. 3 new extrasolar planets}",
    journal = {\aap},
    year = 2001,
    month = aug,
    volume = {375},
    pages = {205-218},
    doi = {10.1051/0004-6361:20010841}
}

@ARTICLE{Naef2004,
    author = {{Naef}, D. and {Mayor}, M. and {Beuzit}, J. L. and {Perrier}, C. and {Queloz}, D. and {Sivan}, J. P. and {Udry}, S.},
    title = "{The ELODIE survey for northern extra-solar planets. III. Three planetary candidates detected with ELODIE}",
    journal = {\aap},
    year = 2004,
    month = jan,
    volume = {414},
    pages = {351-359},
    doi = {10.1051/0004-6361:20034091}
}

@ARTICLE{OToole2007,
    author = {{O'Toole}, Simon J. and {Butler}, R. Paul and {Tinney}, C. G. and {Jones}, Hugh R. A. and {Marcy}, Geoffrey W. and {Carter}, Brad and {McCarthy}, Chris and {Bailey}, Jeremy and {Penny}, Alan J. and {Apps}, Kevin and {Fischer}, Debra},
    title = "{New Planets around Three G Dwarfs}",
    journal = {\apj},
    year = 2007,
    month = may,
    volume = {660},
    pages = {1636-1641},
    doi = {10.1086/513563}
}

@ARTICLE{Pena2026,
    author = {{Pe{\~n}a}, Pablo A. and {Jenkins}, James S. and {Feng}, Fabo and {Alves}, Douglas R. and {de Almeida}, Florence and {Dux}, Fr{\'e}d{\'e}ric and {Xiao}, Guang-Yao and {Rojas M.}, Joanne M. and {Vines}, Jose I. and {Rubenstein}, Rafael I. and {Ram{\'\i}rez Reyes}, R. and {Saha}, Suman and {Cheverall}, Connor J. and {D{\'\i}az}, Mat{\'\i}as R.},
    title = "{Cold giant discoveries from a joint radial-velocity and astrometry framework. EMPEROR II -- Jupiter analogues around metal-rich CHEPS stars}",
    journal = {\aap},
    year = 2026,
    month = may,
    volume = {709},
    pages = {A213},
    doi = {10.1051/0004-6361/202557940}
}

@ARTICLE{Pepe2007,
    author = {{Pepe}, F. and {Correia}, A. C. M. and {Mayor}, M. and {Tamuz}, O. and {Couetdic}, J. and {Benz}, W. and {Bertaux}, J.-L. and {Bouchy}, F. and {Laskar}, J. and {Lovis}, C. and {Naef}, D. and {Queloz}, D. and {Santos}, N. C. and {Sivan}, J.-P. and {Sosnowska}, D. and {Udry}, S.},
    title = "{The HARPS search for southern extra-solar planets. VIII. Arae, a system with four planets}",
    journal = {\aap},
    year = 2007,
    month = feb,
    volume = {462},
    pages = {769-776},
    doi = {10.1051/0004-6361:20066194}
}

@ARTICLE{Perdelwitz2024,
    author = {{Perdelwitz}, V. and {Trifonov}, T. and {Teklu}, J. T. and {Sreenivas}, K. R. and {Tal-Or}, L.},
    title = "{Analysis of the public HARPS/ESO spectroscopic archive. Ca II H\&K time series for the HARPS radial velocity database}",
    journal = {\aap},
    year = 2024,
    month = mar,
    volume = {683},
    pages = {A125},
    doi = {10.1051/0004-6361/202348263}
}

@ARTICLE{Pinamonti2023,
    author = {{Pinamonti}, M. and {Barbato}, D. and {Sozzetti}, A. and {Affer}, L. and {Benatti}, S. and {Biazzo}, K. and {Bignamini}, A. and {Borsa}, F. and {Damasso}, M. and {Desidera}, S. and {Lanza}, A. F. and {Maldonado}, J. and {Mancini}, L. and {Naponiello}, L. and {Nardiello}, D. and {Rainer}, M. and {Cabona}, L. and {Knapic}, C. and {Andreuzzi}, G. and {Cosentino}, R. and {Fiorenzano}, A. and {Ghedina}, A. and {Harutyunyan}, A. and {Lorenzi}, V. and {Pedani}, M. and {Claudi}, R. and {Covino}, E. and {Maggio}, A. and {Micela}, G. and {Molinari}, E. and {Pagano}, I. and {Piotto}, G. and {Poretti}, E.},
    title = "{The GAPS programme at TNG. XLVI. Deep search for low-mass planets in late-dwarf systems hosting cold Jupiters}",
    journal = {\aap},
    year = 2023,
    month = sep,
    volume = {677},
    pages = {A122},
    doi = {10.1051/0004-6361/202346476}
}

@ARTICLE{Ribas2023,
    author = {{Ribas}, I. and {Reiners}, A. and {Zechmeister}, M. and {Caballero}, J. A. and {Morales}, J. C. and {Sabotta}, S. and {Baroch}, D. and {Amado}, P. J. and {Quirrenbach}, A. and {Abril}, M. and {Aceituno}, J. and {Anglada-Escud{\'e}}, G. and {Azzaro}, M. and {Barrado}, D. and {B{\'e}jar}, V. J. S. and {Ben{\'\i}tez de Haro}, D. and {Bergond}, G. and {Bluhm}, P. and {Calvo Ortega}, R. and {Cardona Guill{\'e}n}, C. and {Chaturvedi}, P. and {Cifuentes}, C. and {Colom{\'e}}, J. and {Cont}, D. and {Cort{\'e}s-Contreras}, M. and {Czesla}, S. and {D{\'\i}ez-Alonso}, E. and {Dreizler}, S. and {Duque-Arribas}, C. and {Espinoza}, N. and {Fern{\'a}ndez}, M. and {Fuhrmeister}, B. and {Galad{\'\i}-Enr{\'\i}quez}, D. and {Garc{\'\i}a-L{\'o}pez}, A. and {Gonz{\'a}lez-{\'A}lvarez}, E. and {Gonz{\'a}lez Hern{\'a}ndez}, J. I. and {Guenther}, E. W. and {de Guindos}, E. and {Hatzes}, A. P. and {Henning}, Th. and {Herrero}, E. and {Hintz}, D. and {Huelmo}, {\'A}. L. and {Jeffers}, S. V. and {Johnson}, E. N. and {de Juan}, E. and {Kaminski}, A. and {Kemmer}, J. and {Khaimova}, J. and {Khalafinejad}, S. and {Kossakowski}, D. and {K{\"u}rster}, M. and {Labarga}, F. and {Lafarga}, M. and {Lalitha}, S. and {Lamp{\'o}n}, M. and {Lillo-Box}, J. and {Lodieu}, N. and {L{\'o}pez Gonz{\'a}lez}, M. J. and {L{\'o}pez-Puertas}, M. and {Luque}, R. and {Mag{\'a}n}, H. and {Mancini}, L. and {Marfil}, E. and {Mart{\'\i}n}, E. L. and {Mart{\'\i}n-Ruiz}, S. and {Molaverdikhani}, K. and {Montes}, D. and {Nagel}, E. and {Nortmann}, L. and {Nowak}, G. and {Pall{\'e}}, E. and {Passegger}, V. M. and {Pavlov}, A. and {Pedraz}, S. and {Perdelwitz}, V. and {Perger}, M. and {Ram{\'o}n-Ballesta}, A. and {Reffert}, S. and {Revilla}, D. and {Rodr{\'\i}guez}, E. and {Rodr{\'\i}guez-L{\'o}pez}, C. and {Sadegi}, S. and {S{\'a}nchez Carrasco}, M. {\'A}. and {S{\'a}nchez-L{\'o}pez}, A. and {Sanz-Forcada}, J. and {Sch{\"a}fer}, S. and {Schlecker}, M. and {Schmitt}, J. H. M. M. and {Sch{\"o}fer}, P. and {Schweitzer}, A. and {Seifert}, W. and {Shan}, Y. and {Skrzypinski}, S. L. and {Solano}, E. and {Stahl}, O. and {Stangret}, M. and {Stock}, S. and {St{\"u}rmer}, J. and {Tabernero}, H. M. and {Tal-Or}, L. and {Trifonov}, T. and {Vanaverbeke}, S. and {Yan}, F. and {Zapatero Osorio}, M. R.},
    title = "{The CARMENES search for exoplanets around M dwarfs. Guaranteed time observations Data Release 1 (2016-2020)}",
    journal = {\aap},
    year = 2023,
    month = feb,
    volume = {670},
    pages = {A139},
    doi = {10.1051/0004-6361/202244879}
}

@ARTICLE{Rickman2019,
    author = {{Rickman}, E. L. and {S{\'e}gransan}, D. and {Marmier}, M. and {Udry}, S. and {Bouchy}, F. and {Lovis}, C. and {Mayor}, M. and {Pepe}, F. and {Queloz}, D. and {Santos}, N. C. and {Allart}, R. and {Bonvin}, V. and {Bratschi}, P. and {Cersullo}, F. and {Chazelas}, B. and {Choplin}, A. and {Conod}, U. and {Deline}, A. and {Delisle}, J.-B. and {Dos Santos}, L. A. and {Figueira}, P. and {Giles}, H. A. C. and {Girard}, M. and {Lavie}, B. and {Martin}, D. and {Motalebi}, F. and {Nielsen}, L. D. and {Osborn}, H. and {Ottoni}, G. and {Raimbault}, M. and {Rey}, J. and {Roger}, T. and {Seidel}, J. V. and {Stalport}, M. and {Su{\'a}rez Mascare{\~n}o}, A. and {Triaud}, A. and {Turner}, O. and {Weber}, L. and {Wyttenbach}, A.},
    title = "{The CORALIE survey for southern extrasolar planets. XVIII. Three new massive planets and two low-mass brown dwarfs at greater than 5 AU separation}",
    journal = {\aap},
    year = 2019,
    month = may,
    volume = {625},
    pages = {A71},
    doi = {10.1051/0004-6361/201935356}
}

@ARTICLE{Robertson2012b,
    author = {{Robertson}, Paul and {Horner}, J. and {Wittenmyer}, Robert A. and {Endl}, Michael and {Cochran}, William D. and {MacQueen}, Phillip J. and {Brugamyer}, Erik J. and {Simon}, Attila E. and {Barnes}, Stuart I. and {Caldwell}, Caroline},
    title = "{A Second Giant Planet in 3:2 Mean-Motion Resonance in the HD 204313 System}",
    journal = {\apj},
    year = 2012,
    month = jul,
    volume = {754},
    pages = {50},
    doi = {10.1088/0004-637x/754/1/50}
}

@ARTICLE{Rosenthal2019,
    author = {{Rosenthal}, M. M. and {Jacobson-Galan}, W. and {Nelson}, B. and {Murray-Clay}, R. A. and {Burt}, J. A. and {Holden}, B. and {Chang}, E. and {Kaaz}, N. and {Yant}, J. and {Butler}, R. P. and {Vogt}, S. S.},
    title = "{Measuring the Orbital Parameters of Radial Velocity Systems in Mean-motion Resonance: A Case Study of HD 200964}",
    journal = {\aj},
    year = 2019,
    month = oct,
    volume = {158},
    pages = {136},
    doi = {10.3847/1538-3881/ab3b02}
}

@ARTICLE{Rosenthal2021,
    author = {{Rosenthal}, Lee J. and {Fulton}, Benjamin J. and {Hirsch}, Lea A. and {Isaacson}, Howard T. and {Howard}, Andrew W. and {Dedrick}, Cayla M. and {Sherstyuk}, Ilya A. and {Blunt}, Sarah C. and {Petigura}, Erik A. and {Knutson}, Heather A. and {Behmard}, Aida and {Chontos}, Ashley and {Crepp}, Justin R. and {Crossfield}, Ian J. M. and {Dalba}, Paul A. and {Fischer}, Debra A. and {Henry}, Gregory W. and {Kane}, Stephen R. and {Kosiarek}, Molly and {Marcy}, Geoffrey W. and {Rubenzahl}, Ryan A. and {Weiss}, Lauren M. and {Wright}, Jason T.},
    title = "{The California Legacy Survey. I. A Catalog of 178 Planets from Precision Radial Velocity Monitoring of 719 Nearby Stars over Three Decades}",
    journal = {\apjs},
    year = 2021,
    month = jul,
    volume = {255},
    pages = {8},
    doi = {10.3847/1538-4365/abe23c}
}

@ARTICLE{Ruggieri2024,
    author = {{Ruggieri}, A. and {Desidera}, S. and {Sozzetti}, A. and {Marzari}, F. and {Pinamonti}, M. and {Gratton}, R. and {Biazzo}, K. and {D'Orazi}, V. and {Malavolta}, L. and {Mesa}, D. and {Claudi}, R. and {Benatti}, S. and {Bignamini}, A. and {Cabona}, L. and {Chauvin}, G. and {Hagelberg}, J. and {Mancini}, L. and {Mantovan}, G. and {Molinaro}, M. and {Nardiello}, D. and {Scandariato}, G. and {Vigan}, A. and {Zingales}, T.},
    title = "{The GAPS Programme at TNG. LVIII. Two multi-planet systems with long-period substellar companions around metal-rich stars}",
    journal = {\aap},
    year = 2024,
    month = sep,
    volume = {689},
    pages = {A235},
    doi = {10.1051/0004-6361/202449456}
}

@ARTICLE{Santos2001,
    author = {{Santos}, N. C. and {Mayor}, M. and {Naef}, D. and {Pepe}, F. and {Queloz}, D. and {Udry}, S. and {Burnet}, M.},
    title = "{The CORALIE survey for southern extra-solar planets. VI. New long period giant planets around HD 28185 and HD 213240}",
    journal = {\aap},
    year = 2001,
    month = dec,
    volume = {379},
    pages = {999-1004},
    doi = {10.1051/0004-6361:20011366}
}

@ARTICLE{Sato2016,
    author = {{Sato}, Bun'ei and {Wang}, Liang and {Liu}, Yu-Juan and {Zhao}, Gang and {Omiya}, Masashi and {Harakawa}, Hiroki and {Nagasawa}, Makiko and {Wittenmyer}, Robert A. and {Butler}, Paul and {Song}, Nan and {He}, Wei and {Zhao}, Fei and {Kambe}, Eiji and {Noguchi}, Kunio and {Ando}, Hiroyasu and {Izumiura}, Hideyuki and {Okada}, Norio and {Yoshida}, Michitoshi and {Takeda}, Yoichi and {Itoh}, Yoichi and {Kokubo}, Eiichiro and {Ida}, Shigeru},
    title = "{A Pair of Giant Planets around the Evolved Intermediate-Mass Star HD 47366: Multiple Circular Orbits or a Mutually Retrograde Configuration}",
    journal = {\apj},
    year = 2016,
    month = mar,
    volume = {819},
    pages = {59},
    doi = {10.3847/0004-637x/819/1/59}
}

@ARTICLE{Segransan2010,
    author = {{S{\'e}gransan}, D. and {Udry}, S. and {Mayor}, M. and {Naef}, D. and {Pepe}, F. and {Queloz}, D. and {Santos}, N. C. and {Demory}, B.-O. and {Figueira}, P. and {Gillon}, M. and {Marmier}, M. and {M{\'e}gevand}, D. and {Sosnowska}, D. and {Tamuz}, O. and {Triaud}, A. H. M. J.},
    title = "{The CORALIE survey for southern extrasolar planets. XVI. Discovery of a planetary system around HD 147018 and of two long period and massive planets orbiting HD 171238 and HD 204313}",
    journal = {\aap},
    year = 2010,
    month = feb,
    volume = {511},
    pages = {A45},
    doi = {10.1051/0004-6361/200912136}
}

@ARTICLE{TalOr2019,
    author = {{Tal-Or}, Lev and {Trifonov}, Trifon and {Zucker}, Shay and {Mazeh}, Tsevi and {Zechmeister}, Mathias},
    title = "{Correcting HIRES/Keck radial velocities for small systematic errors}",
    journal = {\mnras},
    year = 2019,
    month = mar,
    volume = {484},
    pages = {L8-L13},
    doi = {10.1093/mnrasl/sly227}
}

@ARTICLE{Teng2022,
    author = {{Teng}, Huan-Yu and {Sato}, Bun'ei and {Takarada}, Takuya and {Omiya}, Masashi and {Harakawa}, Hiroki and {Nagasawa}, Makiko and {Hasegawa}, Ryo and {Izumiura}, Hideyuki and {Kambe}, Eiji and {Yoshida}, Michitoshi and {Itoh}, Yoichi and {Ando}, Hiroyasu and {Kokubo}, Eiichiro and {Ida}, Shigeru},
    title = "{A trio of giant planets orbiting evolved star HD 184010}",
    journal = {\pasj},
    year = 2022,
    month = dec,
    volume = {74},
    pages = {1309-1328},
    doi = {10.1093/pasj/psac070}
}

@ARTICLE{Teng2023,
    author = {{Teng}, Huan-Yu and {Sato}, Bun'ei and {Kuzuhara}, Masayuki and {Takarada}, Takuya and {Omiya}, Masashi and {Harakawa}, Hiroki and {Izumiura}, Hideyuki and {Kambe}, Eiji and {Yilmaz}, Mesut and {Bikmaev}, Ilfan and {Selam}, Selim O and {Brandt}, Timothy D and {Xiao}, Guang-Yao and {Yoshida}, Michitoshi and {Itoh}, Yoichi and {Ando}, Hiroyasu and {Kokubo}, Eiichiro and {Ida}, Shigeru},
    title = "{Revisiting planetary systems in the Okayama Planet Search Program: A new long-period planet, RV astrometry joint analysis, and a multiplicity-metallicity trend around evolved stars}",
    journal = {\pasj},
    year = 2023,
    month = dec,
    volume = {75},
    pages = {1030-1071},
    doi = {10.1093/pasj/psad056}
}

@ARTICLE{Teske2016,
    author = {{Teske}, Johanna K. and {Shectman}, Stephen A. and {Vogt}, Steve S. and {D{\'\i}az}, Mat{\'\i}as and {Butler}, R. Paul and {Crane}, Jeffrey D. and {Thompson}, Ian B. and {Arriagada}, Pamela},
    title = "{The Magellan PFS Planet Search Program: Radial Velocity and Stellar Abundance Analyses of the 360 AU, Metal-Poor Binary "Twins" HD 133131A \& B}",
    journal = {\aj},
    year = 2016,
    month = dec,
    volume = {152},
    pages = {167},
    doi = {10.3847/0004-6256/152/6/167}
}

@ARTICLE{Trifonov2015,
    author = {{Trifonov}, Trifon and {Reffert}, Sabine and {Zechmeister}, Mathias and {Reiners}, Ansgar and {Quirrenbach}, Andreas},
    title = "{Precise radial velocities of giant stars. VIII. Testing for the presence of planets with CRIRES infrared radial velocities}",
    journal = {\aap},
    year = 2015,
    month = oct,
    volume = {582},
    pages = {A54},
    doi = {10.1051/0004-6361/201526196}
}

@ARTICLE{Udry2002,
    author = {{Udry}, S. and {Mayor}, M. and {Naef}, D. and {Pepe}, F. and {Queloz}, D. and {Santos}, N. C. and {Burnet}, M.},
    title = "{The CORALIE survey for southern extra-solar planets. VIII. The very low-mass companions of HD 141937, HD 162020, HD 168443 and HD 202206: Brown dwarfs or "superplanets"?}",
    journal = {\aap},
    year = 2002,
    month = jul,
    volume = {390},
    pages = {267-279},
    doi = {10.1051/0004-6361:20020685}
}

@ARTICLE{Vogt2017,
    author = {{Vogt}, Steven S. and {Butler}, R. Paul and {Burt}, Jennifer and {Tuomi}, Mikko and {Laughlin}, Gregory and {Holden}, Brad and {Teske}, Johanna K. and {Shectman}, Stephen A. and {Crane}, Jeffrey D. and {D{\'\i}az}, Mat{\'\i}as and {Thompson}, Ian B. and {Arriagada}, Pamela and {Keiser}, Sandy},
    title = "{A Six-planet System around the Star HD 34445}",
    journal = {\aj},
    year = 2017,
    month = nov,
    volume = {154},
    pages = {181},
    doi = {10.3847/1538-3881/aa8b61}
}

@ARTICLE{Wallace2026,
    author = {{Wallace}, Alexander L. and {Wittenmyer}, Robert A. and {Horner}, Jonathan},
    title = "{Joint RV-Astrometric Analysis of two-planet system HD 65216: Prospects for Gaia DR4}",
    journal = {\pasa},
    year = 2026,
    note = {in press},
    eprint = {2610.02783},
    archivePrefix = {arXiv},
    primaryClass = {astro-ph.EP},
    doi = {10.1017/pasa.2026.10270}
}

@ARTICLE{Wittenmyer2007,
    author = {{Wittenmyer}, Robert A. and {Endl}, Michael and {Cochran}, William D.},
    title = "{Long-Period Objects in the Extrasolar Planetary Systems 47 Ursae Majoris and 14 Herculis}",
    journal = {\apj},
    year = 2007,
    month = jan,
    volume = {654},
    pages = {625-632},
    doi = {10.1086/509110}
}

@ARTICLE{Wittenmyer2009,
    author = {{Wittenmyer}, Robert A. and {Endl}, Michael and {Cochran}, William D. and {Levison}, Harold F. and {Henry}, Gregory W.},
    title = "{A Search for Multi-Planet Systems Using the Hobby-Eberly Telescope}",
    journal = {\apjs},
    year = 2009,
    month = may,
    volume = {182},
    pages = {97-119},
    doi = {10.1088/0067-0049/182/1/97}
}

@ARTICLE{Wittenmyer2012,
    author = {{Wittenmyer}, Robert A. and {Horner}, J. and {Tuomi}, Mikko and {Salter}, G. S. and {Tinney}, C. G. and {Butler}, R. P. and {Jones}, H. R. A. and {O'Toole}, S. J. and {Bailey}, J. and {Carter}, B. D. and {Jenkins}, J. S. and {Zhang}, Z. and {Vogt}, S. S. and {Rivera}, Eugenio J.},
    title = "{The Anglo-Australian Planet Search. XXII. Two New Multi-Planet Systems}",
    journal = {\apj},
    year = 2012,
    month = jul,
    volume = {753},
    pages = {169},
    doi = {10.1088/0004-637x/753/2/169}
}

@ARTICLE{Wittenmyer2014a,
    author = {{Wittenmyer}, Robert A. and {Tan}, Xianyu and {Lee}, Man Hoi and {Horner}, Jonathan and {Tinney}, C. G. and {Butler}, R. P. and {Salter}, G. S. and {Carter}, B. D. and {Jones}, H. R. A. and {O'Toole}, S. J. and {Bailey}, J. and {Wright}, D. and {Crane}, J. D. and {Schectman}, S. A. and {Arriagada}, P. and {Thompson}, I. and {Minniti}, D. and {Diaz}, M.},
    title = "{A Detailed Analysis of the HD 73526 2:1 Resonant Planetary System}",
    journal = {\apj},
    year = 2013,
    month = dec,
    volume = {780},
    pages = {140},
    doi = {10.1088/0004-637x/780/2/140}
}

@ARTICLE{Wittenmyer2014b,
    author = {{Wittenmyer}, Robert A. and {Horner}, Jonathan and {Tinney}, C. G. and {Butler}, R. P. and {Jones}, H. R. A. and {Tuomi}, Mikko and {Salter}, G. S. and {Carter}, B. D. and {Koch}, F. Elliott and {O'Toole}, S. J. and {Bailey}, J. and {Wright}, D.},
    title = "{The Anglo-Australian Planet Search. XXIII. Two New Jupiter Analogs}",
    journal = {\apj},
    year = 2014,
    month = feb,
    volume = {783},
    pages = {103},
    doi = {10.1088/0004-637x/783/2/103}
}

@ARTICLE{Wittenmyer2017,
    author = {{Wittenmyer}, Robert A. and {Horner}, Jonathan and {Mengel}, M. W. and {Butler}, R. P. and {Wright}, D. J. and {Tinney}, C. G. and {Carter}, B. D. and {Jones}, H. R. A. and {Anglada-Escud{\'e}}, G. and {Bailey}, J. and {O'Toole}, Simon J.},
    title = "{The Anglo-Australian Planet Search. XXV. A Candidate Massive Saturn Analog Orbiting HD 30177}",
    journal = {\aj},
    year = 2017,
    month = apr,
    volume = {153},
    pages = {167},
    doi = {10.3847/1538-3881/aa5f17}
}

@ARTICLE{Wittenmyer2019,
    author = {{Wittenmyer}, Robert A and {Clark}, Jake T and {Zhao}, Jinglin and {Horner}, Jonathan and {Wang}, Songhu and {Johns}, Daniel},
    title = "{Truly eccentric -- I. Revisiting eight single-eccentric planetary systems}",
    journal = {\mnras},
    year = 2019,
    month = apr,
    volume = {484},
    pages = {5859-5867},
    doi = {10.1093/mnras/stz290}
}

@ARTICLE{Wu2026,
    author = {{Wu}, Yiyun and {Xiao}, Guang-Yao and {Butler}, R. Paul and {Feng}, Fabo and {Shectman}, Stephen A. and {Crane}, Jeffrey D. and {Teske}, Johanna K. and {Wang}, Sharon X. and {Beletsky}, Yuri and {Burt}, Jennifer A. and {Daylan}, Tansu and {Diaz}, Matias and {Dragomir}, Diana and {Flowers}, Erin and {Jenkins}, Sydney and {Kanodia}, Shubham and {Nandakumar}, Sangeetha and {Rice}, Malena and {Shporer}, Avi and {Yee}, Sam and {Zhou}, George and {Lin}, Zitao},
    title = "{Detection of Four Cold Jupiters through Combined Analyses of Radial Velocity and Astrometry Data*}",
    journal = {\aj},
    year = 2026,
    month = mar,
    volume = {171},
    pages = {189},
    doi = {10.3847/1538-3881/ae40f5}
}

@ARTICLE{Xiao2026,
    author = {{Xiao}, Guang-Yao and {Feng}, Fabo and {Butler}, R. Paul and {Teske}, Johanna K. and {Shectman}, Stephen A. and {Crane}, Jeffrey D. and {Wang}, Sharon X.},
    title = "{HD 164604 c: A Second Giant Planet on a 15 Yr Orbit and Constraints on the Planet--Planet Mutual Inclination*}",
    journal = {\aj},
    year = 2026,
    month = apr,
    volume = {171},
    pages = {209},
    doi = {10.3847/1538-3881/ae4490}
}

@ARTICLE{Jackson2008,
  author = {Jackson, Brian and Greenberg, Richard and Barnes, Rory},
  title = "{Tidal Evolution of Close-in Extrasolar Planets}",
  journal = {\apj}, year = 2008, volume = {678}, number = {2}, pages = {1396-1406}
}

@ARTICLE{Fischer2005,
  author = {Fischer, Debra A. and Valenti, Jeff},
  title = "{The Planet-Metallicity Correlation}",
  journal = {\apj},
  year = 2005,
  volume = {622},
  number = {2},
  pages = {1102-1117},
  doi = {10.1086/428383}
}

@ARTICLE{Santos2004,
  author = {Santos, N. C. and Israelian, G. and Mayor, M.},
  title = "{Spectroscopic [Fe/H] for 98 extra-solar planet-host stars. Exploring the probability of planet formation}",
  journal = {\aap},
  year = 2004,
  volume = {415},
  number = {3},
  pages = {1153-1166},
  doi = {10.1051/0004-6361:20034469}
}

@ARTICLE{AngladaEscude2012a,
    author = {{Anglada-Escud{\'e}}, Guillem and {Boss}, Alan P. and {Weinberger}, Alycia J. and {Thompson}, Ian B. and {Butler}, R. Paul and {Vogt}, Steven S. and {Rivera}, Eugenio J.},
    title = "{Astrometry and Radial Velocities of the Planet Host M Dwarf GJ 317: New Trigonometric Distance, Metallicity, and Upper Limit to the Mass of GJ 317b}",
    journal = {\apj},
    year = 2012,
    month = feb,
    volume = {746},
    pages = {37},
    doi = {10.1088/0004-637x/746/1/37}
}

@ARTICLE{AngladaEscude2012b,
    author = {{Anglada-Escud{\'e}}, G. and {Tuomi}, M.},
    title = "{A planetary system with gas giants and super-Earths around the nearby M dwarf GJ 676A. Optimizing data analysis techniques for the detection of multi-planetary systems}",
    journal = {\aap},
    year = 2012,
    month = dec,
    volume = {548},
    pages = {A58},
    doi = {10.1051/0004-6361/201219910}
}

@ARTICLE{Barbato2018,
    author = {{Barbato}, D. and {Sozzetti}, A. and {Desidera}, S. and {Damasso}, M. and {Bonomo}, A. S. and {Giacobbe}, P. and {Colombo}, L. S. and {Lazzoni}, C. and {Claudi}, R. and {Gratton}, R. and {LoCurto}, G. and {Marzari}, F. and {Mordasini}, C.},
    title = "{Exploring the realm of scaled solar system analogues with HARPS}",
    journal = {\aap},
    year = 2018,
    month = jul,
    volume = {615},
    pages = {A175},
    doi = {10.1051/0004-6361/201832791}
}

@ARTICLE{BardalezGagliuffi2025,
    author = {{Bardalez Gagliuffi}, Daniella C. and {Balmer}, William O. and {Pueyo}, Laurent and {Brandt}, Timothy D. and {Giovinazzi}, Mark R. and {Millholland}, Sarah and {Black}, Brennen and {Lu}, Tiger and {Rice}, Malena and {Mang}, James and {Morley}, Caroline and {Lacy}, Brianna and {Girard}, Julien H. and {Matthews}, Elisabeth C. and {Carter}, Aarynn L. and {Bowler}, Brendan P. and {Faherty}, Jacqueline K. and {Fontanive}, Clemence and {Rickman}, Emily},
    title = "{JWST Coronagraphic Images of 14 Her c: A Cold Giant Planet in a Dynamically Hot Multiplanet System}",
    journal = {\apjl},
    year = 2025,
    month = jul,
    volume = {988},
    pages = {L18},
    doi = {10.3847/2041-8213/ade30f}
}

@ARTICLE{Benedict2022,
    author = {{Benedict}, G. F. and {McArthur}, B. E. and {Nelan}, E. P. and {Wittenmyer}, R. and {Barnes}, R. and {Smotherman}, H. and {Horner}, J.},
    title = "{The $\mu$ Arae Planetary System: Radial Velocities and Astrometry}",
    journal = {\aj},
    year = 2022,
    month = jun,
    volume = {163},
    pages = {295},
    doi = {10.3847/1538-3881/ac6ac8}
}

@ARTICLE{Borgniet2017,
    author = {{Borgniet}, S. and {Lagrange}, A.-M. and {Meunier}, N. and {Galland}, F.},
    title = "{Extrasolar planets and brown dwarfs around AF-type stars. IX. The HARPS southern sample}",
    journal = {\aap},
    year = 2017,
    month = mar,
    volume = {599},
    pages = {A57},
    doi = {10.1051/0004-6361/201628805}
}

@ARTICLE{Borgniet2019,
    author = {{Borgniet}, S. and {Perraut}, K. and {Su}, K. and {Bonnefoy}, M. and {Delorme}, P. and {Lagrange}, A.-M. and {Bailey}, V. and {Buenzli}, E. and {Defr{\`e}re}, D. and {Henning}, T. and {Hinz}, P. and {Leisenring}, J. and {Meunier}, N. and {Mourard}, D. and {Nardetto}, N. and {Skemer}, A. and {Spalding}, E.},
    title = "{Constraints on HD 113337 fundamental parameters and planetary system. Combining long-base visible interferometry, disc imaging, and high-contrast imaging}",
    journal = {\aap},
    year = 2019,
    month = jul,
    volume = {627},
    pages = {A44},
    doi = {10.1051/0004-6361/201935494}
}

@ARTICLE{Butler2006b,
    author = {{Butler}, R. Paul and {Johnson}, John Asher and {Marcy}, Geoffrey W. and {Wright}, Jason T. and {Vogt}, Steven S. and {Fischer}, Debra A.},
    title = "{A Long-Period Jupiter-Mass Planet Orbiting the Nearby M Dwarf GJ 849}",
    journal = {\pasp},
    year = 2006,
    month = dec,
    volume = {118},
    pages = {1685-1689},
    doi = {10.1086/510500}
}

@ARTICLE{Campanella2011,
    author = {{Campanella}, Giammarco},
    title = "{Treating dynamical stability as an observable: a 5:2 mean motion resonance configuration for the extrasolar system HD 181433}",
    journal = {\mnras},
    year = 2011,
    month = dec,
    volume = {418},
    pages = {1028-1038},
    doi = {10.1111/j.1365-2966.2011.19553.x}
}

@ARTICLE{Cannon1918,
    author = {{Cannon}, Annie J. and {Pickering}, Edward C.},
    title = "{The Henry Draper Catalogue 0h, 1h, 2h, and 3h}",
    journal = {Annals of Harvard College Observatory},
    year = 1918,
    volume = {91},
    pages = {1}
}

@ARTICLE{Cao2026,
    author = {{Cao}, Yingyi and {Lee}, Man Hoi and {Reffert}, Sabine and {Trifonov}, Trifon and {Stefanov}, Stefan},
    title = "{Dynamical analysis of the 5:1 mean-motion resonance of the HD202206 system}",
    journal = {\aap},
    year = 2026,
    month = jul,
    volume = {711},
    pages = {A229},
    doi = {10.1051/0004-6361/202660788}
}

@ARTICLE{Curiel2011,
    author = {{Curiel}, S. and {Cant{\'o}}, J. and {Georgiev}, L. and {Ch{\'a}vez}, C. E. and {Poveda}, A.},
    title = "{A fourth planet orbiting $\upsilon$ Andromedae}",
    journal = {\aap},
    year = 2011,
    month = jan,
    volume = {525},
    pages = {A78},
    doi = {10.1051/0004-6361/201015693}
}

@ARTICLE{Desort2008,
    author = {{Desort}, M. and {Lagrange}, A.-M. and {Galland}, F. and {Beust}, H. and {Udry}, S. and {Mayor}, M. and {Lo Curto}, G.},
    title = "{Extrasolar planets and brown dwarfs around A-F type stars. V. A planetary system found with HARPS around the F6IV-V star HD 60532}",
    journal = {\aap},
    year = 2008,
    month = dec,
    volume = {491},
    pages = {883-888},
    doi = {10.1051/0004-6361:200810241}
}

@ARTICLE{Feng2022,
    author = {{Feng}, Fabo and {Butler}, R. Paul and {Vogt}, Steven S. and {Clement}, Matthew S. and {Tinney}, C. G. and {Cui}, Kaiming and {Aizawa}, Masataka and {Jones}, Hugh R. A. and {Bailey}, J. and {Burt}, Jennifer and {Carter}, B. D. and {Crane}, Jeffrey D. and {Dotti}, Francesco Flammini and {Holden}, Bradford and {Ma}, Bo and {Ogihara}, Masahiro and {Oppenheimer}, Rebecca and {O'Toole}, S. J. and {Shectman}, Stephen A. and {Wittenmyer}, Robert A. and {Wang}, Sharon X. and {Wright}, D. J. and {Xuan}, Yifan},
    title = "{3D Selection of 167 Substellar Companions to Nearby Stars}",
    journal = {\apjs},
    year = 2022,
    month = sep,
    volume = {262},
    pages = {21},
    doi = {10.3847/1538-4365/ac7e57}
}

@ARTICLE{Ghezzi2010,
    author = {{Ghezzi}, L. and {Cunha}, K. and {Smith}, V. V. and {de Ara{\'u}jo}, F. X. and {Schuler}, S. C. and {de la Reza}, R.},
    title = "{Stellar Parameters and Metallicities of Stars Hosting Jovian and Neptunian Mass Planets: A Possible Dependence of Planetary Mass on Metallicity}",
    journal = {\apj},
    year = 2010,
    month = sep,
    volume = {720},
    pages = {1290-1302},
    doi = {10.1088/0004-637x/720/2/1290}
}

@ARTICLE{Giguere2015,
    author = {{Giguere}, Matthew J. and {Fischer}, Debra A. and {Payne}, Matthew J. and {Brewer}, John M. and {Johnson}, John Asher and {Howard}, Andrew W. and {Isaacson}, Howard T.},
    title = "{Newly-Discovered Planets Orbiting HD~5319, HD~11506, HD~75784 and HD~10442 from the N2K Consortium}",
    journal = {\apj},
    year = 2015,
    month = jan,
    volume = {799},
    pages = {89},
    doi = {10.1088/0004-637x/799/1/89}
}

@ARTICLE{Horner2019,
    author = {{Horner}, Jonathan and {Wittenmyer}, Robert A and {Wright}, Duncan J and {Hinse}, Tobias C and {Marshall}, Jonathan P and {Kane}, Stephen R and {Clark}, Jake T and {Mengel}, Matthew and {Agnew}, Matthew T and {Johns}, Daniel},
    title = "{The HD 181433 Planetary System: Dynamics and a New Orbital Solution}",
    journal = {\aj},
    year = 2019,
    month = sep,
    volume = {158},
    pages = {100},
    doi = {10.3847/1538-3881/ab2e78}
}

@BOOK{Houk1978,
    author = {{Houk}, Nancy},
    title = "{Michigan Catalogue of Two-dimensional Spectral Types for the HD Stars. Volume 2: Declinations -53$^\circ$ to -40$^\circ$}",
    publisher = {Department of Astronomy, University of Michigan},
    address = {Ann Arbor},
    year = 1978
}

@BOOK{Houk1999,
    author = {{Houk}, Nancy and {Swift}, Carrie},
    title = "{Michigan Catalogue of Two-dimensional Spectral Types for the HD Stars. Volume 5}",
    publisher = {Department of Astronomy, University of Michigan},
    address = {Ann Arbor},
    year = 1999
}

@ARTICLE{Jofre2015,
    author = {{Jofr{\'e}}, E. and {Petrucci}, R. and {Saffe}, C. and {Saker}, L. and {Artur de la Villarmois}, E. and {Chavero}, C. and {G{\'o}mez}, M. and {Mauas}, P. J. D.},
    title = "{Stellar parameters and chemical abundances of 223 evolved stars with and without planets}",
    journal = {\aap},
    year = 2015,
    month = feb,
    volume = {574},
    pages = {A50},
    doi = {10.1051/0004-6361/201424474}
}

@ARTICLE{Liu2014,
    author = {{Liu}, Kang and {Bi}, Shao-Lan and {Li}, Tan-Da and {Liu}, Zhi-E and {Tian}, Zhi-Jia and {Ge}, Zhi-Shuai},
    title = "{Precise determination of fundamental parameters of six exoplanet host stars and their planets}",
    journal = {Research in Astronomy and Astrophysics},
    year = 2014,
    month = nov,
    volume = {14},
    pages = {1447-1457},
    doi = {10.1088/1674-4527/14/11/008}
}

@ARTICLE{Luhn2019,
    author = {{Luhn}, Jacob K. and {Bastien}, Fabienne A. and {Wright}, Jason T. and {Johnson}, John A. and {Howard}, Andrew W. and {Isaacson}, Howard},
    title = "{Retired A Stars and Their Companions. VIII. 15 New Planetary Signals around Subgiants and Transit Parameters for California Planet Search Planets with Subgiant Hosts}",
    journal = {\aj},
    year = 2019,
    month = apr,
    volume = {157},
    pages = {149},
    doi = {10.3847/1538-3881/aaf5d0}
}

@ARTICLE{Marcy2005,
    author = {{Marcy}, Geoffrey W. and {Butler}, R. Paul and {Vogt}, Steven S. and {Fischer}, Debra A. and {Henry}, Gregory W. and {Laughlin}, Greg and {Wright}, Jason T. and {Johnson}, John A.},
    title = "{Five New Extrasolar Planets}",
    journal = {\apj},
    year = 2005,
    month = jan,
    volume = {619},
    pages = {570-584},
    doi = {10.1086/426384}
}

@ARTICLE{Morales2025,
    author = {{Morales}, J. C. and {Ribas}, I. and {Reffert}, S. and {Perger}, M. and {Dreizler}, S. and {Anglada-Escud{\'e}}, G. and {B{\'e}jar}, V. J. S. and {Herrero}, E. and {Kemmer}, J. and {Kuzuhara}, M. and {Lafarga}, M. and {Livingston}, J. H. and {Murgas}, F. and {Ogunwale}, B. B. and {Tal-Or}, L. and {Trifonov}, T. and {Vanaverbeke}, S. and {Amado}, P. J. and {Quirrenbach}, A. and {Reiners}, A. and {Caballero}, J. A. and {Ag{\"u}{\'\i} Fern{\'a}ndez}, J. F. and {Banegas}, J. and {Chaturvedi}, P. and {Dufoer}, S. and {Hatzes}, A. P. and {Henning}, Th. and {Rodr{\'\i}guez-L{\'o}pez}, C. and {Schweitzer}, A. and {Solano}, E. and {Zechmeister}, M. and {Harakawa}, H. and {Kotani}, T. and {Omiya}, M. and {Sato}, B. and {Tamura}, M.},
    title = "{The CARMENES search for exoplanets around M dwarfs. Revisiting the GJ 317, GJ 463, and GJ 3512 systems and two newly discovered planets orbiting GJ 9773 and GJ 508.2}",
    journal = {\aap},
    year = 2025,
    month = aug,
    volume = {700},
    pages = {A242},
    doi = {10.1051/0004-6361/202554992}
}

@ARTICLE{Moutou2015,
    author = {{Moutou}, C. and {Lo Curto}, G. and {Mayor}, M. and {Bouchy}, F. and {Benz}, W. and {Lovis}, C. and {Naef}, D. and {Pepe}, F. and {Queloz}, D. and {Santos}, N. C. and {S{\'e}gransan}, D. and {Sousa}, S. G. and {Udry}, S.},
    title = "{The HARPS search for southern extra-solar planets. XXXVII. Five new long-period giant planets and a system update}",
    journal = {\aap},
    year = 2015,
    month = apr,
    volume = {576},
    pages = {A48},
    doi = {10.1051/0004-6361/201424965}
}

@ARTICLE{Naef2010,
    author = {{Naef}, D. and {Mayor}, M. and {Lo Curto}, G. and {Bouchy}, F. and {Lovis}, C. and {Moutou}, C. and {Benz}, W. and {Pepe}, F. and {Queloz}, D. and {Santos}, N. C. and {S{\'e}gransan}, D. and {Udry}, S. and {Bonfils}, X. and {Delfosse}, X. and {Forveille}, T. and {H{\'e}brard}, G. and {Mordasini}, C. and {Perrier}, C. and {Boisse}, I. and {Sosnowska}, D.},
    title = "{The HARPS search for southern extrasolar planets. XXIII. 8 planetary companions to low-activity solar-type stars}",
    journal = {\aap},
    year = 2010,
    month = nov,
    volume = {523},
    pages = {A15},
    doi = {10.1051/0004-6361/200913616}
}

@ARTICLE{Philipot2023,
    author = {{Philipot}, F. and {Lagrange}, A.-M. and {Kiefer}, F. and {Rubini}, P. and {Delorme}, P. and {Chomez}, A.},
    title = "{A multi-technique approach to identifying and/or constraining radial-velocity substellar companions}",
    journal = {\aap},
    year = 2023,
    month = oct,
    volume = {678},
    pages = {A107},
    doi = {10.1051/0004-6361/202346612}
}

@ARTICLE{Ruggieri2025,
    author = {{Ruggieri}, A and {Sozzetti}, A and {Desidera}, S and {Mesa}, D and {Gratton}, R and {Marzari}, F and {Bonavita}, M and {Biazzo}, K and {D'Orazi}, V and {Ginski}, C and {Meyer}, M and {Malavolta}, L and {Pinamonti}, M and {Barbato}, D and {Lazzoni}, C and {Lanza}, A F and {Mancini}, L and {Naponiello}, L and {Nardiello}, D and {Zingales}, T and {Rainer}, M and {Scandariato}, G and {Giacobbe}, P and {Cosentino}, R and {Fiorenzano}, A and {Claudi}, R},
    title = "{The GAPS programme at TNG LXVIII. Characterization of the outer substellar companion around HD 72659 with a multitechnique approach}",
    journal = {\mnras},
    year = 2025,
    month = aug,
    volume = {542},
    pages = {1233-1247},
    doi = {10.1093/mnras/staf1251}
}

@ARTICLE{Standing2026,
    author = {{Standing}, Matthew R and {Barnes}, John R and {Haswell}, Carole A and {Stevenson}, Adam T and {Faria}, Jo{\~a}o P and {Quintin}, Erwan and {Ross}, Zachary O B and {Fossati}, Luca and {Jenkins}, James S and {Alves}, Douglas and {Staab}, Daniel},
    title = "{The dispersed matter planet project sample -- detection limits, occurrence rates, and new planets}",
    journal = {\mnras},
    year = 2026,
    month = mar,
    volume = {547},
    eid = {stag370},
    pages = {stag370},
    doi = {10.1093/mnras/stag370}
}

@ARTICLE{Stassun2017,
    author = {{Stassun}, Keivan G. and {Collins}, Karen A. and {Gaudi}, B. Scott},
    title = "{Accurate Empirical Radii and Masses of Planets and Their Host Stars with Gaia Parallaxes}",
    journal = {\aj},
    year = 2017,
    month = mar,
    volume = {153},
    pages = {136},
    doi = {10.3847/1538-3881/aa5df3}
}

@ARTICLE{Stassun2019,
    author = {{Stassun}, Keivan G. and {Oelkers}, Ryan J. and {Paegert}, Martin and {Torres}, Guillermo and {Pepper}, Joshua and {De Lee}, Nathan and {Collins}, Kevin and {Latham}, David W. and {Muirhead}, Philip S. and {Chittidi}, Jay and {Rojas-Ayala}, B{\'a}rbara and {Fleming}, Scott W. and {Rose}, Mark E. and {Tenenbaum}, Peter and {Ting}, Eric B. and {Kane}, Stephen R. and {Barclay}, Thomas and {Bean}, Jacob L. and {Brassuer}, C. E. and {Charbonneau}, David and {Ge}, Jian and {Lissauer}, Jack J. and {Mann}, Andrew W. and {McLean}, Brian and {Mullally}, Susan and {Narita}, Norio and {Plavchan}, Peter and {Ricker}, George R. and {Sasselov}, Dimitar and {Seager}, S. and {Sharma}, Sanjib and {Shiao}, Bernie and {Sozzetti}, Alessandro and {Stello}, Dennis and {Vanderspek}, Roland and {Wallace}, Geoff and {Winn}, Joshua N.},
    title = "{The Revised TESS Input Catalog and Candidate Target List}",
    journal = {\aj},
    year = 2019,
    month = oct,
    volume = {158},
    pages = {138},
    doi = {10.3847/1538-3881/ab3467}
}

@ARTICLE{Takarada2018,
    author = {{Takarada}, Takuya and {Sato}, Bun'ei and {Omiya}, Masashi and {Harakawa}, Hiroki and {Nagasawa}, Makiko and {Izumiura}, Hideyuki and {Kambe}, Eiji and {Takeda}, Yoichi and {Yoshida}, Michitoshi and {Itoh}, Yoichi and {Ando}, Hiroyasu and {Kokubo}, Eiichiro and {Ida}, Shigeru},
    title = "{Planets around the evolved stars 24 Bo{\"o}tis and $\gamma$ Libra: A 30 d-period planet and a double giant-planet system in possible 7:3 MMR}",
    journal = {\pasj},
    year = 2018,
    month = aug,
    volume = {70},
    eid = {59},
    pages = {59},
    doi = {10.1093/pasj/psy052}
}

@ARTICLE{Takeda2007,
    author = {{Takeda}, Genya and {Ford}, Eric B. and {Sills}, Alison and {Rasio}, Frederic A. and {Fischer}, Debra A. and {Valenti}, Jeff A.},
    title = "{Structure and Evolution of Nearby Stars with Planets. II. Physical Properties of 1000 Cool Stars from the SPOCS Catalog}",
    journal = {\apjs},
    year = 2007,
    month = feb,
    volume = {168},
    pages = {297-318},
    doi = {10.1086/509763}
}

@ARTICLE{Tinney2003,
    author = {{Tinney}, C. G. and {Butler}, R. Paul and {Marcy}, Geoffrey W. and {Jones}, Hugh R. A. and {Penny}, Alan J. and {McCarthy}, Chris and {Carter}, Brad D. and {Bond}, Jade},
    title = "{Four New Planets Orbiting Metal-enriched Stars}",
    journal = {\apj},
    year = 2003,
    month = apr,
    volume = {587},
    pages = {423-428},
    doi = {10.1086/368068}
}
\bibliographystyle{aasjournalv7}



\end{document}